\documentclass{article}

\usepackage[english]{babel}
\usepackage{csquotes}

\usepackage[a4paper, total={6.5in, 10in}]{geometry}

\usepackage{amsmath}
\usepackage{graphicx}
\usepackage[colorlinks=true, allcolors=blue]{hyperref}
\usepackage{amssymb}
\usepackage{cancel}
\usepackage{comment}
\usepackage{subcaption}

\usepackage{subcaption} 

\usepackage{algorithm}
\usepackage{algpseudocode}

\usepackage{dsfont} 

\usepackage{url}
\usepackage{xcolor}
\usepackage{amsfonts}
\usepackage{enumitem}
\usepackage{amsthm}
\newtheorem{theorem}{Theorem}[section]

\newtheorem{rem}[theorem]{Remark}
\newtheorem{thm}[theorem]{Theorem}
\newtheorem{prop}[theorem]{Proposition}

\usepackage{tikzit} 
\usetikzlibrary{shapes.geometric}

\tikzstyle{new style 0}=[fill=black, draw=black, shape=circle]

\tikzstyle{new edge style 0}=[-, draw={rgb,255: red,108; green,0; blue,108}]
\tikzstyle{new edge style 1}=[-, draw={rgb,255: red,84; green,0; blue,84}, fill=none]
\tikzstyle{new edge style 2}=[-, draw={rgb,255: red,255; green,128; blue,0}]
\tikzstyle{new edge style 3}=[draw={rgb,255: red,74; green,1; blue,158}, -]
\tikzstyle{new edge style 4}=[-, draw={rgb,255: red,128; green,128; blue,128}]
\tikzstyle{new edge style 5}=[-, draw={rgb,255: red,64; green,64; blue,64}]
\tikzstyle{new edge style 6}=[-, draw={rgb,255: red,191; green,191; blue,191}]
\tikzstyle{new edge style 7}=[-, draw={rgb,255: red,191; green,255; blue,0}]
\tikzstyle{new edge style 8}=[-, draw=cyan]
\tikzstyle{new edge style 9}=[-, draw={rgb,255: red,217; green,3; blue,153}]
\tikzstyle{new edge style 10}=[-, fill=none, draw={rgb,255: red,90; green,0; blue,90}, dashed]
 
\tikzstyle{new style 0}=[fill=black, draw=black, shape=circle]
\tikzstyle{new style 1}=[fill=red, draw=red, shape=star]

\tikzstyle{new edge style 0}=[->]
\tikzstyle{new edge style 1}=[-, dashed]

\usepackage{authblk} 

\usepackage{stmaryrd}

\NewDocumentEnvironment{alignb}{b}{%
  \begin{align*}
  \refstepcounter{equation} #1 \tag{\theequation}
  \end{align*}
}{\ignorespacesafterend}

\newcommand{\dd}{\:\mathrm{d}}

\newcommand{\mN}{\mathbb{N}}

\newcommand{\mE}{\mathds{E}}
\newcommand{\mV}{\mathds{V}}

\newcommand{\mI}{[-1,1]}

\newcommand{\into}{\int\limits_\Omega}
\newcommand{\intt}{\int\limits_0^T}

\newcommand{\sumk}{\sum_{k=1}^K}

\newcommand{\sumi}{\sum_{i=1}^N}
\newcommand{\sumj}{\sum_{j=1}^N}

\newcommand{\sumis}{\sum_{\istar=1}^N}
\newcommand{\sumjs}{\sum_{\jstar=1}^N}

\newcommand{\sd}[1]{_{#1=1}^d}

\newcommand{\istar}{%
\tiny
  \leavevmode
  \vbox{%
    \offinterlineskip
    \ialign{\hfil##\hfil\cr\hidewidth$\scriptstyle\star$\hidewidth\cr$\i$\cr}%
  }%
}
\newcommand{\jstar}{%
\tiny
  \leavevmode
  \vbox{%
    \offinterlineskip
    \ialign{\hfil##\hfil\cr\hidewidth$\scriptstyle\star$\hidewidth\cr$\j$\cr}%
  }%
}

\usepackage[backend=biber, doi=false, url=false, maxnames=2, isbn=false, giveninits=true]{biblatex}
\title{The Importance of Importance:

Controlling Multidimensional Opinion Dynamics through Influencing Topic Weighting}

\author[1,*]{Hanna Bartel}
\author[2,1]{Martin Burger}
\author[3,*, $\dagger$]{Sasha Glendinning}
\author[3]{Susana N. Gomes}
\author[3]{Marie-Therese Wolfram}
\affil[1]{Department of Mathematics, University of Hamburg, Bundesstr. 55, 20146 Hamburg, Germany}
\affil[2]{Helmholtz Imaging, Deutsches Elektronen-Synchroton DESY, Notkestr. 85, 22607 Hamburg, Germany}
\affil[3]{Warwick Mathematics Institute, University of Warwick, Gibbet Hill Road, CV47AL Coventry, UK}
\affil[*]{These authors contributed equally to this work.}
\affil[$\dagger$]{Corresponding author. E-mail: sasha.glendinning@warwick.ac.uk}

\begin{document}
\maketitle

\begin{abstract}

We consider a multidimensional opinion formation model where, motivated by the fact that people do not weigh their opinions equally, we introduce relative importance weights that are time-dependent and can change due to external factors. 
In this paper we consider two settings; in the first all individuals share the same opinion weights, while in the second each individual's weights depend on their own opinion. For both settings we formulate the optimal control problem, analyse the respective adjoint system and illustrate the resulting dynamics with simulations in a two-dimensional opinion space. We show that the variance of the opinion distribution can be controlled in either case, and that for opinion-dependent weights the mean opinion can also be controlled.
\end{abstract}

\section{Introduction}

In the last two decades, opinion dynamics models have been extensively studied across multiple disciplines. Bounded confidence models, first proposed by Hegselmann-Krause \cite{rainer2002opinion} and DeGroot \cite{degroot1974reaching}, assume that individuals are influenced through interactions within a population, in particular through consensus dynamics with like-minded people (within a certain confidence bound). These dynamics lead toward states of consensus or opinion clustering. Recently, these seminal works have been extended to consider scenarios in which opinion dynamics are further influenced by external forces \cite{albi2014kinetic} or network structure \cite{kan2023adaptive,nugent2023evolving}. To understand the global dynamics, as for example consensus formation in large crowds, methodologies from kinetic theory have been used successfully to analyse the large time behaviour, see  \cite{toscani2006kinetic}. These models have been generalised to account for the effects of ageing \cite{nugent2025opinion}, social networks \cite{albi2017opinion,during2024breaking}, leaders \cite{albi2014boltzmann,during2009boltzmann} or coupling to diseases \cite{albi2022kinetic,dimarco2021kinetic,10.1098/rsta.2021.0160}.

Multidimensional models for opinion dynamics, where each individual in a population is characterised by multiple opinions, have received less attention than their one-dimensional counterparts.  Generalisations of the Hegselmann-Krause model for multiple dimensions have been studied in \cite{fortunato2005vector, li_bounded_2026, nedic2012multi}. More recently, in \cite{bartel2026multi}, the authors introduced a kinetic model for multidimensional opinion formation which assumes that opinion dynamics on a particular topic do not only depend on the difference in the discussed opinion, but the overall agreement between the people interacting. This agreement depends on a weighted difference vector in all opinions, and the assigned importance weights (which can differ for each individual) allow for much richer dynamics. This model provides the basis of the discussions in this paper.

A variety of works proposing control formulations to enhance consensus at a desired opinion value can be found in the literature, see \cite{estrada2026speaking} for a recent review. These studies are concerned with controlling a population on the individual scale, modelled via the Hegselmann-Krause formulation, towards a desired consensus. Authors introduce direct external forcing \cite{albi2014kinetic,albi2017mean}, leaders \cite{albi2014boltzmann}, a liar \cite{glendinning2025optimal} or a dynamic network \cite{nugent2024steering} in order to manipulate the population. Fewer works consider the opposite, namely preventing consensus by steering opinions based on an underlying network structure \cite{during2024breaking}. In contrast to what is presented in this paper, each formulation controls a single opinion of interest, with that opinion not being influenced by any other opinions that an individual might hold.

In this paper, we discuss a mean-field control strategy for the multidimensional opinion dynamics model proposed in \cite{bartel2026multi}. A central question to our work is whether we can control the opinion distribution by only directly controlling the population's importance weights. We interpret the control as forcing from media or political figures, similarly to \cite{helfmann2023modelling}, which convince individuals about the relevance or irrelevance of a particular topic. This formulation is inspired by ideas from political science which show that how well parties control issue saliency (how important an issue is to voters) can have an impact on election dynamics \cite{petrocik1996issue}. Our control strategy can be characterised as \textit{agenda setting} or \textit{attention manipulation}, which have long been focal research topics of political and social science literature \cite{guo2015power,mccombs1972agenda}.

We begin by considering the optimal control problem resulting from controlling the variance of the opinion density when all members of the population have the same importance weights. Practically, controlling the variance impacts the number and spread of clusters we have in our opinion distribution. For example, controlling towards a desired variance of $0$ is interpreted as controlling a population to consensus. Compared to literature on controlling the mean opinion of a population \cite{albi2014kinetic,albi2014boltzmann,albi2017mean,glendinning2025optimal,nugent2024steering}, research into controlling the variance of these models has received little attention. We investigate a control focused on the variance over the full opinion formation process (a running cost) and a control which is only depends on the variance of the opinion distribution at a final time (a terminal cost). We then compare the different controls we obtain.
Later in our work we consider a more realistic model, assuming that there is some dependence on the position of an individual in opinion space and the media that they listen to. This is a phenomenon observed in the consumption of news media, for example an American Republican is more likely to watch Fox News whereas an American Democrat is more likely to watch CNN \cite{iyengar2009red}. Partisan news spaces may emphasise different topics as being the most important, however it is unrealistic to assume that media influence depends continuously on opinion space. Instead, we will assume that there are a finite number of media influencers such that the opinion space is partitioned into regions with differing media sources. We investigate the efficacy of controlling the mean opinion of the system through varying importance weights in each partition. In political science literature, media consumption that is segregated according to political opinion is typically shown to enhance opinion clustering \cite{iyengar2009red}. Therefore, we also consider the problem of maximising the variance of the system; finding solutions with a greater degree or spread of clustering than present in the uncontrolled solution.

Throughout, we adopt strategies similar to those seen in \cite{burger_instantaneous_2020} to derive our optimality system and present the control through simulations. To simulate the control numerically, we use a model predictive control strategy where we introduce a prediction horizon -- the time-frame considered by the algorithm when determining what control is optimal. The prediction horizon has a direct interpretation within the context of social and political science that motivates our work. It represents how far into the future a political actor will consider the impact of their choice of intervention. Different political actors might have different prediction horizons which might lead them to make different choices. An example of this involves policy surrounding climate change and the use of fossil fuels. Climate change policy must balance the short term costs, incurred for example by a rise in energy cost, against potential future damages from climate change such as the impact of extreme flooding. Often, policy is designed to minimise the cost until the time of the next election (a short prediction horizon) \cite{jacobs2011governing}, so the immediate costs of voter dissatisfaction will lead governments to disregard potential longer term risks \cite{stokes2016electoral}. We will observe the impact of different prediction horizons on the resulting control and hence the dynamics of our model in Section \ref{sec: different Vopt}.

In our results, we consider simulations in the case where opinion space is two-dimensional. Much of our analysis is applicable to problems in higher dimensions, however, simulations of these problems would carry significant computational cost. We therefore focus on the two-dimensional setting, as it already exhibits relevant and challenging mathematical and computational problems.

The main contributions of this paper can be summarised as follows:
\begin{itemize}
    \item We formulate an optimal control problem for the multidimensional opinion model proposed in \cite{bartel2026multi}, in which the control acts only on the individuals' importance weights.
    \item For individuals having the same time-dependent importance weights, we derive and analyse the optimality system for controlling the variance of the opinion distribution over time. Furthermore we discuss and interpret the controls found numerically  across a range of parameters.
    \item We derive and analyse the system for controlling the variance of the opinion distribution to a desired state at a final time and compare the numerical results obtained to the results obtained when controlling the variance with a running cost.
    \item We extend the framework to the case where controls and importance weights depend on an individual's position in opinion space, and show that in this setting the mean opinion can be controlled (in addition to the variance).
\end{itemize}
We start by introducing the control formulation for the multidimensional opinion dynamics model presented in \cite{bartel2026multi} in Section \ref{sec: model}. Section \ref{sec: controlling variance} focuses on the optimality system and is followed by numerical results where we control the variance of a population's opinion distribution. Section \ref{sec:costatend} briefly introduces the optimal control problem where we only impose cost on the final state of the opinion density. In each of these sections, we assume that the same control acts on all individuals in our population. In Section \ref{sec:multiplemedinfl}, we relax this assumption by partitioning the opinion space into different regions where control can behave differently. This allows us to explore how we can control the mean opinion of the system as well as the variance. We present our conclusions in Section \ref{sec: conclusions}.

\section{A multidimensional opinion formation model}\label{sec: model}

We consider the multidimensional opinion formation model proposed and studied in \cite{bartel2026multi}. Let $x\in \Omega:=[-1,1]^d$ denote a $d$-dimensional opinion vector for some $d\in\mN$, and let $$w\in\left\{w\in[0,1]^d: \sum_{a=1}^dw_a = 1\right\}$$ be the importance weights of each opinion. Here, $x_a$ denotes an individual's opinion on topic $a$ and $w_a$ the corresponding importance weight for $a=1, .., d$. We assume for now that all people have the same opinion weights. Then the distribution of individuals $f(x,t)$ with opinions $x$ at time $t\geq0$ satisfies the partial differential equation (PDE)
\begin{alignb}\label{eq:pde}
    \frac{\partial f(x,t)}{\partial t} =&- \nabla_x\cdot \left(\into\left(\phi_{x\hat{x}w}\odot (\hat{x}- x)\right)f(\hat{x},t) \, \dd \hat{x}\,f(x,t)\right),
\end{alignb}
where $\odot$ denotes the component-wise product between two $d$-dimensional vectors. The interaction dynamics on each topic, modelled by a smooth, decreasing interaction function $\phi:[0,2]\rightarrow [0,1]$, depend on a weighted distance $p_a$, $a=1, \ldots d$. In particular,
\begin{equation*}
    \phi_{x\hat{x}w} = \begin{pmatrix}
        \phi(p_1(x,\hat{x}, w))\\ \vdots \\ \phi(p_d(x,\hat{x}, w))
    \end{pmatrix},
\end{equation*}
for the $p$-distance defined as
\begin{alignb}\label{eq:p_dist}
    p_a(x,\hat{x},w):= \beta |x_a-\hat{x}_a| + (1-\beta)\sum_{b=1}^d w_b |x_b-\hat{x}_b|,
\end{alignb}
for $a=1, ..., d$, with $\beta \in [0,1]$ representing the relative importance of the topic being discussed against the overall agreement between two individuals.

In contrast to \cite{bartel2026multi}, we consider time-dependent opinion weights $w(t):[0,\infty)\to[0,1]^d$, which are influenced by an external control $I=(I_1, ..., I_d)^T$. This control influences the importance weights through the following ordinary differential equation (ODE)
\begin{equation}\label{eq:ODE-for-w}
    \frac{\dd w}{\dd t} = \frac{1}{d}\sum_{a=1}^d I_a(t)(e_a - w),
\end{equation}
where $e_a$ denotes the vector which is equal to 1 in component $a$ and $0$ otherwise. Each control $I_a(t)\in \mathcal{L}^\infty([0,\infty);[0,1])$ can be interpreted as the force of a single media source, promoting or demoting the importance of topic $a$. For now, we consider the case where there is only one media source, influencing all individuals.

Note that \eqref{eq:pde} is a conservative law and that the control only acts on the weights. Hence, non-negativity and conservation of mass, $\int_{\Omega}f(x,t)\, \dd x=1$, (meaning that our population size remains constant) for any $I(t)$ with components in $[0,1]$ follow directly from the weak formulation of the PDE. See \cite{bartel2026multi} for further details.

\subsection{Geometric interpretation of opinion control in two-dimensional opinion space}\label{sec: geometric interpretation}
Changing the importance weights in \eqref{eq:p_dist} corresponds to changing the interaction domain; this geometric interpretation has been discussed in \cite{bartel2026multi}. We will recall this connection to illustrate the impact of opinion control via importance weights in two-dimensions.

\begin{figure}[!ht]
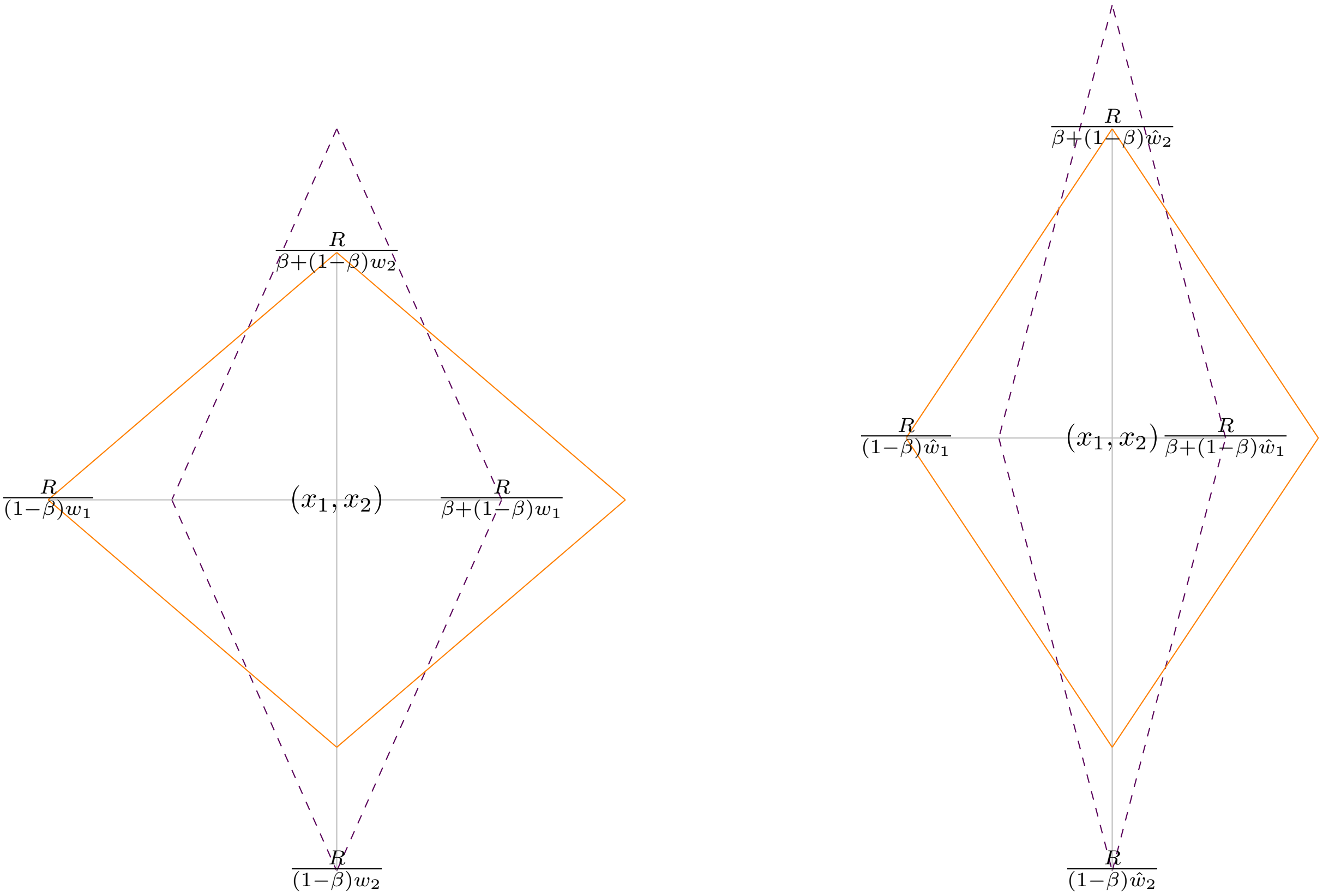

  \centering
  \begin{subfigure}[b]{0.4\textwidth}
    \centering
    \ctikzfig{shape_alphanorm_opt}
    \caption{Weight $w$}
    \label{fig:shapealphanorm}
  \end{subfigure}
  \hfill
  \begin{subfigure}[b]{0.4\textwidth}
    \centering
    \ctikzfig{shape_alphanorm_opt_wlarger}
    \caption{\centering Weight $\hat{w}$ with $\hat{w}_1>w_1$ and $\hat{w}_2<w_2$}
    \label{fig:shapealphanorm_wlarger}
  \end{subfigure}
  \caption{Interaction radius around $(x_1,x_2)$ with $p$-distance
    \eqref{eq:p_dist} for an interaction function $\phi$ with compact support
    on $[0,R]$ and different importance weights.}
  \label{fig:diff_r_1}
\end{figure}

Let us assume that the interaction function $\phi$ has compact support, that is $\text{supp}(\phi)\subset [0,R]$ for some $R\in (0,2]$.
Figure \ref{fig:shapealphanorm} shows the interaction domains of a person with opinion vector $(x_1, x_2)$ and weights $w = (w_1, w_2)$, $w_1 + w_2 = 1$. By the definition of the $p$-distance, a person with opinion vector $(x_1, x_2)$ and weight $w$ interacts on topic one with all people whose opinion vectors are in $$\{y\in\mI^2| p_1(x,y,w)< R\},$$ displayed as the dashed lined violet diamond, and on topic two with all people whose opinion vectors are in $$\{y\in\mI^2| p_2(x,y,w)< R\},$$ displayed as the solid lined orange diamond. 

\begin{figure}[!ht]
  \centering
  \begin{subfigure}[b]{0.45\textwidth}
    \centering
    \includegraphics[width=\textwidth]{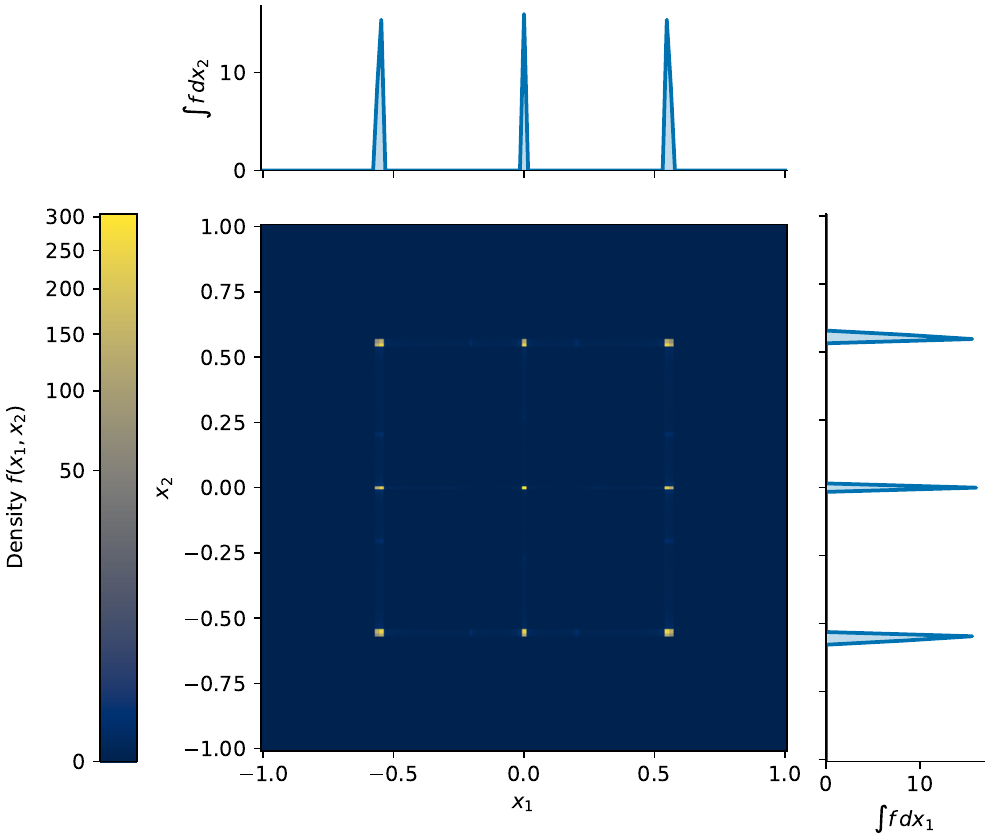}
    \caption{$w=(0.5,0.5)^T$}
    \label{fig:sol_w}
  \end{subfigure}
  \hfill
  \begin{subfigure}[b]{0.45\textwidth}
    \centering
    \includegraphics[width=\textwidth]{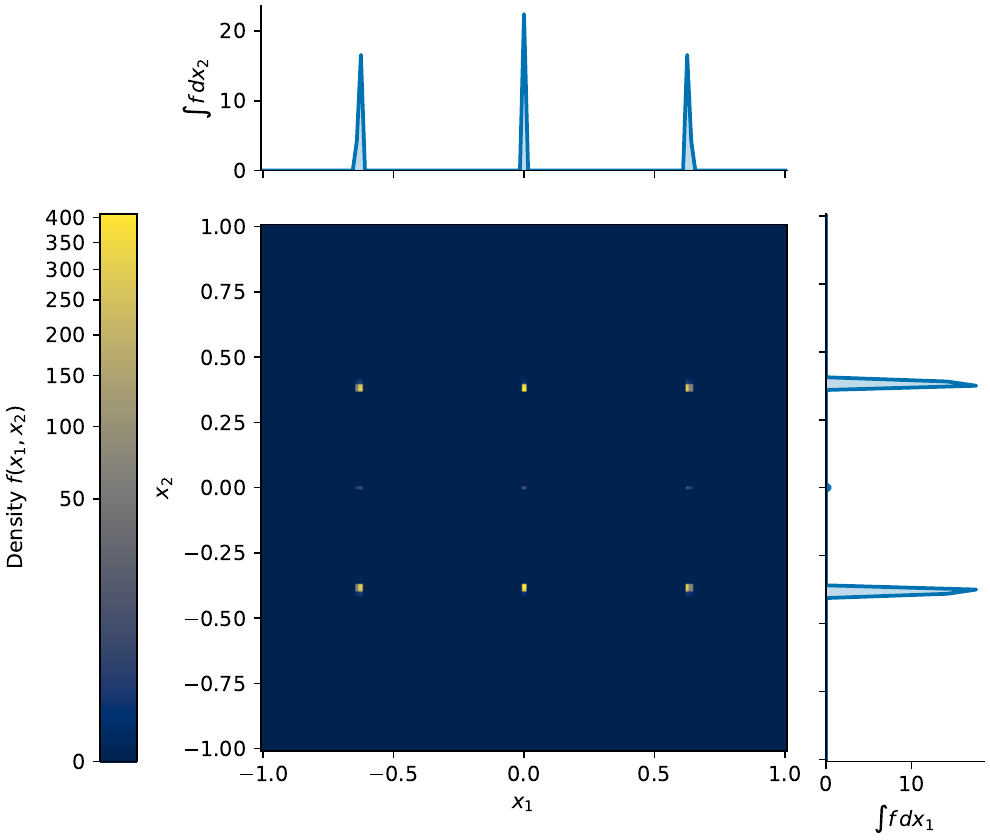}
    \caption{$\hat{w}=(0.9,0.1)^T$}
    \label{fig:sol_wlarger}
  \end{subfigure}
  \caption{Steady states of two uncontrolled solutions with constant importance weights. Here, we start with a uniform initial condition in $f$ and weights, $w=(0.5,0.5)^T$ (left) and $\hat{w}=(0.9,0.1)^T$ (right). In each panel, we plot the two-dimensional density in $x_1$ and $x_2$ along with the marginal densities $\int f(x_1, x_2)\, \dd x_1$ and $\int f(x_1, x_2)\, \dd x_2$. We take $\phi$ to be a smoothed bounded confidence kernel, as introduced in Section \ref{sec: results one influencer} with, $r_1 = 0.1$, $r_2 = 0.4$, in particular $R=r_2$. We use the numerical scheme discussed in Appendix \ref{app: forward scheme} with $\Delta t = 0.1$, $N=129$ and $T=180$.}
  \label{fig:diff_w_sol}
\end{figure}

By controlling the weights, we change the shape of the diamonds and hence which people interact with one another. In particular, when increasing $w_1$ (and respectively decreasing $w_2=1-w_1$), an individual will interact with people on topic $2$ whose opinion is further away from their own, while at the same time reduce the interaction range on topic $1$. This can be seen in Figure \ref{fig:shapealphanorm_wlarger}. For decreasing $w_1$ we get the opposite behaviour. 

Figure \ref{fig:diff_w_sol} shows solutions of \eqref{eq:pde} at time $T=180$ for two different choices of constant importance weights. In particular, we see in Figure \ref{fig:sol_wlarger} that when $\hat{w}_1>w_1$, the opinion clusters are further apart in direction $1$ and closer together in direction $2$, compared to those in Figure \ref{fig:sol_w}. This shows that opinion weights have a significant impact on the formation and location of clusters. This provides us with further motivation for investigating how we can control the opinion distribution by controlling importance weights (which is equivalent to controlling the shape of the diamonds). In this paper we will see that this approach allows us to change the variance and the mean of $f$, i.e. the location and number of clusters in our solutions and the mean opinion of the population.

\subsection{Properties of the ODE system for the importance weights}
Since the weight dynamics \eqref{eq:ODE-for-w} are decoupled from the opinion dynamics \eqref{eq:pde}, we will first address two key properties of the weight evolution.
\prop{Equation \eqref{eq:ODE-for-w} admits  a steady state of the form
$$ w_a = \frac{I_a}{\sum_{b=1}^dI_b}, \quad \forall a\in\{1, ..., d\}.$$}\label{prop:1}\normalfont

\begin{proof}
The steady state in $w$ is achieved when
$ \sum_{b=1}^d (I_b(e_b - w)) = 0.$
Since $(e_b)_a = 0$ for $b\neq a$, rearranging each component gives
$$I_a(1-w_a) - \sum_{b\neq a}^d I_bw_a = 0$$
for $a=1, ..., d$, which yields the stated expression. 
\end{proof} 

The expression in Proposition \ref{prop:1} tells us that a steady state is achieved when the importance weight of topic $a$ is given by the proportion of total media strength given to topic $a$ for $a=1, ..., d$.

\rem{
\begin{itemize}
    \item We see that if $I_a(t) \equiv I(t)$ with $I(t)\not\equiv0$ for all $a=1, ..., d$, then the steady state in $w$ is achieved at $w_a = 1/d$ for $a =1, ..., d$. Hence, in this case, the fixed point in the weight dynamics is independent of $I(t)$.
    \item When $\sum_{a=1}^dI_a(t) = 1$ for all $t\geq 0$, the fixed point of the weight dynamics is achieved at $w_a=I_a$ for $a = 1, ..., d$.
\end{itemize}}\label{rem: special cases of weight dynamics}\normalfont

\medskip
Note that we chose $e_a$ in \eqref{eq:ODE-for-w} to be the Cartesian basis vectors. In fact, for any other choice of vectors, conservation of opinion weight, $\sum_{a=1}^d w_a=1$, is not preserved. This statement is shown in the following proposition.
\prop{Let $w$ satisfy the following equation
\begin{equation}\label{eq: proposition 2 system kappa}
    \frac{\dd w}{\dd t} = \frac{1}{d}\sum_{a=1}^d I_a(t)(\kappa_a - w),
\end{equation}
where $\kappa_a\in\mathbb{R}^d$ for $a=1,...,d$ are constant drift vectors. Then $\sum_{a=1}^d w_a(t) = 1$ is satisfied for any choice of $I_a$ and all $t\geq 0$ if and only if $\kappa_a = e_a$, where $e_a$ the standard Cartesian basis vectors of $\mathbb{R}^d$ and $a=1, ..., d$.}\normalfont

\begin{proof}  Consider
\begin{align*}
    \sum_{a=1}^d\frac{\dd w_a}{\dd t} & = \sum_{a=1}^d \frac{1}{d}\sum_{b=1}^dI_b(t)(\kappa_{b,a}-w_a)\\
    &= \frac{1}{d}\left(\sum_{a=1}^d\sum_{b=1}^d I_b(t)\kappa_{b,a} - \sum_{a=1}^dw_a\sum_{b=1}^dI_b(t)\right).
\end{align*}
The right-hand side vanishes if and only if
$$\sum_{a=1}^dw_a = \frac{\sum_{a=1}^d\sum_{b=1}^d I_b(t)\kappa_{b,a}}{\sum_{b=1}^dI_b(t)}.$$
Hence, $\sum_aw_a=1$ is conserved for any $I$ if and only if $\kappa_{b,a} = \delta_{b,a}$ i.e., $\kappa_a=e_a$.\end{proof} 

As shown in \cite{bartel2026multi}, when all people have the same importance weights, the mean opinion of a population evolving according to \eqref{eq:pde} does not change in time. Hence it is not possible to control the mean opinion in this case and in the following section we will focus on controlling the variance, which impacts the number and spread of opinion clusters in our solution. We will return to the question of controlling the mean opinion in Section \ref{sec: controlling mean opinion}. There is no direct correspondence between the number of clusters and the variance of the solution (indeed, there may be multiple distinct solutions with equal variance), however in general, greater variance implies a greater number of clusters, with zero variance corresponding to consensus. We are interested in seeing how we can change the evolution of the opinion distribution by only controlling the importance weight $w(t)$ in time through the term $I(t)$ in \eqref{eq:ODE-for-w}. If $I(t)$ represents the influence of a media outlet, the choice $w=w(t)$ corresponds to the assumption that the entire population is influenced by the same media source (we will consider different media sources in Section \ref{sec:multiplemedinfl}).

For ease of notation we will now omit the dependencies of functions on $x$ and $t$ where suitable.

\section{Controlling clustering with running cost}\label{sec: controlling variance}

We now focus on the case of everyone having the same importance weights, in which we can only control the variance of $f$. We introduce a cost functional that depends on the variance and on the norm of the control only, that is
\begin{align}\label{eq: cost functional control variance}
    J(f,I) := \frac{1}{4T} \intt |\mV[f(:,t)]-\mV_{\text{des}}|^2 \, \dd t + \frac{\nu}{2d}\intt \left\|I(t)\right\|^2 \, \dd t,
\end{align}
where $\mV_{\text{max}}\geq\mV_{\text{des}}\geq0$ is a desired variance, $\nu\geq0$ is a regularisation parameter and $T>0$ is a final time horizon. Here, $\mV_{\text{max}}$ is the maximum variance that is possible to be obtained on a bounded domain. Note that for $\Omega=[-1,1]^d$ the maximum variance is $\mV_{\text{max}}=d$ as a consequence of the Bhatia-Davis inequality \cite{bhatia2000better} applied to each component. We compute the variance as
\begin{align*}
\mV[f(:,t)]:=\int_\Omega \left\|x-\mE[f(:,t)]\right\|^2f(x,t)\, \dd x,
\end{align*}
where $\mE[f(:,t)]\in\Omega$ is the mean opinion of the system at time $t\geq0$ and $\left\|\cdot\right\|^2$ denotes the $l_2$ norm. We recall that we want to minimise the cost functional constrained by the dynamic system given by the evolution of $f$ \eqref{eq:pde} and $w$ \eqref{eq:ODE-for-w}.

\subsection{Optimality system}\label{sec: optimality system one media source}
The optimality conditions corresponding to \eqref{eq: cost functional control variance} subject to constraints \eqref{eq:pde} and \eqref{eq:ODE-for-w} are stated in the following theorem.

\thm{Let $(f_*, w_*, I_*)$ be a minimiser of  \eqref{eq: cost functional control variance} subject to the constraints \eqref{eq:pde} and \eqref{eq:ODE-for-w}. Then the first order optimality condition is
\begin{align}\label{eq:var_ineq_samew}
    \int_0^T\left[\left(\frac{\nu}{d} I_* - \frac{1}{d}\left(\bar{w}_* - \mathbf{1}(w_*\cdot\bar{w}_*)\right)\right)\cdot(I - I_*)\right]\, \dd t\geq 0,
\end{align}
for all $I\in U_{\text{ad}}$ where $U_{\text{ad}}=L^\infty\left([0,T];[0,1]^d\right)$ is an admissible set of controls and $\mathbf{1} = (1, \ldots 1) \in \mathbb{R}^d$. The adjoint variables $\bar{f}$ and $\bar{w}$ satisfy the adjoint system
\begin{subequations}
\label{eq: adjoints}
\begin{align}
    &\partial_t \Bar{f} + S_1(f,w)\cdot \nabla_x\Bar{f}-D_f(f)[\nabla\bar{f}]=\frac{1}{T} (\mV[f] - \mV_{\text{des}})\left\|x-\mE[f]\right\|^2,\label{eqn:adjoint_samew}\\
    &\frac{\dd \bar{w}}{\dd t}=
    -\int_{\Omega}\int_{\Omega}(1-\beta)\left(|x-\hat{x}|\right) \left(\left(\phi'(p(x,\hat{x},w) \odot (\hat{x}- x)\right) \cdot \nabla \bar{f}\right) f(\hat{x},t) \, \dd \hat{x} f(x,t) \, \dd x +\frac{1}{d}\sum_{a=1}^d I_a \bar{w},    \label{eqn:adjoint_samew_wdyn}
\end{align}
\end{subequations}
where $(|x-\hat{x}|)$ denotes the $d$-dimensional vector with components $|x_i-\hat{x}_i|$ for $i=1, ..., d$,
\begin{align*}
    S_1(f,w)=\int_{\Omega}\left(\phi_{x\hat{x}w}\odot (\hat{x}- x)\right)f(\hat{x},t) \, \dd \hat{x},
\end{align*}
is the total drift felt by a person with opinion $x$ after interaction with the population, and
\begin{align*}
    D_f(f)[\nabla\bar{f}] = \int_{\Omega}\phi_{x\hat{x}w}\odot(\hat{x}-x)\cdot\nabla_x\bar{f}(\hat{x},t)f(\hat{x},t)\, \dd\hat{x}.
\end{align*}
The adjoint equations are supplemented with the final time conditions $\bar{f}(T)=0$ and $\bar{w}(T)=0$.

Furthermore, denoting the control-to-state operator by $\mathcal{G}$, we define the reduced cost functional 
\begin{align*}
    \hat{J}(I):= J(\mathcal{G}(I),I),
\end{align*}
which has gradient 
\begin{align}\label{eq: reduced cost functional }
    \nabla_I \hat{J}(I) = \left( - \frac{1}{d} \left(\bar{w}- \mathbf{1}(w(t)\cdot\bar{w})\right)  + \frac{\nu}{d} I\right)\,.
\end{align}}\label{thm: optimality conditions, controlling variance}\normalfont

The proof involves taking G\^ateaux derivatives of each term in the relevant Lagrangian and invoking standard arguments of optimal control theory to derive the optimality system. The full proof can be found in Appendix \ref{sec:deriv_opt_syst}.

\subsection{Existence and uniqueness of solutions to the adjoint system}\label{sec:existence}
Now we investigate well-posedness of the adjoint system \eqref{eq: adjoints}. We first consider the forward problem. Since \eqref{eq:ODE-for-w} is a linear ODE in $w$, we trivially obtain unique existence of a solution $w$. Notice further that the right-hand side of \eqref{eq:ODE-for-w} is Lipschitz continuous in $w$ by definition, and thus, for $\phi$ Lipschitz continuous, this guarantees existence and uniqueness of a solution $f$ to \eqref{eq:pde} analogously to Theorem 3.3 in \cite{bartel2026multi}.

Next we focus on showing existence and uniqueness of a solution to the adjoint problem. We note that the adjoint equations are decoupled and can therefore be considered independently. First, we focus on a more general formulation of the adjoint equation for $\bar{f}$, that is
\begin{alignb}\label{eq:adjoint}
 \partial_t \Bar{f} + (S_1(f,w)\cdot \nabla_x\Bar{f})-D_f(f)[\nabla_x\bar{f}]=\hat{F}(x,t,f),
\end{alignb}
for some operator $\hat{F}:\mathcal{L}^\infty\left(\Omega \times [0,T];\mathcal{M}(\Omega)\right)\to\mathcal{L}^\infty\left(\Omega \times [0,T];\mathcal{M}(\Omega)\right)$ that is differentiable in $x$ with $\nabla_x \hat{F}$ Lipschitz continuos in $x$, and with terminal condition $\bar{f}(T) \in  \mathcal{M}(\Omega)$ continuously differentiable. Here $ \mathcal{M}(\Omega)$ denotes the space of measures on $\Omega$. In the particular case of the cost functional \eqref{eq: cost functional control variance}, the terminal condition is $\bar{f}(T)=0$. However, in Section \ref{sec:costatend} we will consider a cost functional that only depends on the opinion distribution at the final time $T$, in which case the terminal condition is generally non-zero.
For the general formulation, we show the following existence result.

\begin{thm}\label{thm:existenceadjoint}
       For $\bar{f}_T \in  \mathcal{M}(\Omega)$ continuously differentiable and $\phi$ Lipschitz continuous, there exists a unique solution $\bar{f} \in \mathcal{M}(\Omega)$ to \eqref{eq:adjoint} with terminal condition $\bar{f}_T$.
\end{thm}
\begin{proof}
We start by noticing that $D_f(f)[\nabla_x\bar{f}]$ depends on $\nabla_x\bar{f}$ and not directly on $\bar{f}$. This motivates that we look at the characteristics of $\nabla_x\bar{f}$ instead of the characteristics of $\bar{f}$. Therefore, let us take the gradient of \eqref{eq:adjoint} with respect to $x$ to obtain
\begin{align*}
     \partial_t \nabla_x\Bar{f} + \nabla_x(S_1(f,w)\cdot \nabla_x\Bar{f})-\nabla_x(D_f(f)[\nabla_x\bar{f}])=\nabla_x\hat{F}(x,t,f).
\end{align*}
Since in $D_f$ we integrate $\nabla_x\bar{f}$ over $x$, we do not get any terms in $\nabla_x\bar{f}$. For $\nabla_x(S_1(f,w)\cdot \nabla_x\Bar{f})$, we can apply the product rule and exchange the order of differentiation to obtain
\begin{align}\label{eq:nablaadj}
    \partial_t \nabla_x\Bar{f} + S_1(f,w)\cdot \nabla_x\left(\nabla_x\Bar{f}\right) = F(\nabla_x\bar{f}, x, t, f),
\end{align}
where
\begin{align*}
    F(\nabla_x\bar{f}, x, t, f):=\nabla_x\hat{F}(x,t,f)-\nabla_xS_1(f,w)\cdot \nabla_x\Bar{f}+\nabla_x(D_f(f)[\nabla_x\bar{f}]).
\end{align*}
Notice that here $\nabla_x$ in front of a vector denotes the Jacobian matrix of that vector. When defining $\nabla_x\bar{f}:=(g_1,...,g_d)^T$, $\bar{f}=g_0$ and $g=(g_0,
g_1,...,g_d)^T$, we can rewrite the equation system consisting of \eqref{eq:adjoint} and \eqref{eq:nablaadj} as
\begin{align}\label{eq:g_a}
    \partial_t g_a + S_1(f,w)\cdot \nabla_xg_a = F(g, x, t, f),
\end{align}
for all $a\in\{0,\dots,d\}$ with $$F(g, x, t, f):=\left(\hat{F}(x,t,f)+D_f(f)[(g_1,...,g_d)],F((g_1,...,g_d), x, t, f)\right).$$ It is important to notice that this is a closed system of ODEs and that all $g_a$ have the same characteristics in direction $S_1(f,w)$. We consider \eqref{eq:g_a} with terminal conditions $g_0(x,T)=\bar{f}_T(x)$ and for all $a\in\{1,\dots,d\}$, $g_a(x,T)=\partial_{x_a} g_0(x,T)$.
For any $a\in\{0,\dots,d\}$, along the characteristic of $g_a$ the derivative is $S_1(f,w)$ and, as shown in \cite{bartel2026multi}, the dot product of $S_1$ with the normal vector at any boundary point of the hypercube $[-1,1]^d$ is non-positive. Thus, the characteristics are not pointing outwards. So if we start with any $x\in\mI^d$ and go along a characteristic (backward in time) we remain in $\mI^d$.

We then proceed as in \cite{bartel2026multi} to prove existence and uniqueness of the characteristics of $g_a(t)$ by using Picard Lindel\"{o}ff's theorem. First we note that along characteristics of \eqref{eq:g_a} we have
\begin{align*}
    \frac{\dd g_a(t)}{\dd t} = F(g, x(t), t, f(x(t),t)).
\end{align*}
Since $F$ is linear in $g$ we know that there exists a unique solution. Thus, since for any $a\in\{0,\dots,d\}$ we have (1) unique existence of the characteristics, (2) unique existence of a solution along any characteristic, and (3) that characteristics are not pointing outward, it follows that there exist unique solutions solving the closed ODE system for $g$. Notice further that, due to the terminal conditions, it holds that for all $a\in\{1,\dots,d\}$, $g_a(x,T)=\partial_{x_a} g_0(x,T)$, and from the unique existence of solutions we get that for all $a\in\{1,\dots,d\}$, $g_a(x,t)=\partial_{x_a} g_0(x,t)$ for all $t\leq T$, i.e. $(g_1,\dots,g_d)^T$ obtained as solutions of the ODE system is actually the gradient of $g_0$ and thus $\bar{f}$.
\end{proof}

Given the existence and uniqueness of $\bar{f}$, the existence and uniqueness of $\bar{w}$ satisfying \eqref{eqn:adjoint_samew_wdyn} follows immediately since $\bar{w}$ satisfies a linear ODE.

\subsection{Optimal controls with box constraints}\label{sec: pointwise optimal control}

For optimal control problems with box constraints, the variational inequality can be used to give analytic information on the optimal control, see \cite{troltzsch2010optimal} for details. In the case where $d=2$, the variational inequality \eqref{eq:var_ineq_samew}, can be simplified in the following way:
\begin{equation}\label{eq: variational inequality d=2}
    \int_0^T\left(\frac{\nu}{d}\begin{pmatrix}
        I_1^*\\I_2^*
    \end{pmatrix}+\frac{1}{d}(\bar{w}_2^*-\bar{w}_1^*)\begin{pmatrix}
        w_2^*\\-w_1^*
    \end{pmatrix}\right)\cdot(I-I_*)\, dt\geq 0,
\end{equation}
where $w_1^*, w_2^*\geq 0$ and $0\leq I(t)\leq 1$ for all $t\geq 0$. Then, applying standard theory for pointwise descriptions of optimal control problems, we have the following description for the optimal control in the unregularised case (where $\nu=0$),
\begin{equation*}
    I_*(t) = \begin{cases}
        (1,0)^T &\text{if }\bar{w}_2^*(t)-\bar{w}_1^*(t)<0,\\
        (a,b)^T & \text{if } \bar{w}_2^*(t)-\bar{w}_1^*(t)=0,\\
        (0,1)^T &\text{if }\bar{w}_2^*(t)-\bar{w}_1^*(t)>0,
    \end{cases}
\end{equation*}
where $a,b$ take values in the interval $[0,1]$. Furthermore, for $\nu>0$, we have the following characterisation for the control,
\begin{equation*}
    I_*(t) = \begin{cases}
        (a,0)^T &\text{if }\bar{w}_2^*-\bar{w}_1^*<0,\\
        (0,b)^T &\text{if } \bar{w}_2^*-\bar{w}_1^*>0,\\
        (0,0)^T &\text{if }\bar{w}_2^* -\bar{w}_1^* = 0,
    \end{cases}
\end{equation*}
where
\begin{equation*}
    a = \text{Proj}_{[0,1]}\left(-\frac{1}{\nu}(\bar{w}_2^*-\bar{w}_1^*)w_2^*\right), \quad \text{and}\quad b = \text{Proj}_{[0,1]}\left(\frac{1}{\nu}(\bar{w}_2^*-\bar{w}_1^*)w_1^*\right).
\end{equation*}
Note that as $\nu\to\infty$ and we approach a regularisation dominated regime, we have $a, b\to 0$. Our description shows us that for the regularised problem, $\nu>0$, the control is always on the boundary of the interval $[0,1]^2$. For general dimension $d$, the manipulation used to simplify the variational inequality to equation \eqref{eq: variational inequality d=2} cannot be generalised and so we cannot give such a strong characterisation of the control. Explicitly calculating a control via the pointwise description involves solving the forward and adjoint system over $[0,T]$ many times. In order to reduce this computational burden, in the following section we will consider the optimal control problem over a reduced prediction horizon.

\subsection{Computational experiments for variance control}\label{sec:numerics}
We will now explore the dynamics of our system with numerical simulations. The code for all simulations can be found in the GitHub repository \cite{Glendinning_Controlling_Multidimensional_Opinion}, where you will also find animations of the numerical simulations.
The numerical scheme used to solve the forward equation is based on \cite{bailo_convergence_2020,bailo_fully_2020} and can be found in Appendix \ref{app: forward scheme}. The derivation of the corresponding backward scheme for the adjoint equation from the discrete Lagrangian can be found in Appendix \ref{sec: backward-numerics}. We accelerate the computation of the convolution integral in equation \eqref{eq:pde} by noting that we only need to evaluate it over the interaction diamonds, discussed in Section \ref{sec: geometric interpretation}, whose shapes are invariant to translations of opinion variable $x$.

\paragraph{Control algorithm}
We first discretise the time interval $[0,T]$ into $N_T+1$ time-steps, $0=t^0< t^1< ...< t^{N_T}=T$ with step-size $\Delta t = \frac{T}{N_T+1}$. We consider a model predictive control strategy with a prediction horizon of $K$ steps. We solve the forward problem for $K$ time-steps with constant control $I$, then solve backward from the terminal conditions $\bar{f}^{n+K}=0$, $\bar{w}^{n+K}=0$ to obtain adjoint variables at intermediary values and calculate the discrete gradient $\nabla\hat{J}^n$. Since on our discrete subproblem, the control $I$ is held constant over the time interval $[t^n, t^n+K\Delta t ]$, our gradient (see equation \eqref{eq: reduced cost functional }) is
\begin{equation}\label{eq: discrete gradient}
    \nabla\hat{J}^n(I^n) = \Delta t\sum_{k=n}^{n+K}\left(-\frac{1}{d}(\bar{w}^k - \mathbf{1}(w^k \cdot\bar{w}^k)) + \frac{\nu}{d}I^n\right).
\end{equation}
The full algorithm with Armijo-Goldstein step-size gradient descent (see \cite{sun2006optimization}) can be found in Algorithm \ref{alg:gradient descent}. In Algorithm \ref{alg:gradient descent}, $\text{Proj}_{[0,1]^d}([\cdot])$ denotes the projection of $[\cdot]$ onto the domain $[0,1]^d$. Furthermore, a schematic of the algorithm can be found in Figure \ref{subfig: running cost algorithm}.

\begin{algorithm}
    \caption{Gradient descent predictive control running cost}\label{alg:gradient descent}
    \begin{algorithmic}[1]
    \State \textbf{Inputs:} Time horizon $K$, grid size $N>0$, step-size $0<\Delta t<1$ and number of time-steps $N_T+1$. Discretised initial conditions $f^0\in\mathbb{R}^{N^d}$ and $w^0\in[0,1]^d$ with $\sum_aw_a^0 = 1$ and initial guess of control at time zero, $I^0_0\in[0,1]^d$. Initial gradient descent step-size $\tau$, Armijo parameter $\gamma\in(0,1)$, tolerance for gradient descent $\text{tol}$, maximum number of gradient descent steps $k_{\max}$.
    \For{$n=0, ...., N_T-1$}
        \State Solve forward problem \eqref{eq:pde} and \eqref{eq:ODE-for-w} with $I=I^n_0$ a constant for $K$ time-steps.\label{algstep:1}
        \State Solve backward problem \eqref{eqn:adjoint_samew} and \eqref{eqn:adjoint_samew_wdyn} with terminal conditions $\bar{f}^{n+K}=0$ and $\bar{w}^{n+K}=0$.
        \State Calculate gradient, $q_n = \nabla\hat{J}^n(I^n_0)$ according to \eqref{eq: discrete gradient} with adjoint and forward variables.
        \While{$\hat{J}\left(\text{Proj}_{[0,1]^d}[I_0^n - \tau q_n]\right)\geq \hat{J}(I_0^n)-\gamma\tau\left\|q_n\right\|^2$}
        \State $\tau = \tau/2$.
        \EndWhile
        \While{$\hat{J}\left(\text{Proj}_{[0,1]^d}[I_0^n - \tau q_n]\right)<\hat{J}(I_0^n)-(1-\gamma)\tau\left\|q_n\right\|^2$}
        \State $\tau = 2\tau$
        \EndWhile\label{algstep:2}
        \State Set $I_1^n = \text{Proj}_{[0,1]^d}[I_0^n - \tau q_n]$ and $k=0$
        \While{$\frac{|\hat{J}(I_{k+1}^n) - \hat{J}(I_k^n)|}{|\hat{J}(I_k^n)|}>\text{tol}$ \textbf{and} $k<k_{\max}$}
        \State Repeat steps \ref{algstep:1} to \ref{algstep:2} with $I_{k+1}^n$.
        \State $k=k+1$
        \EndWhile
        \State Set $I^n = I^n_{k+1}$, calculate $f^{n+1}$ and $w^{n+1}$ with $I^n$. 
        \State Set $I^{n+1}_0 = I^n$.
    \EndFor
    \end{algorithmic}
\end{algorithm}

In choosing a prediction horizon $K$, we need to balance the computational cost of solving the forward and backward system for more time-steps against the gain from having more information about the trajectory of the system and thus being able to make a better prediction. We will see in Section \ref{sec: different Vopt} that different prediction horizons can result in different control selections and therefore some prediction horizons achieve their goal more efficiently or get closer to their goal than others.

\subsection{Results}\label{sec: results one influencer}

In our numerical results, we consider only the case where $d=2$. Throughout, we will take $\phi$ to be a smoothed bounded-confidence kernel with compact support on $[0,r_2]$ and $\phi(r)=1$ for $r<r_1$ with $r_1<r_2$ \cite{bartel2026multi,nugent2025opinion}. In this section, we will consider an initial condition on $f(x,0)$ that is uniform in $x_1,x_2$. An example with a non-symmetric initial condition on $f$ will be discussed in Section \ref{sec: maximise variance}. 

\subsubsection{Controlling to a single cluster with no regularisation}\label{sec: results var0reg0}

For our first numerical experiment, we will take $\nu=0$ and $\mathbb{V}_{\text{des}}=0$, corresponding to controlling the system to consensus.

\begin{figure}[htb!]
    \centering
    \begin{subfigure}[b]{0.45\textwidth}
        \centering
        \includegraphics[width=\textwidth]{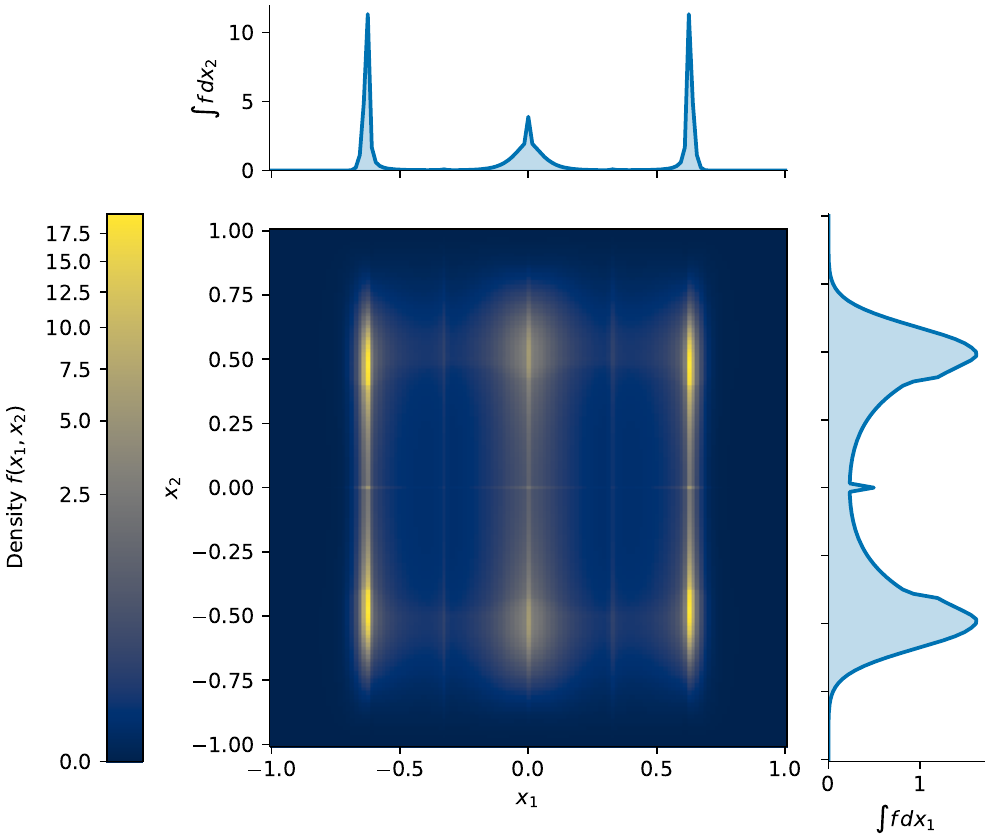}
        \caption{$t=40$}
        \label{subfig: panel1-one-cluster}
    \end{subfigure}
    \begin{subfigure}[b]{0.45\textwidth}
        \centering
        \includegraphics[width=\textwidth]{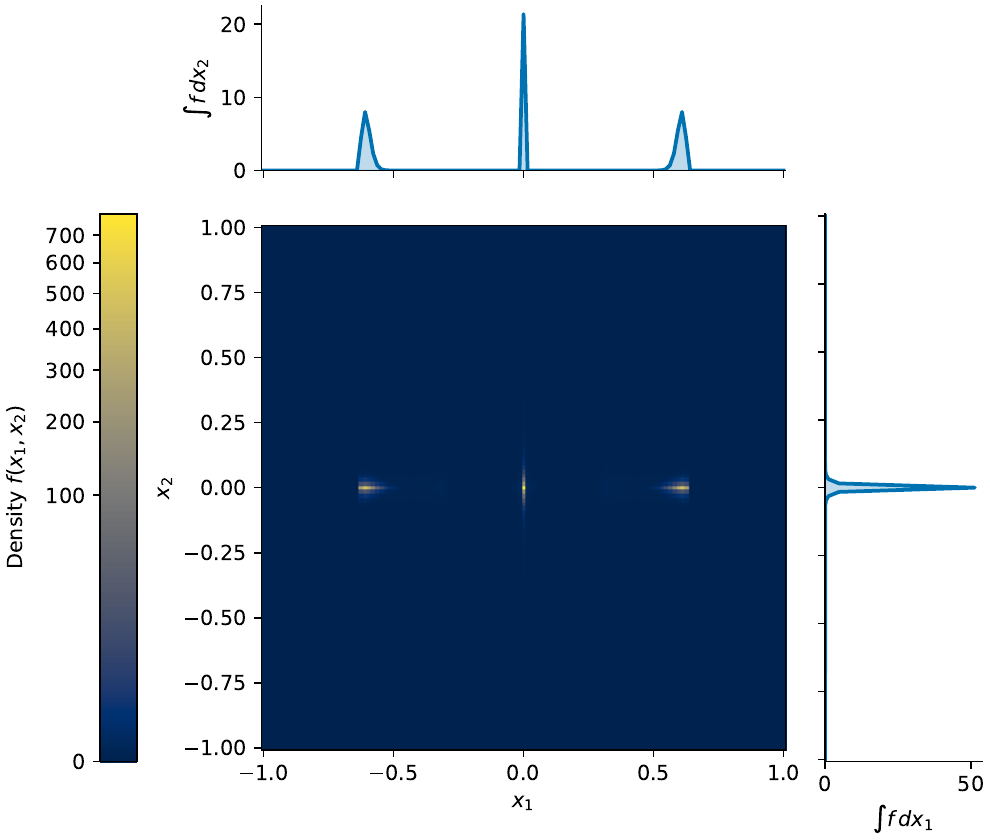}
        \caption{$t=105$}
        \label{subfig:line-of-clusters}
    \end{subfigure}
    \begin{subfigure}[b]{0.45\textwidth}
        \centering
        \includegraphics[width=\textwidth]{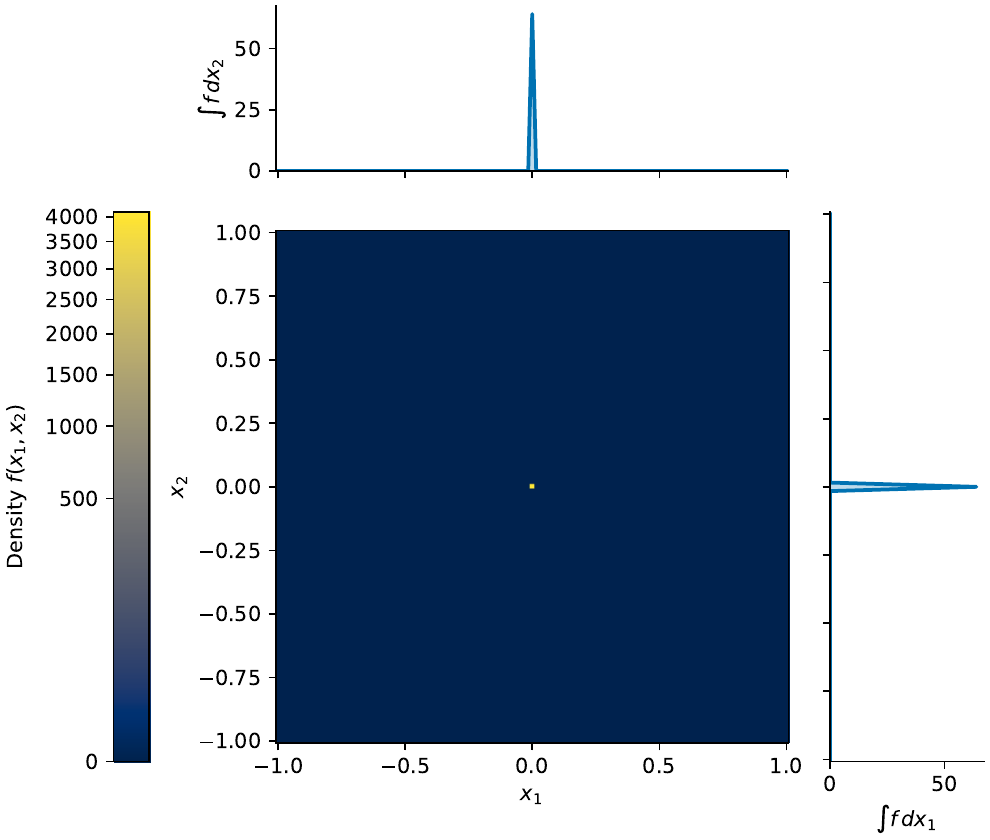}
        \caption{$t=180$}
        \label{subfig: one-cluster-var0reg0}
    \end{subfigure}
    \begin{subfigure}[b]{0.45\textwidth}
        \centering
        \includegraphics[width=\textwidth]{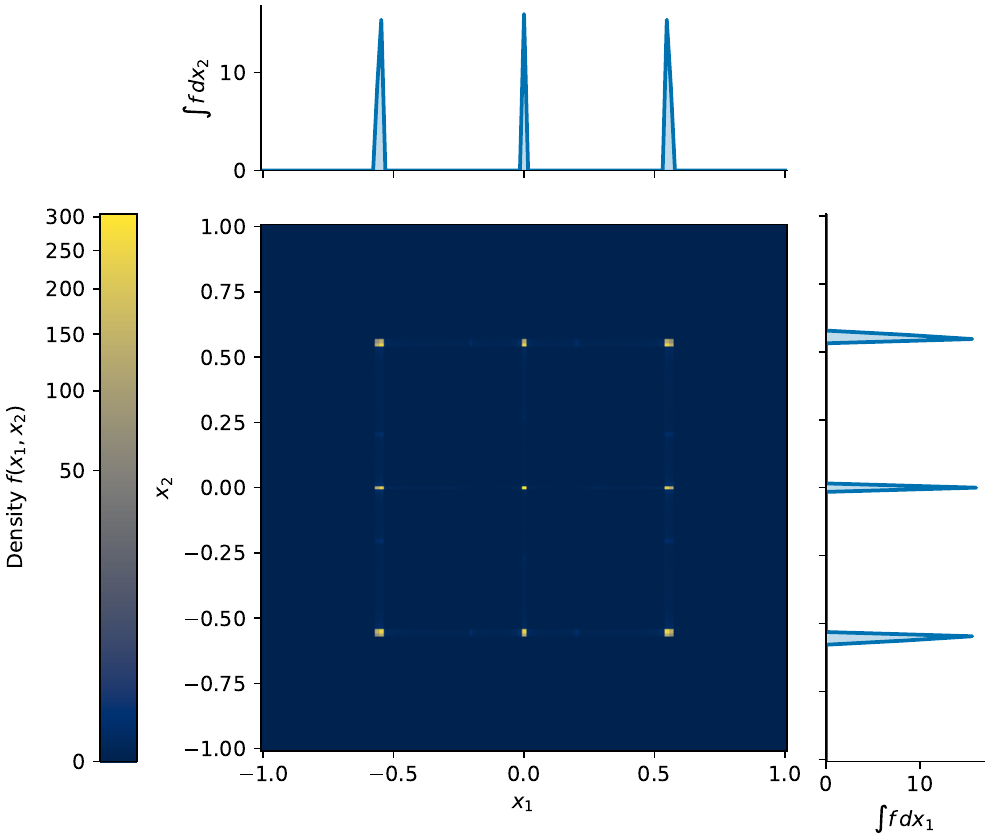}
        \caption{Uncontrolled steady state}
        \label{subfig: uncontrolled var0nu0}
    \end{subfigure}
    \caption{Evolution of controlled solution with $r_1 = 0.1$, $r_2 = 0.4$. Here, we start with a uniform initial condition in $x$ for the opinion density and $w(0) = (0.5, 0.5)^T$. In each panel, we plot the two-dimensional density in $x_1$ and $x_2$ along with the marginal densities $\int f(x_1, x_2)\, \dd x_1$ and $\int f(x_1, x_2)\, \dd x_2$. Panels \ref{subfig: panel1-one-cluster}, \ref{subfig:line-of-clusters} and \ref{subfig: one-cluster-var0reg0} show three snapshots of the evolution of the controlled solution at times $t=40$, $t=105$ and $t=180$. Panel \ref{subfig: uncontrolled var0nu0} shows the steady state of the uncontrolled solution, i.e., the steady state of \eqref{eq:pde} with $I(t)\equiv(0,0)^T$. We take $K=20$ in Algorithm \ref{alg:gradient descent}, $\Delta t = 0.1$, $N=129$ and $\tau = 10^3$ to counteract the small gradients we obtain. We initialise our control such that $I(0)=(1,0)^T$.}
    \label{fig:no-reg-var0-goal-density}
\end{figure}

\begin{figure}[htb!]
    \centering
    \begin{subfigure}[b]{0.30\textwidth}
        \centering
        \includegraphics[width=\textwidth]{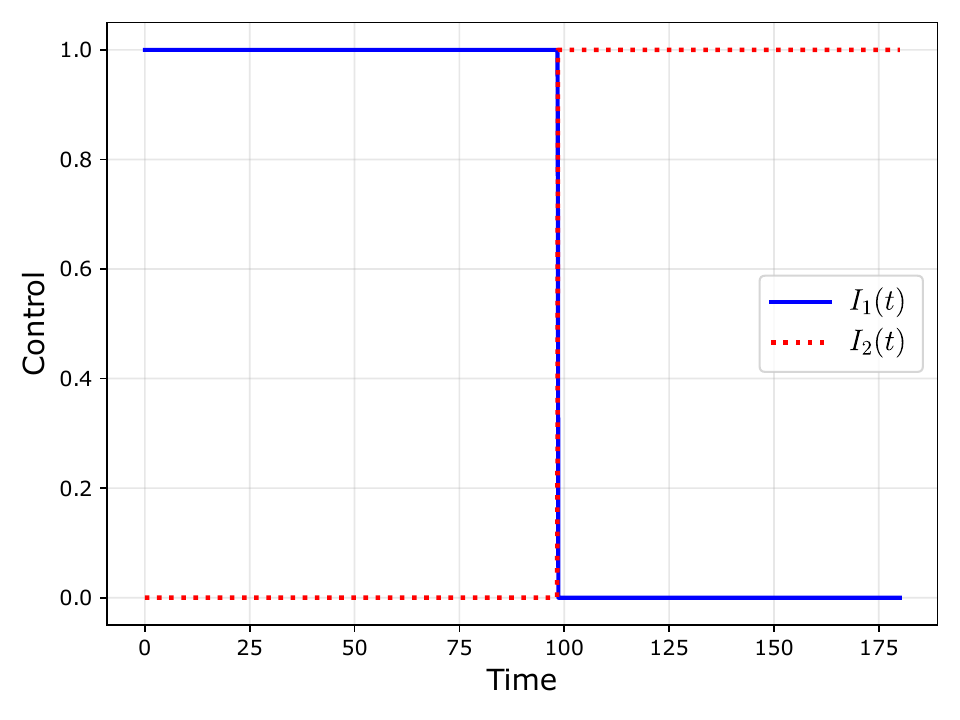}
        \caption{Controls}
        \label{subfig:controls-var0-reg0}
    \end{subfigure}
    \begin{subfigure}[b]{0.30\textwidth}
        \centering
        \includegraphics[width=\textwidth]{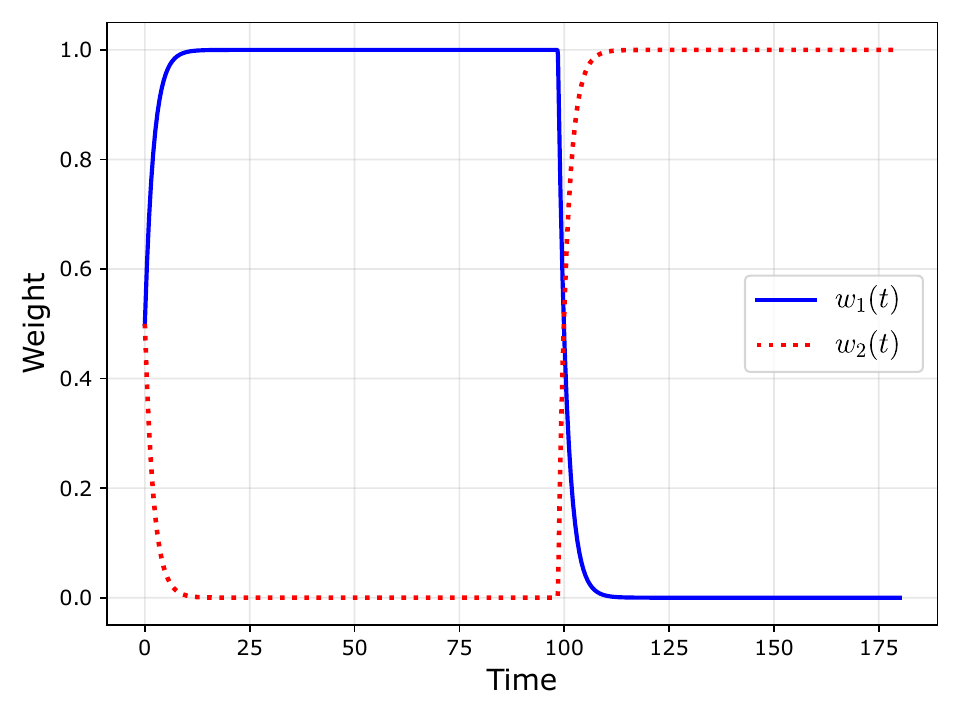}
        \caption{Weights}
        \label{subfig:weights-var0-reg0}
    \end{subfigure}
    \begin{subfigure}[b]{0.30\textwidth}
        \centering
        \includegraphics[width=\textwidth]{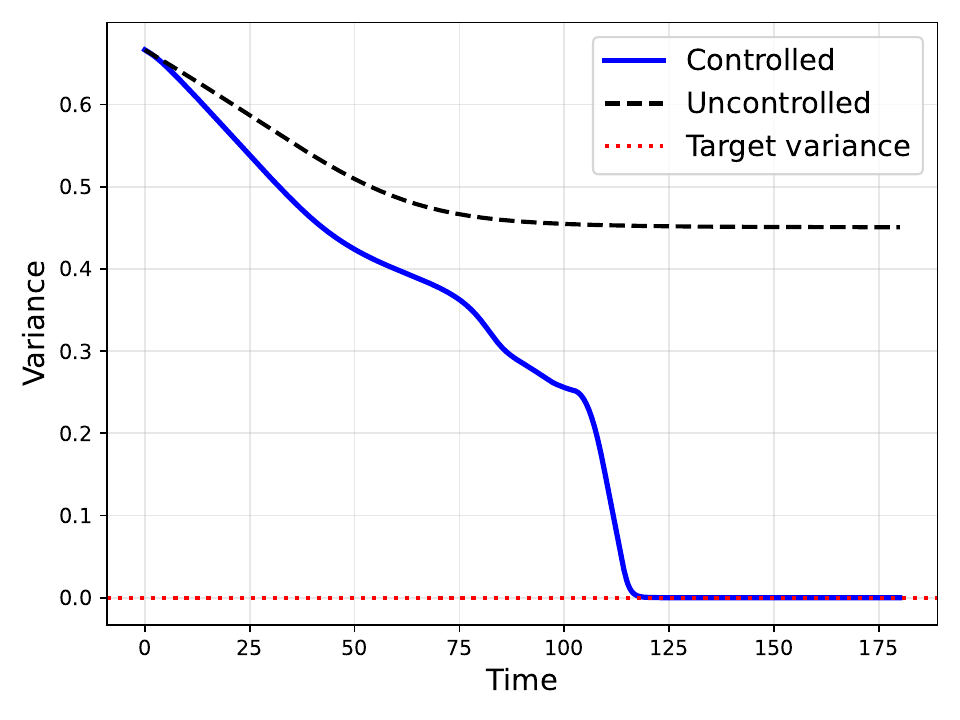}
        \caption{Variance}
        \label{subfig:variance-var0-reg0}
    \end{subfigure}
    \caption{Figure \ref{subfig:controls-var0-reg0} shows the controls obtained by Algorithm \ref{alg:gradient descent} corresponding to the controlled solution in Figure \ref{fig:no-reg-var0-goal-density}. We see the solver switches between $I=(1,0)^T$ and $I=(0,1)^T$ once some critical time is reached. Figure \ref{subfig:weights-var0-reg0} shows the weights corresponding to the ODE \eqref{eq:ODE-for-w} with the optimal control. We see that the weights follow the control closely. Figure \ref{subfig:variance-var0-reg0} shows a comparison of the evolution of the variance of the controlled and uncontrolled solutions relative to the target variance. We see that while the uncontrolled system reaches some constant variance close to $0.45$, the controlled system reaches variance of order $10^{-7}$ by time $t=150$. The small bumps in the decrease of the variance correspond to shifting between configurations seen in Figure \ref{fig:no-reg-var0-goal-density}.}
    \label{fig:no-reg-var0-goal-controls}
\end{figure}

\begin{figure}[htb!]
    \centering
    \begin{subfigure}[b]{0.45\textwidth}
        \centering
        \includegraphics[width=\textwidth]{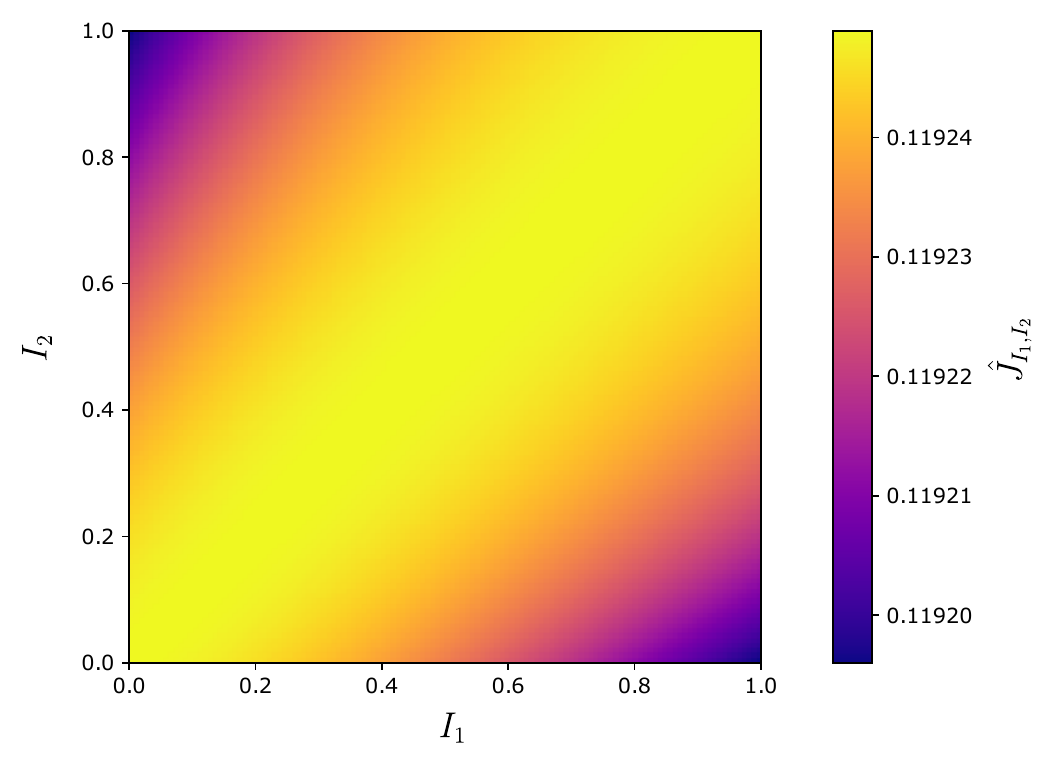}
        \caption{$\hat{J}_{I_1,I_2}(t)$ when $t=0$}
        \label{subfig:cost-landscapes-t0}
    \end{subfigure}
    \begin{subfigure}[b]{0.45\textwidth}
        \centering
        \includegraphics[width=\textwidth]{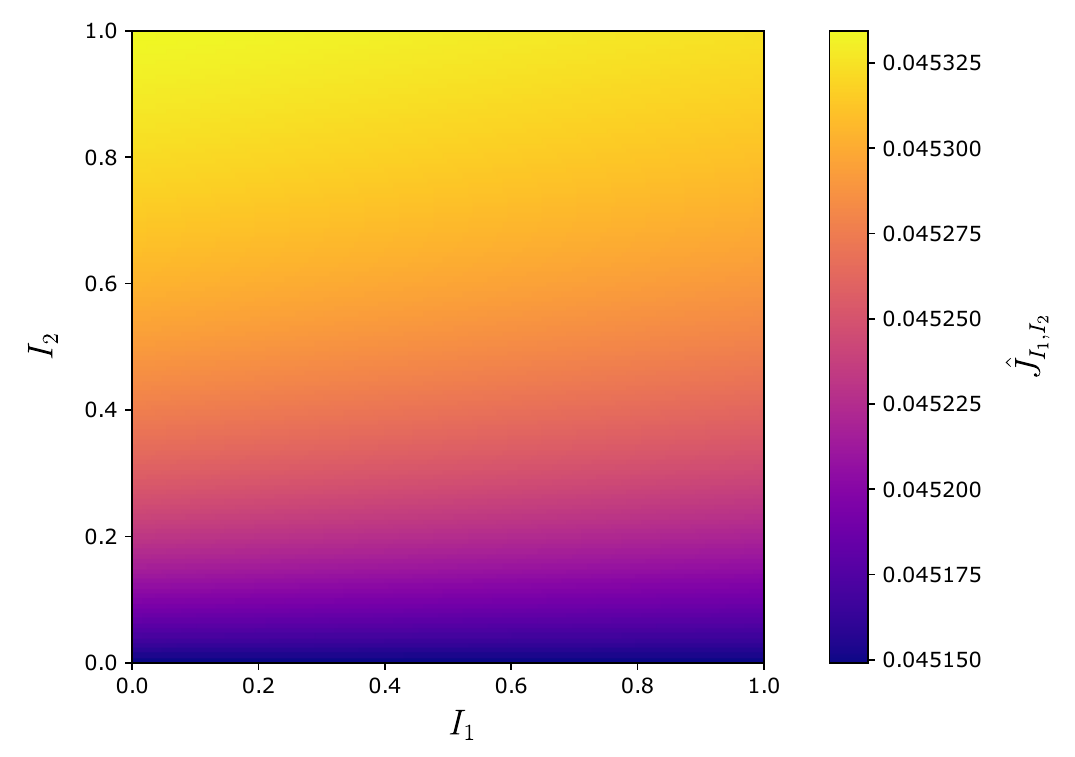}
        \caption{$\hat{J}_{I_1,I_2}(t)$ when $t=55$}
        \label{subfig:cost-landscapes-tmid}
    \end{subfigure}
    \caption{Cost landscapes of the discrete reduced cost function $\hat{J}_{I_1,I_2}(t)$ where we allow our control to see 20 time-steps worth of information. Figure \ref{subfig:cost-landscapes-t0} shows the initial cost landscape of the optimal control problem (when $t=0$), with the two minima at $I=(1,0)^T$ and $I=(0,1)^T$ clearly visible. Figure \ref{subfig:cost-landscapes-tmid} shows the cost landscape when the dynamics in $w$ are asymptotically approaching $w=(1,0)^T$ and we see a line of minima along $I = (\mathcal{I},0)^T$ for $\mathcal{I}\in[0,1]$.}
    \label{fig:no-reg-var0-goal-cost-landscapes}
\end{figure}

Beginning with an initial condition on $f(x,t)$ uniform in $\Omega=[-1,1]^d$, Figure \ref{fig:no-reg-var0-goal-density} shows the optimal solution where $I(0)=(1,0)^T$. Figures \ref{subfig:controls-var0-reg0} and \ref{subfig:weights-var0-reg0} show the corresponding controls and weights respectively. We see that initially the solution contracts along the $x_2$ direction since we converge to a very low importance weight in topic 2 so there is eventually no disagreement in this topic. Once a single line of clusters appears in the $x_1$ direction, as seen in Figure \ref{subfig:line-of-clusters}, the control switches to $I=(0,1)^T$ (see Figure \ref{subfig:controls-var0-reg0}) so topic 1 is now relatively unimportant and the clusters along the $x_1$ line merge. Eventually we are left with a single cluster and the variance reaches 0, as seen in Figures \ref{subfig: one-cluster-var0reg0} and \ref{subfig:variance-var0-reg0}. In contrast, in the uncontrolled case where $I=(0,0)^T$ throughout the simulation, there are multiple clusters in the steady state, as seen in Figure \ref{subfig: uncontrolled var0nu0}. To reach the controlled steady state shown in Figure \ref{subfig: one-cluster-var0reg0}, we could have easily begun with contracting in the $x_1$ direction first by taking $I=(0,1)^T$, obtaining a line of clusters along the $x_2$ axis, and then switching to $I=(1,0)^T$ and contracting in the $x_2$ direction. In terms of the plots seen in Figure \ref{fig:no-reg-var0-goal-density}, we would obtain similar results but the heat-maps would be flipped by $90$ degrees. To see this, we define the discrete reduced cost function $\hat{J}_{I_1,I_2}(t)$ to be the to be the running cost accumulated by using constant control $(I_1,I_2)^T$ for $K$ time-steps from time $t\geq0$. Figure \ref{subfig:cost-landscapes-t0} demonstrates the non-uniqueness of solutions at time $t=0$ by plotting the discrete cost function as a function of $I_1,I_2$. Minima at $I=(1,0)^T$ and $I=(0,1)^T$ can clearly be seen. Darker colours correspond to values of low cost whereas light colours correspond to values of high cost.

When the weight dynamics have begun to converge to the controls $I=(1,0)^T$ or $I=(0,1)^T$, we see that the reduced cost has minima along the lines $I=(\mathcal{I},0)^T$ and $I = (0,\mathcal{I})^T$ respectively for $\mathcal{I}\in[0,1]$. This is demonstrated by the cost landscape in Figure \ref{subfig:cost-landscapes-tmid}. We can see this analytically, here taking the case where $w=(1,0)^T$, through the calculation 
\begin{align*}
    \nabla_I\hat{J}(I) &= -\frac{1}{d}\left(\bar{w} - \mathbf{1}(w \cdot\bar{w})\right)\\
    &=-\frac{1}{d}\left(\begin{pmatrix}
        \bar{w}_1\\ \bar{w}_2
    \end{pmatrix} - \begin{pmatrix}
        \bar{w}_1\\ \bar{w}_1
    \end{pmatrix}\right)\\
    & = -\frac{1}{d}\begin{pmatrix}
        0\\ \bar{w}_2 - \bar{w}_1
    \end{pmatrix}.
\end{align*}
Hence, if $\bar{w}_2-\bar{w}_1 < 0 $ then the steepest descent direction points straight down and any point on the line $I = (\mathcal{I},0)^T$ is a minimum. On the other hand, if $\bar{w}_2-\bar{w}_1>0$ then the steepest descent direction is straight up. Note that these conditions are equivalent to those given in Section \ref{sec: pointwise optimal control}. This characterisation of the gradient is reflected in the controls obtained in Figure \ref{subfig:controls-var0-reg0}. When the control switching occurs, around $t=98$, due to the locality of the gradient we have $I=(1,1)^T$ despite the true minimum being $I = (0,1)^T$.

\rem{For the interaction function considered in Figure \ref{fig:no-reg-var0-goal-density}, the control achieves a single cluster. However, there do exist interaction functions for which control to a single cluster is not possible under this control formulation. For example, taking a smoothed bounded confidence kernel with $r_1=0.1$ and $r_2=0.3$, (a smaller confidence radius than that considered in Figure \ref{fig:no-reg-var0-goal-density}) the control that minimises the variance gives us a steady state with variance 0.418. This is due to the fact that there are limitations on the sizes of the interaction diamonds discussed in Section \ref{sec: geometric interpretation}. Indeed, when $d=2$ the interaction distance (height/width of the diamond) is maximised in direction 1 by taking $w=(0,1)^T$, resulting in two individuals interacting if $|x_1-y_1|<\frac{r_2}{\beta}$. This limits the control we can have over the opinion distribution by only directly affecting the opinion weights.}\normalfont

The strategy observed here demonstrates that if a media source makes a topic extremely important relative to other topics, people in the population are willing to compromise on less important subjects as long as they have a sufficiently similar opinion on the important topic. This achieves clustering in the important subject as people are unwilling to compromise but consensus on unimportant topics, as seen in the configuration in Figure \ref{subfig:line-of-clusters}. Consensus in both topics can then be achieved by making previously unimportant matters, on which the population has already reached consensus, important, as seen in the weights in Figure \ref{subfig:weights-var0-reg0} and the opinion density in Figure \ref{subfig: one-cluster-var0reg0}.

We note that there are similarities between our result and an experiment conducted in \cite{Balietti2021Reducing}. Authors show that when pointing out similarities between people (this is analogous to giving importance to topics where they have similar opinions), people are more likely to assimilate their opposing opinions. 

\subsubsection{Impact of regularisation}

In Section \ref{sec: results var0reg0} we assumed that there is no cost associated with the control $I$. If we are to interpret the control as forcing from news and media sources then this assumption is unrealistic as it is often expensive to fund advertising campaigns for example. By choosing $\nu>0$ in the cost functional \eqref{eq: cost functional control variance}, we can model the impact of these costs on the optimal control.

\begin{figure}[htb!]
    \centering
    \begin{subfigure}[b]{0.45\textwidth}
        \centering
        \includegraphics[width=\textwidth]{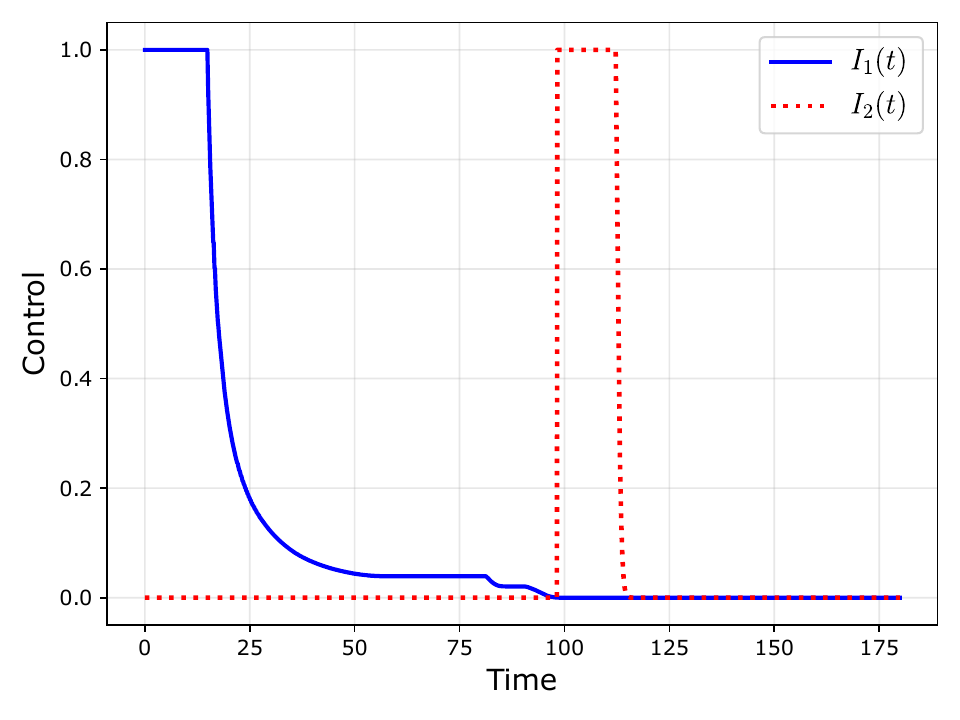}
        \caption{Controls}
    \end{subfigure}
    \begin{subfigure}[b]{0.45\textwidth}
        \centering
        \includegraphics[width=\textwidth]{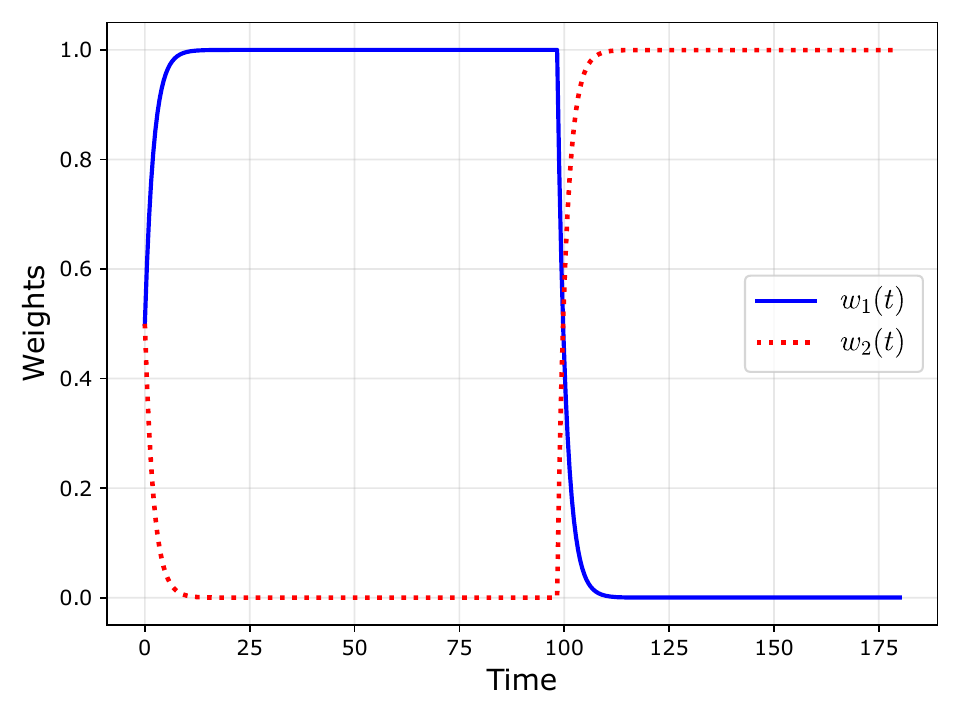}
        \caption{Weights}
    \end{subfigure}
    \caption{Controls and weights when $\mathbb{V}_{\text{des}} =0$, $\nu = 5\times 10^{-7}$ and $K=20$. We see that the weight dynamics are very similar to the weight dynamics under unregularised control however we can minimise the $l_2$ norm of the control by only using a large amount of control $I_2$ for a small number of time-steps. Once the weight dynamics have converged sufficiently close to $(0,1)^T$, the control can switch off and we retain the behaviour of the weight dynamics. The evolution of the density $f$ is similar to that seen in Figure \ref{fig:no-reg-var0-goal-density}.}
    \label{fig:nu-greater-then0-weightscontrol}
\end{figure}

Figure \ref{fig:nu-greater-then0-weightscontrol} shows the resulting controls and importance weights from applying our algorithm when $\nu = 5\times 10^{-7}$ and $\mathbb{V}_{\text{des}}=0$. As in the previous section, we take a prediction horizon $K=20$. The control starts identically to the unregularised control seen in Figure \ref{subfig:controls-var0-reg0}, taking $I=(1,0)^T$ but as the weight dynamics approach $w=(1,0)^T$ the algorithm exploits the non-uniqueness of control solutions seen in Figure \ref{subfig:cost-landscapes-tmid} and chooses to act with a cheaper control $I = (\mathcal{I},0)^T$ where $\mathcal{I}<1$. This maintains that the importance of topic 1 is increasing asymptotically towards 1 while the importance of topic 2 approaches 0. Because of this, the weight dynamics are almost identical to those seen in Figure \ref{subfig:weights-var0-reg0} at a cheaper cost. When the time comes where it is optimal to switch the importance of topics 1 and 2 in order to achieve the consensus seen in Figure \ref{subfig: one-cluster-var0reg0}, the control switches to $I=(0,1)^T$ until the weights are sufficiently close to $w=(0,1)^T$ where the control switches off completely as its goal has been achieved. The non-uniqueness in taking initial control $I(0)=(1,0)^T$ and $I(0)=(0,1)^T$ remains.

We note that throughout our simulation the optimal controls have the form $(\mathcal{I},0)^T$ or $(0,\mathcal{I})^T$ for $\mathcal{I}\in[0,1]$, i.e., our controls are on the boundary of the domain. This is consistent with our findings of the pointwise optimal of the regularised solution in Section \ref{sec: pointwise optimal control}, where controls were also restricted to the boundary.

We interpret our results to mean that if a media outlet has done some work to make a topic important, then it can maintain the importance of this topic simply by not allocating space to any other topic. When there is some cost imposed on the use of control, this is a cheaper method of control than that explored in Section \ref{sec: results var0reg0}. We also see from Figure \ref{fig:nu-greater-then0-weightscontrol} that jolting the system by using the control for a relatively short time period can have a very large impact on the system as a whole.

\begin{figure}[htb!]
    \centering
    \begin{subfigure}[b]{0.30\textwidth}
        \centering
        \includegraphics[width=\textwidth]{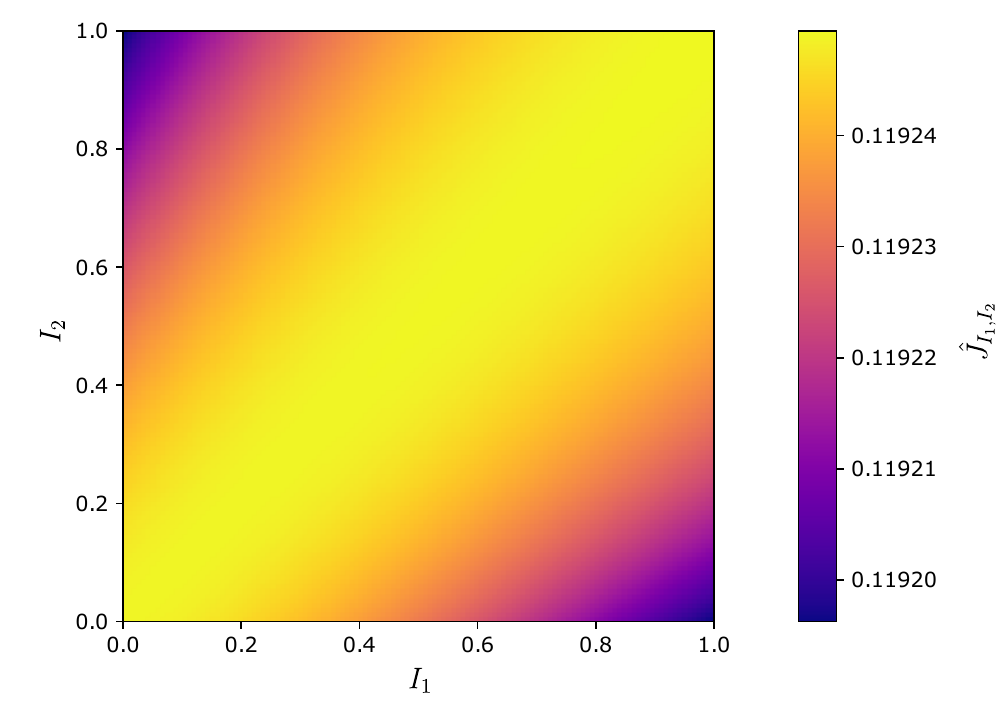}
        \caption{Initial cost $\nu = 5\times10^{-7}$}
        \label{subfig: initial cost nu07}
    \end{subfigure}
    \begin{subfigure}[b]{0.30\textwidth}
        \centering
        \includegraphics[width=\textwidth]{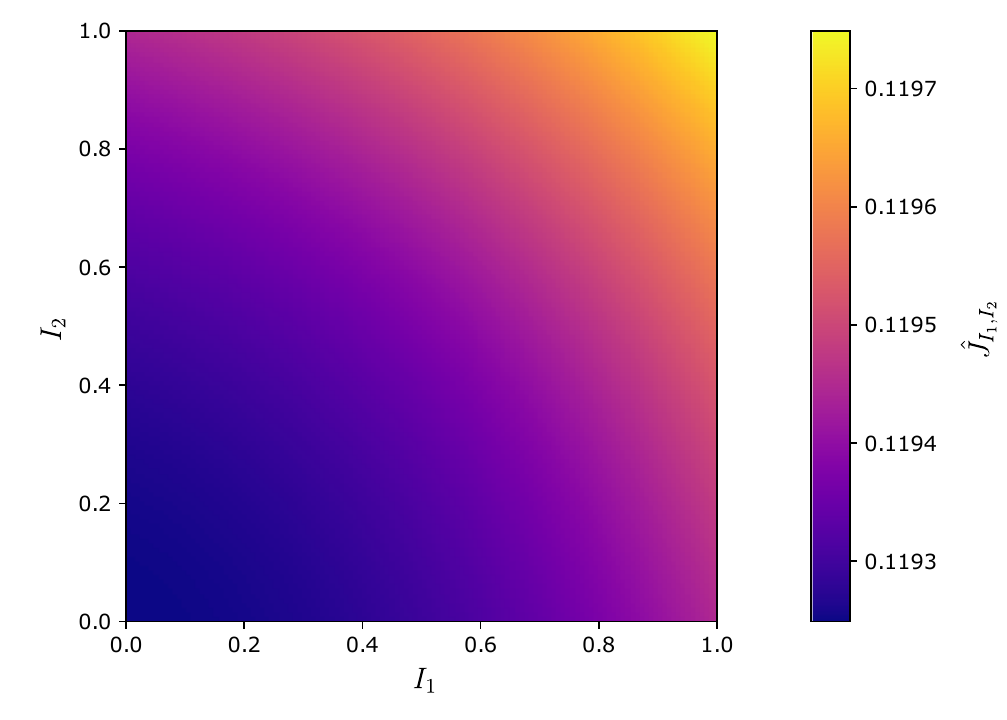}
        \caption{Initial cost $\nu = 5\times10^{-4}$}
        \label{subfig: initial cost nu04}
    \end{subfigure}
    \begin{subfigure}[b]{0.30\textwidth}
        \centering
        \includegraphics[width=\textwidth]{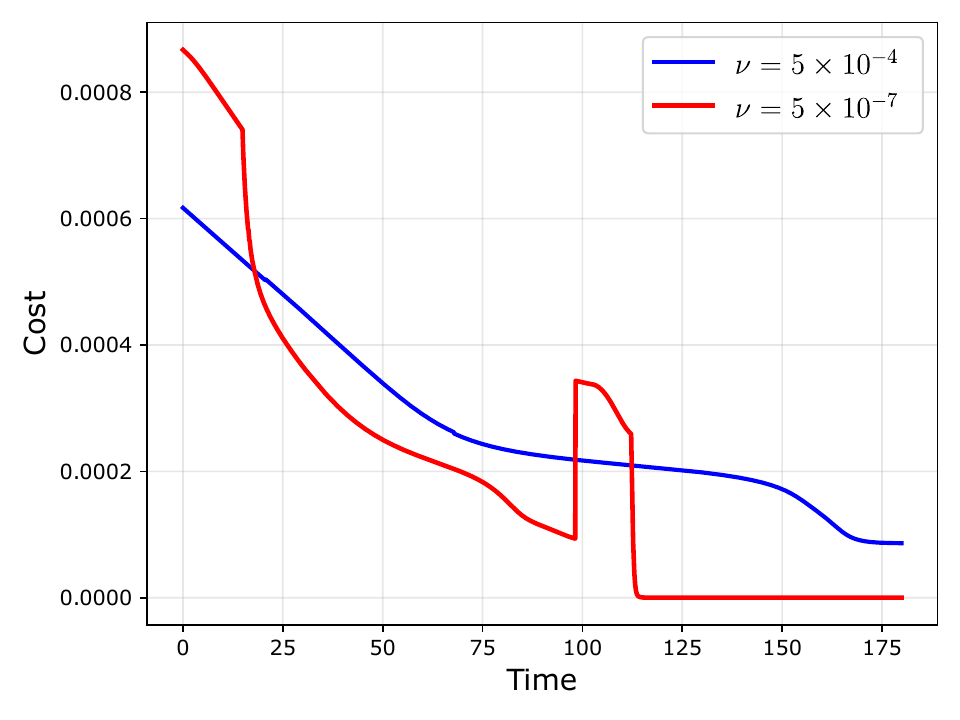}
        \caption{Running costs with $\nu = 5\times10^{-4}$}
        \label{subfig: comparison of running costs}
    \end{subfigure}
    \caption{Panels \ref{subfig: initial cost nu07} and \ref{subfig: initial cost nu04} show the discrete cost functions $\hat{J}_{I_1,I_2}$ for at time $t=0$ for regularisation parameters $\nu = 5\times10^{-7}$ (left) and $\nu = 5\times10^{-4}$ (middle) with $K=20$. Panel \ref{subfig: comparison of running costs} compares the running cost of the control found by Algorithm \ref{alg:gradient descent} for the two regularisation parameters. The running cost is calculated with $\nu = 5\times10^{-4}$.}
    \label{fig:nu-greater-then0-compare-nu}
\end{figure}

For larger values of $\nu$, we see that the cost of using control compared to the cost of decreasing the variance can be overpowering. Indeed, when $\nu=5\times10^{-4}$, the control remains at $I=(0,0)^T$ throughout a simulation. For these relatively small values of $\nu$, whether the control will be dominated by regularisation depends on prediction horizon used. In Figure \ref{fig:nu-greater-then0-compare-nu} we show the initial cost landscapes of the control under two regularisation parameters, $\nu = 5\times 10^{-7}$ (as seen in Figure \ref{fig:nu-greater-then0-weightscontrol}) and $\nu = 5\times10^{-4}$. Figures \ref{subfig: initial cost nu07} and \ref{subfig: initial cost nu04} show the cost landscapes at $t=0$ for the two regularisations with prediction horizon $K=20$. We see that when $\nu = 5\times10^{-7}$ we have familiar minimum at $I=(1,0)^T$ and $I=(0,1)^T$ whereas when $\nu = 5\times 10^{-4}$ the cost landscape has a unique minima at $(0,0)^T$. Figure \ref{subfig: comparison of running costs} shows the integrand of the cost functional \eqref{eq: cost functional control variance} for $t\in[0,T]$ for each of the simulations. The spikes we see in this figure for the line representing $\nu = 5\times10^{-7}$ correspond to the two peaks in the controls seen in Figure \ref{fig:nu-greater-then0-weightscontrol}. Calculating the integrals over the respective curves in Figure \ref{subfig: comparison of running costs}, (i.e., the value of the cost functional \eqref{eq: cost functional control variance} with $\nu = 5\times10^{-4}$) we see that the cost of the control found by our algorithm with $\nu = 5\times10^{-7}$ is $0.0380$, outperforming the control actually designed to minimise this particular cost functional which achieves a total cost of $0.0502$. Therefore, we have found a control that is an improvement on the one found by Algorithm \ref{alg:gradient descent} with $K=20$ and $\nu = 5\times10^{-4}$. We see in Figure \ref{subfig: comparison of running costs} that running cost of the control minimising the functional with $\nu = 5\times10^{-7}$ is greater than the cost associated with minimising the functional with $\nu = 5\times10^{-7}$ until $t=65$. Hence, we would only accept this control as optimal if we have a prediction horizon of $K=650$ which would incur extreme computational cost. This shows that choosing a prediction horizon $K$ that is not sufficiently large can give us a control that is sub-optimal.

Our results here suggest that if a method of control, for example advertisement, is very expensive then media with short prediction horizons are more likely to reject the use of advertisement, despite its positive effect in the future, if to the barrier of advertisement cost is too high.

\subsubsection{Controlling to multiple clusters}\label{sec: different Vopt}

In this section, we will consider non-zero values of $\mathbb{V}_{\text{des}}$ in equation \eqref{eq: cost functional control variance}, corresponding to controlling the opinion distribution to multiple clusters. This section will highlight the differences in performance of Algorithm \ref{alg:gradient descent} for differing prediction horizons, $K$. We will also see that due to the contracting nature of the dynamics, it is common to overshoot the desired variance if the control cannot look sufficiently far into the future.

\begin{figure}[htb!]
    \centering
    \begin{subfigure}[b]{0.30\textwidth}
        \centering
        \includegraphics[width=\textwidth]{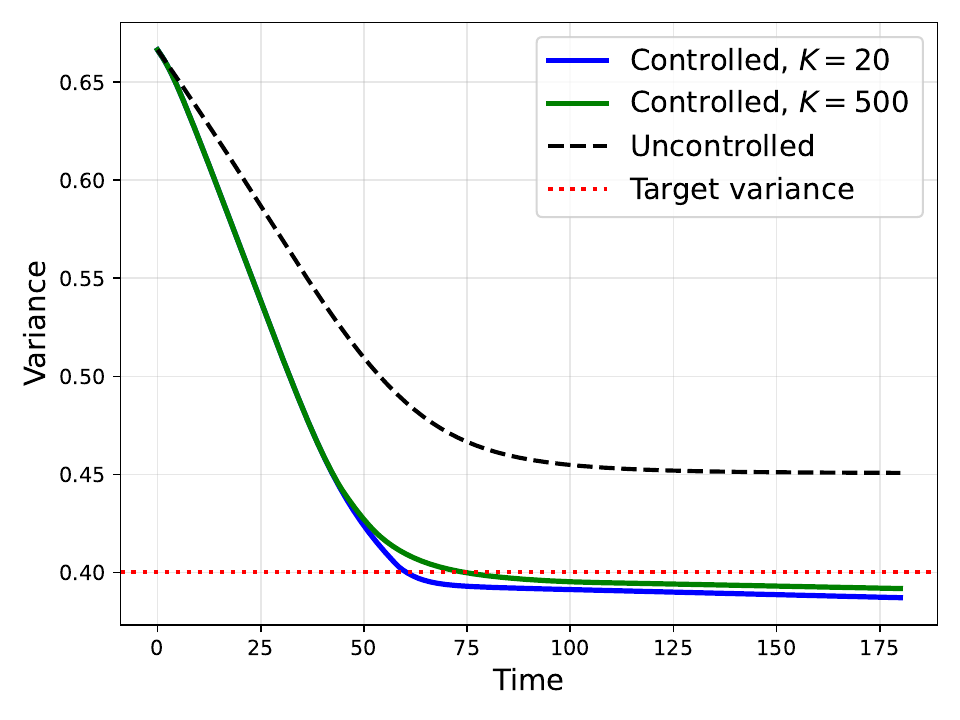}
        \caption{Variance}
    \end{subfigure}
    \begin{subfigure}[b]{0.30\textwidth}
        \centering
        \includegraphics[width=\textwidth]{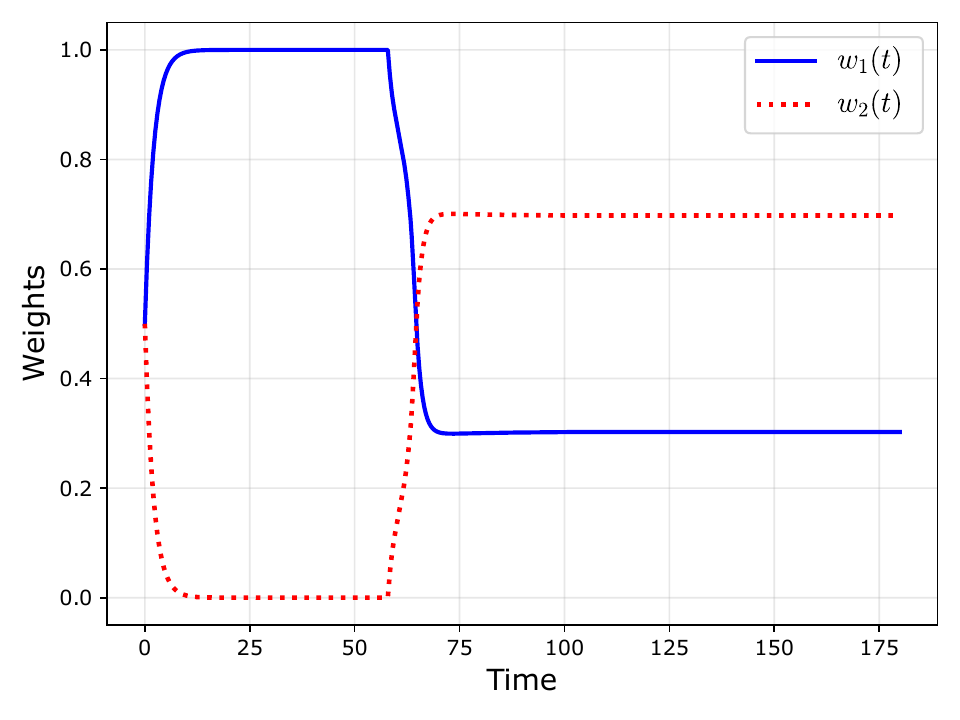}
        \caption{Weights, $K=20$}
    \end{subfigure}
    \begin{subfigure}[b]{0.30\textwidth}
        \centering
        \includegraphics[width=\textwidth]{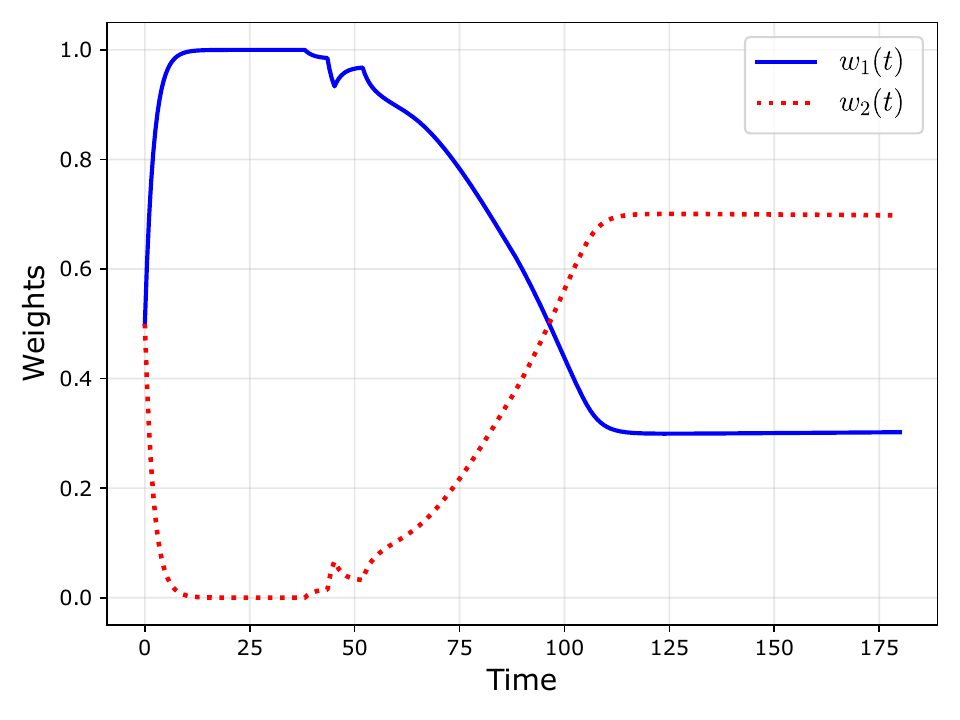}
        \caption{Weights, $K=500$}
    \end{subfigure}
    \caption{Variance and weight dynamics for two optimal controls -- one with prediction horizon $K=20$ and one with $K=500$. The desired variance is $\mathbb{V}_{\text{des}}=0.4$, $T=180$ and we take the regularisation parameter $\nu=0$.}
    \label{fig:var04_variance_and_marginals}
\end{figure}

Figure \ref{fig:var04_variance_and_marginals} displays the variance and weight dynamics of the numerical solution to the optimal control problem when we take prediction horizons $K=20$ and $K=500$. Recall that $\Delta t=0.1$ for our numerical simulations so a control with prediction horizon $K=20$ makes decisions at time $t$ based on information up to time $t+2$ whereas a control with $K=500$ bases its prediction on information up until $t+50$. Our desired variance is $\mathbb{V}_{\text{des}} = 0.4$ and we take regularisation parameter $\nu=0$. We see that the control with a longer prediction horizon, $K=500$, outperforms the control with a shorter prediction horizon in terms of distance to the desired variance. Neither control is able to find a steady state with $\mathbb{V}_{\text{des}} = 0.4$, but both perform much better than the uncontrolled solution.

The control and therefore the weight dynamics begin similarly to what is observed in Figures \ref{subfig:controls-var0-reg0} and \ref{subfig:weights-var0-reg0}, taking $I=(1,0)^T$ to create the fastest decrease in variance. They then change their strategies once the variance is sufficiently close to the desired variance. The timing of this is clearly dependent on the prediction horizon used, and is later for shorter prediction horizons. Hence, the initial control $I=(1,0)^T$ is held constant for a longer time when $K=20$ so greater clustering on the marginal over $x_2$ is observed. 
 
For both prediction horizons considered, the control overshoots the desired variance. In order to prevent this, we would need to either take an even longer prediction horizon at significant computational cost, or perform a full forward-backward-sweep of the system \cite{evans2005introduction}. We may also reformulate the control problem such that the cost functional depends on the final variance cost at time $T$ rather than the running cost over the interval $[0,T]$. This strategy would enhance the importance of the variance of the opinion distribution at time $t=T$ over the variance during the interval $[0,T]$. We will demonstrate the difference in respective controls and optimal trajectories in Section \ref{sec:costatend}. 

\section{Controlling clustering with terminal cost}\label{sec:costatend}

We now want to consider a cost functional where we only consider the variance at the final time (rather than the running cost discussed in Section \ref{sec: controlling variance}). This describes the case in which we only care about the clustering of people's opinions at a certain/final time, $T$, not throughout the entire time interval $[0,T]$. In this case the cost functional is
\begin{align}\label{eq:cost_at_end}
    J(f,I) := \frac{1}{4} |\mV[f(:,T)]-\mV_{\text{des}}|^2 + \frac{\nu}{2d}\intt \left\|I(t)\right\|^2 \, \dd t.
\end{align}

The corresponding optimality conditions of \eqref{eq:cost_at_end} subject to constraints \eqref{eq:pde} and \eqref{eq:ODE-for-w} are stated in the following theorem.
\thm{Let $(f_*, w_*, I_*)$ be a minimiser of  \eqref{eq:cost_at_end} subject to the constraints \eqref{eq:pde} and \eqref{eq:ODE-for-w}. Then the first order optimality condition is
\begin{align*}
    \int_0^T\left[\left(\frac{\nu}{d} I_* - \frac{1}{d}\left(\bar{w}_* - \mathbf{1}(w_*\cdot\bar{w}_*)\right)\right)\cdot(I - I_*)\right]\, \dd t\geq 0,
\end{align*}
for all $I\in U_{\text{ad}}$ where $U_{\text{ad}}=L^{\infty}\left([0,T],[0,1]^d\right)$ is an admissible set of controls and $\mathbf{1} = (1, \ldots 1) \in \mathbb{R}^d$. The adjoint variables $\bar{f}$ and $\bar{w}$ satisfy the following equations
\begin{subequations}
\begin{align}
    &\partial_t \Bar{f} + S_1(f,w)\cdot \nabla_x\Bar{f}-D_f(f)[\nabla\bar{f}]=0,\label{eqn:adjoint_samew_end}\\
    &\frac{\dd \bar{w}}{\dd t}=
    -\int_{\Omega}\int_{\Omega}(1-\beta)\left(|x-\hat{x}|\right) \left(\left(\phi'(p(x,\hat{x},w) \odot (\hat{x}- x)\right) \cdot \nabla \bar{f}\right) f(\hat{x},t) \, \dd \hat{x} f(x,t) \, \dd x +\frac{1}{d}\sum_{a=1}^d I_a \bar{w},    \label{eqn:adjoint_samew_wdyn_endcost}
\end{align}
\end{subequations}
where 
\begin{align*}
    S_1(f,w)=\int_{\Omega}\left(\phi_{x\hat{x}w}\odot (\hat{x}- x)\right)f(\hat{x},t) \, \dd \hat{x},
\end{align*}
and
\begin{align*}
    D_f(f)[\nabla\bar{f}] = \int_{\Omega}\phi_{x\hat{x}w}\odot(\hat{x}-x)\cdot\nabla_x\bar{f}(\hat{x},t)f(\hat{x},t)\, \dd\hat{x}.
\end{align*}
The adjoint equations are supplemented with the final time conditions \begin{align}\label{eq:adjoint_samew_end_terminalcond}
    \bar{f}(x,T)= -\mV[f(:,T)] - \mV_{\text{des}})\|x-\mE[f(:,T)]\|^2,
\end{align} and $$\bar{w}(T)=0.$$

Furthermore, denoting the control-to-state operator by $\mathcal{G}$, we define the reduced cost functional 
\begin{align*}
    \tilde{J}(I):= J(\mathcal{G}(I),I),
\end{align*}
which has gradient 
\begin{align}\label{eq: reduced cost functional cost at end}
    \nabla_I \tilde{J}(I) = \left( - \frac{1}{d} \left(\bar{w}- \mathbf{1}(w(t)\cdot\bar{w})\right)  + \frac{\nu}{d} I\right)\,.
\end{align}}\label{thm: optimality conditions, controlling variance cost at end}\normalfont

The proof and derivation of the optimality system for everything other than the adjoint equation is identical to Theorem \ref{thm: optimality conditions, controlling variance}. The derivation of the adjoint equation for $\bar{f}$ and the terminal condition can be found in Appendix \ref{sec:deriv_fbar_costatend}.

\begin{rem}
    Notice that for Lipschitz continuous $\phi$, the existence and uniqueness of a solution to \eqref{eqn:adjoint_samew_end} with terminal condition \eqref{eq:adjoint_samew_end_terminalcond} follows from Theorem \ref{thm:existenceadjoint}.
\end{rem}

\subsection{Computational experiments}

\paragraph{Control algorithm}
We consider a control strategy inspired by the receding horizon control studied in \cite{webber_solving_2026}. Similarly to the Algorithm described in Section \ref{sec:numerics}, we first discretise the time interval $[0,T]$ into $N_T+1$ time-steps. For a constant control $I$, we solve the forward problem from each time step $n$ with $H$ time-steps over the remaining interval, $[t^n,T]$. We then solve the adjoint system backwards from the terminal conditions $\bar{f}^{H}(x)=-(\mV[f^{H}] - \mV_{\text{des}})\|x-\mE[f^H]\|^2$ and $\bar{w}^{H}=0$ and calculate the discrete gradient $\nabla\tilde{J}^n$ given by
\begin{equation}\label{eq: discrete gradient cost at end}
    \nabla\tilde{J}^n(I^n) = \Delta t \left(-\frac{1}{d}(\bar{w}^{n} - \mathbf{1}(w^{n} \cdot\bar{w}^{n})) + \frac{\nu}{d}I^n\right).
\end{equation}
With this optimisation method, our approximation of the control becomes steadily better as we iterate through the time interval $[0,T]$. Indeed, when $t=0$ we are approximating the optimal control by a constant. Additionally, the step-sizes used to solve the forward and adjoint systems decrease exponentially in time. The initial step-size is the largest we considered and thus our approximation of the reduced gradient \eqref{eq: reduced cost functional cost at end} improves through successive time iterates. Figure \ref{fig:control algorithm comparison} compares this method to the one discussed in Section \ref{sec: controlling variance} for minimising the running cost. In particular, Figure \ref{subfig: terminal cost algorithm} gives a schematic for our chosen algorithm to minimise terminal cost. The reduced cost functions in Figure \ref{fig:control algorithm comparison}, when $t=n\Delta t$, are given by
\begin{align*}
    \hat{J}_I(t,t+\Delta K) &= \sum_{k=n}^{n+K}\left(\frac{1}{4K}|\mathbb{V}[f^k] - \mathbb{V}_{\text{des}}|^2 + \Delta t\frac{\nu}{2d}||I||^2\right),\\
    \tilde{J}_I(t,T) &= \frac{1}{4}\left|\mathbb{V}\left[f^H\right]-\mathbb{V}_{\text{des}}\right|^2 +\left( \frac{T-t\Delta t}{H-1}\right)\sum_{k=n}^{n+H}\frac{\nu}{2}||I||^2.
\end{align*}

\begin{figure}[!ht]
  \centering
  \begin{subfigure}[b]{\textwidth}
  \begin{subfigure}[b]{0.3\textwidth}
    \ctikzfig{figure1-nmpc}
  \end{subfigure}
  \begin{subfigure}[b]{0.3\textwidth}
    \ctikzfig{figure2-nmpc}
  \end{subfigure}
  \hspace{0.2cm}
  \begin{subfigure}[b]{0.3\textwidth}
    \ctikzfig{figure3-nmpc}
  \end{subfigure}
  \caption{Schematic for algorithm used to minimise the running cost \eqref{eq: cost functional control variance}.}
  \label{subfig: running cost algorithm}
  \end{subfigure}
  \hfill
  \begin{subfigure}[b]{\textwidth}
  \hspace{-1cm}
    \begin{subfigure}[b]{0.3\textwidth}
        \ctikzfig{figure1-finaltime}
    \end{subfigure}
    \hspace{1cm}
    \begin{subfigure}[b]{0.3\textwidth}
        \ctikzfig{figure2-finaltime}
    \end{subfigure}
    \hspace{0.2cm}
    \begin{subfigure}[b]{0.3\textwidth}
        \ctikzfig{figure3-finaltime}
    \end{subfigure}
    \caption{Schematic for algorithm used to minimise the terminal cost \eqref{eq:cost_at_end}.}
    \label{subfig: terminal cost algorithm}
  \end{subfigure}
  \caption{Comparison of algorithms used to minimise the running cost (a), and the terminal cost (b). For algorithm (a), each time-step we minimise the cost functional over the interval $[t,t+K\Delta t]$, then advance one time-step with the chosen control. For algorithm (b), each time-step we minimise the cost functional at an approximation the state of the system at the final time $T$ by taking $H$ time-steps of length $(T-t\Delta t)/(H-1)$. We then advance one time-step with the chosen control.}
  \label{fig:control algorithm comparison}
\end{figure}

We use Armijo step-size gradient descent for the optimisation. The full algorithm is very similar to Algorithm \ref{alg:gradient descent} but with the appropriate terminal condition and discrete gradient applied.

In choosing the number of time-steps per forward/backward solve, $H$, we need to balance the computational cost of solving the systems for more time-steps against the gain from having a more accurate prediction of $f$ at the final time and adjoint variables in order to calculate the gradient accurately.

\paragraph{Results}

We shall compare the success of controls found according to minimising the running cost functional \eqref{eq: cost functional control variance} and the final time cost functional \eqref{eq:cost_at_end}. For this we consider a prediction horizon $K=100$ for the running cost control and the number of discretisation points considered over $[t^n,T]$ to be $H=100$ for the terminal cost control. This ensures that we consider examples where the cost of calculating the control is similar (as calculating the gradient at each time-step requires the same number of steps in the forward/adjoint problem). Motivated by the discussion in Section \ref{sec: different Vopt} where the control minimising running cost performed poorly, we will consider a non-zero value of $\mathbb{V}_{\text{des}}$ and take the regularisation parameter $\nu=0$ to focus the control on achieving a particular variance. 

\begin{figure}[htb!]
    \centering
    \begin{subfigure}[b]{0.31\textwidth}
        \centering
        \includegraphics[width=\textwidth]{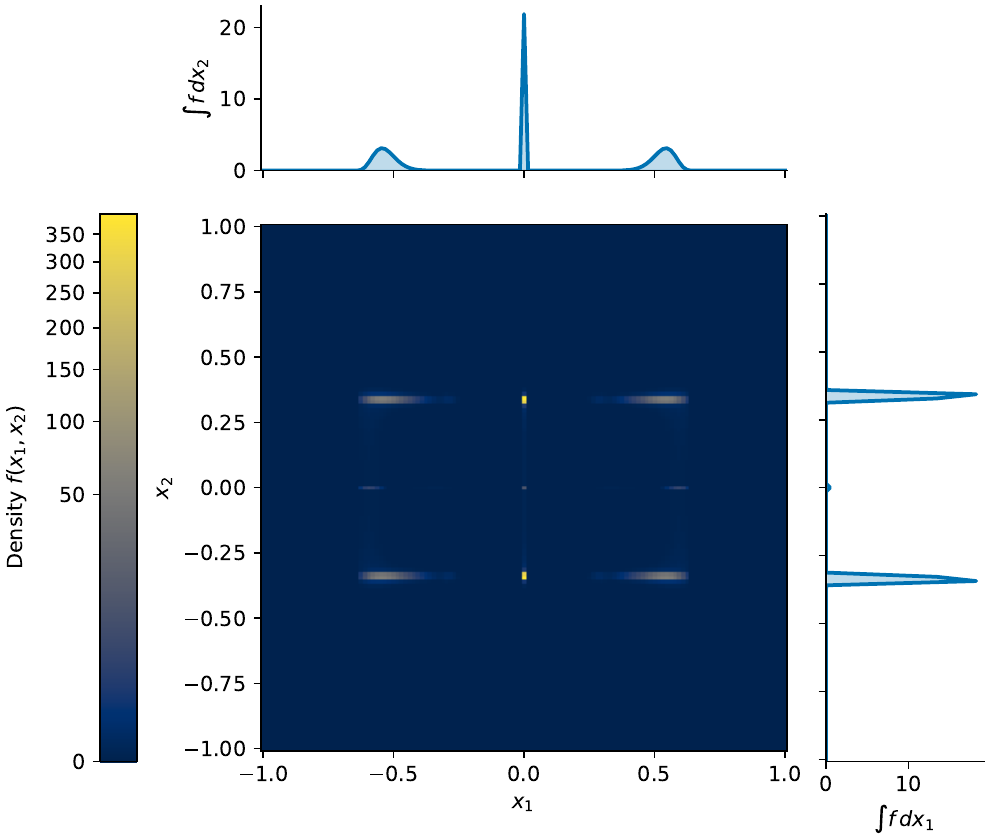}
        \caption{Final time cost}
        \label{subfig: final time cost density}
    \end{subfigure}
    \begin{subfigure}[b]{0.31\textwidth}
        \centering
        \includegraphics[width=\textwidth]{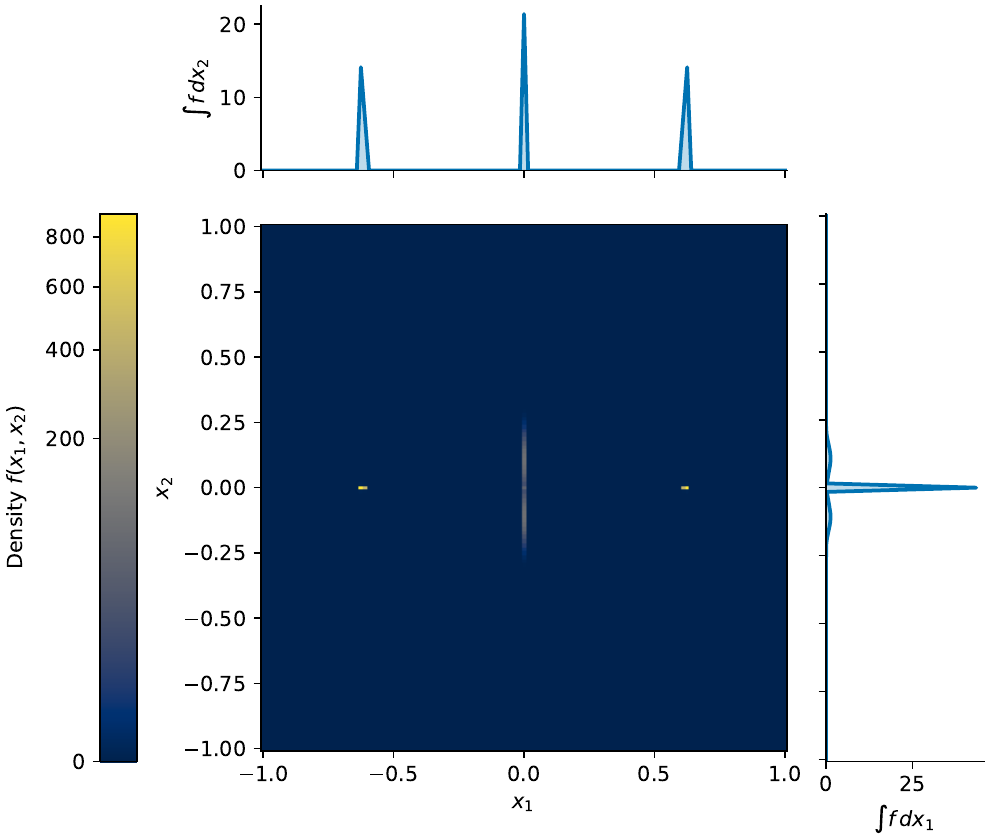}
        \caption{Running cost}
        \label{subplot: running cost density}
    \end{subfigure}
    \begin{subfigure}[b]{0.31\textwidth}
        \centering
        \includegraphics[width=\textwidth]{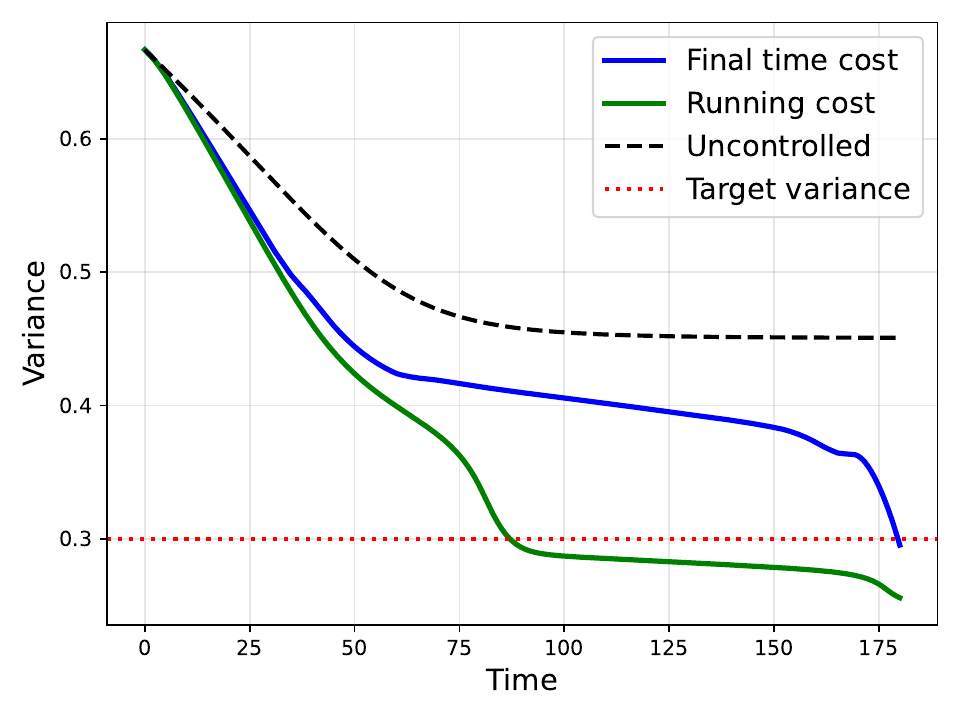}
        \caption{Variance trajectories}
        \label{subplot: running cost final cost variances}
    \end{subfigure}
    \caption{Densities and marginal densities of $f(x,T)$ where controls are calculated according to the final time cost functional \eqref{eq:cost_at_end} (left) and the running cost \eqref{eq: cost functional control variance} (centre). The variance trajectories of the corresponding solutions over $[0,T]$ are shown on the right. In both figures, we take $\mathbb{V}_{\text{des}}=0.3$ and have final time $T=180$. For the control minimising the running cost, we give a prediction horizon of $K=100$. For the control minimising the cost at time $T$, we solve over subintervals with $H=100$ time-steps each iteration.}
    \label{fig: compare cost at end running cost densities}
\end{figure}

Figure \ref{fig: compare cost at end running cost densities} shows the densities $f(x,T)$ and variance trajectories of the system under a control that minimises the running cost \eqref{eq: cost functional control variance} and the cost at $t=T$, \eqref{eq:cost_at_end} where $\mathbb{V}_{\text{des}} = 0.3$. In Figures \ref{subfig: final time cost density} and \ref{subplot: running cost density} we see that the opinion distributions at time $t=T$ are very different for the different cost functionals. It is clear from Figure \ref{subplot: running cost final cost variances} that the variance at time $t=T$ is indeed much closer to the desired variance when we use the final time cost functional as opposed to the running cost functional. The strategies for being close to the desired variance differ between the two control formulations. It is clear that when we seek to minimise the final time cost (the variance trajectory of which is shown in blue in Figure \ref{subplot: running cost final cost variances}), we spend a long time with a variance that decreases very slowly before rapidly decreasing the variance just before the final time to reach a terminal variance very close to $\mathbb{V}_{\text{des}}$. In contrast, the control that minimises the running cost (the trajectory of the variance of which is shown in green in Figure \ref{subplot: running cost final cost variances}) overshoots the desired variance about half way through the time-frame $[0,T]$ and the variance slowly decreases further through the remainder of the simulation.

\section{Multiple media influencers}\label{sec:multiplemedinfl}

We will now assume that there are a finite number of media influencers $M>1$ such that the opinion space is partitioned into regions with different media sources. Since we can now have that importance weights across the population are not equal, we can control the mean opinion of the population through only changing these weights.

We partition our domain $\Omega=[-1,1]^d$ into $M$ non-overlapping regions, labelled $\Omega_1, ..., \Omega_M$. On each partition, we assume the population has opinion weights $w_m(t)$ for $m=1, ..., M$. Then the forward problem becomes 
\begin{alignb}\label{eq: pde forward problem partitions}
    \frac{\partial f(x,t)}{\partial t} = -\nabla_x\cdot\left( \int_{\Omega}\left(\phi_{x\hat{x}w(t,x)}\odot(\hat{x} - x)f(\hat{x},t)\, \dd \hat{x}\right)f(x,t)\right),
\end{alignb}
where 

\begin{align*}
    w(t,x) = \sum_{m=1}^M\chi_m(x)w_m(t),
\end{align*}
and $\chi_m$ is a smoothed version of the indicator function of $\Omega_m$ such that $\sum_{m=1}^M \chi_m(x)=1$ for all $x\in\mI^d$, a suitable example is discussed in Remark \ref{rem:feasiblechi}.

\begin{figure}[!ht]
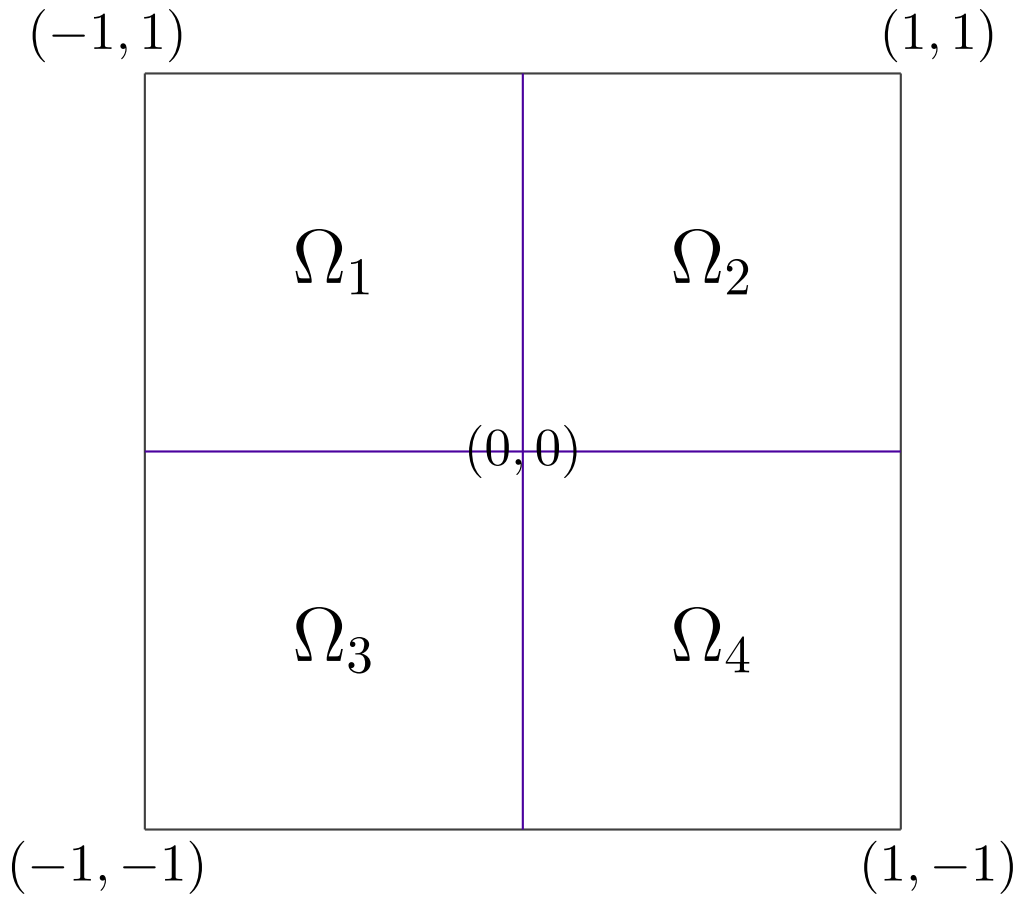
  
    \ctikzfig{splitedregion}
    \caption{Partition of $\Omega=[-1,1]^2$ used for the numerical simulations}
    \label{fig:splitedregion}
\end{figure}

\begin{figure}[htb!]
    \centering
    \begin{subfigure}[b]{0.45\textwidth}
        \centering
        \includegraphics[width=\textwidth]{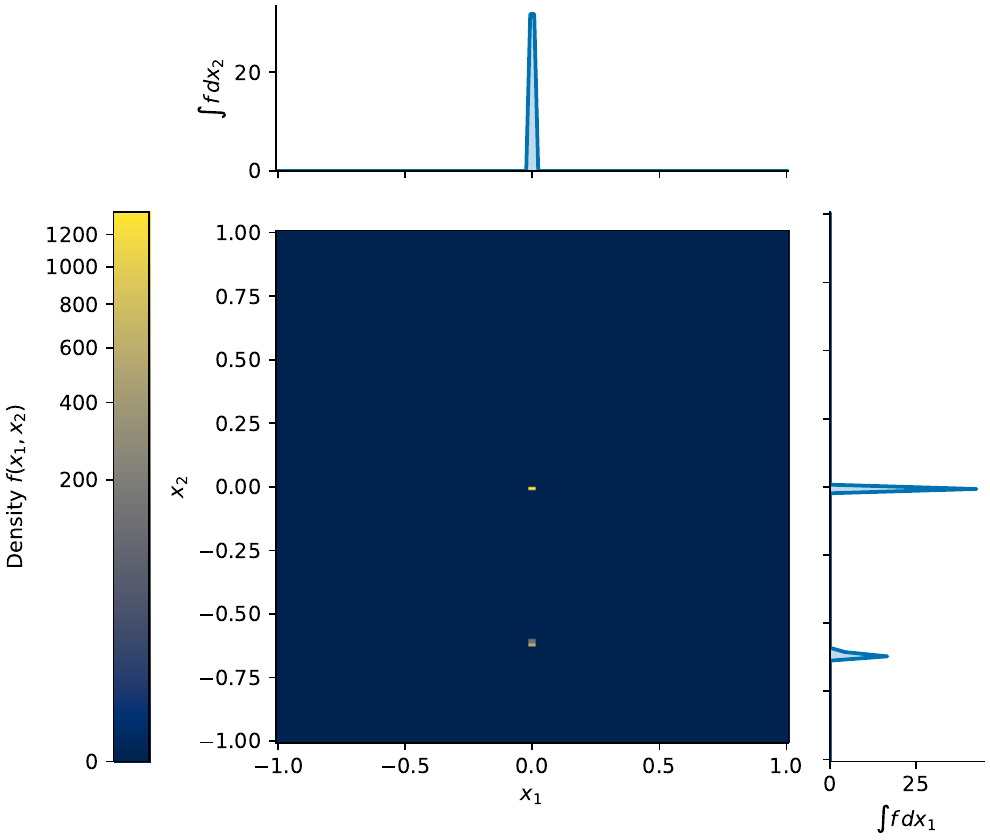}
        \caption{\textbf{Problem (1)}}
        \label{subfig:partition line solution}
    \end{subfigure}
    \begin{subfigure}[b]{0.45\textwidth}
        \centering
        \includegraphics[width=\textwidth]{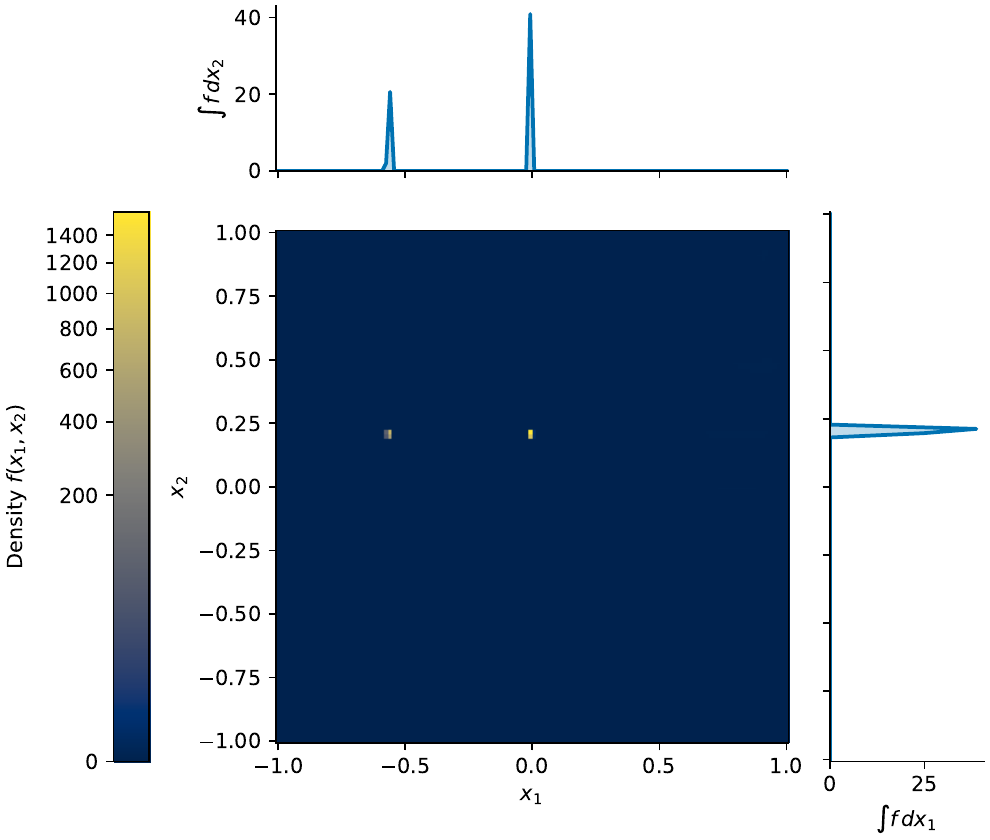}
        \caption{\textbf{Problem (2)}}
        \label{subfig:partition spin solution}
    \end{subfigure}
    \caption{Example solutions to \eqref{eq: pde forward problem partitions} with constant controls. For both examples, the domain is partitioned into 4 regions, for details see the schematic in Figure \ref{fig:splitedregion}. We initialise the solutions with a uniform initial condition on $f(x,0)$ and $w_m(0) = (0.5,0.5)^T$ for $m=1, ..., 4$. We take $N=128$ (so that each $\Omega_i$ contains an equal mass of points) and $r_1=0.1$ and $r_2=0.4$ for both problems.}
    \label{fig: example solutions forward problem partitions}
\end{figure}

To capture different media for different parts of the space, we denote our control by $I_{m,a}$, representing the control in partition $\Omega_m$ in dimension $a$ of opinion space. Therefore, weights evolve according to
\begin{alignb}\label{eq: ODE-for-w multiple media}
    \frac{\dd w_m(t)}{\dd t} = \frac{1}{d}\sum_{a=1}^dI_{m,a}(t)(e_a - w_m),
\end{alignb}
for $m=1, ..., M$. Figure \ref{fig:splitedregion} shows an example partition of the space into people with positive/negative opinions on each topic. We will use this configuration for our numerical simulations.
Figure \ref{fig: example solutions forward problem partitions} shows two solutions to \eqref{eq: pde forward problem partitions} for fixed (non-optimised) controls $I$ where the domain $\Omega=[-1,1]^2$ is split and partitions $\Omega_i$ are defined according to Figure \ref{fig:splitedregion}. The subplots correspond to
\begin{itemize}
    \item \textbf{Problem (1)}, defined by taking $I_1 = (1,0)^T$, $I_2 = (1,0)^T$, $I_3 = (0,1)^T$ and $I_4 = (0,1)^T$. The solution has a final time mean opinion vector of $\mathbb{E}[f(T)] = (0,-0.21)^T$ where $T=500$.
    \item \textbf{Problem (2)}, defined by taking $I_1 = (0.5,0.5)^T$, $I_2 = (0.5,0.5)^T$, $I_3 = (1,0)^T$ and $I_4 = (0,1)^T$. The solution at the steady state has mean opinion $\mathbb{E}[f(T)] = (-0.21, 0.21)^T$ where $T=500$.
\end{itemize}
Both solutions have initial conditions that are uniform on the domain $\Omega$ and hence have initial expectation $\mathbb{E}[f(0)] = (0,0)^T$. Therefore, we see that with different constant controls applied to different spaces within the domain it is possible to change the mean opinion of the system in time. 

To verify analytically that partitioning the space in such a way can provide a change in the mean, we define the mean opinion
$$\mu(t) = \int_{\Omega}xf(x,t)\, \dd x.$$
Then, performing a similar computation to \cite{bartel2026multi}, we have
\begin{align*}
    \frac{\dd }{\dd t}\int_{\Omega}x_af(x,t)\, \dd x &=\left(\int_{\Omega}\int_{\Omega}(\nabla_xx_a)\cdot\phi_{xyw(t,x)}\odot(y-x)f(y,t)f(x,t)\, \dd y\, \dd x\right)\\
    &=\left(\int_{\Omega}\int_{\Omega}(\phi_{xyw(t,x)})_a(y_a-x_a)f(y,t)f(x,t)\, \dd y\, \dd x\right)\\
    &= \left[\int_{\Omega}\int_{\Omega}(\phi_{xyw(t,x)})_a y_af(y,t)\, \dd y\,f(x,t)\, \dd x
    - \int_{\Omega}\int_{\Omega}(\phi_{xyw(t,y)})_ay_af(y,t)\, \dd y \, f(x,t)\, \dd x\right],
\end{align*}
so if $w(t,x)\neq w(t,y)$ for some $x,y\in\mI^d$, i.e. if $w_m\neq w_{\hat{m}}$ for some $m,\hat{m} \in \{1, \dots, M\}$, the mean opinion can change.

\subsection{Cost functional}

We now consider the cost functional
\begin{equation}\label{eq: cost functional multiple media}
    J(f,I) := \frac{\theta}{2T}\int_0^T\left\|\mathbb{E}[f(:,t)] - \mathbb{E}_{\text{\text{des}}}\right\|^2 \, \dd t +\frac{\psi}{4T} \intt |\mV[f(:,t)]-\mV_{\text{des}}|^2 \, \dd t+ \frac{\nu}{2dM}\int_0^T\sum_{m=1}^M\left\|I_m\right\|^2\, \dd t,
\end{equation}
for some parameters $\theta,\nu\in[0,\infty)$ and $\psi\in(-\infty,\infty)$ which define how important each contribution to the cost is. Negative values of $\psi$ correspond to maximising the difference between the variance of the system and $\mathbb{V}_{\text{des}}$. 

\rem{We can maximise the variance of the system by taking $\mathbb{V}_{\text{des}}=0$ and $\psi<0$ in equation \eqref{eq: cost functional multiple media}. With this formulation, it is important to note that $\mathbb{V}_{\text{des}}$ is no longer a desired variance but the variance we want to be the furthest away from. When $\Omega=[-1,1]^2$, an alternative and equally valid approach to maximising the variance of the system would be to take $\mathbb{V}_{\text{des}}=2$, which is the maximum variance that a density can obtain on the bounded domain $\Omega$, and $\psi>0$. However it is very unlikely that the control would actually reach $\mathbb{V}_{\text{des}}$ given the constraints of the dynamics of the system.}\normalfont

\subsection{Optimality system}

\thm{Let $(f^*, w^*_1, ..., w^*_M, I^*_1, ..., I^*_M)$ be a minimiser of \eqref{eq: cost functional multiple media} with respect to the dynamics given in equations \eqref{eq: pde forward problem partitions} and \eqref{eq: ODE-for-w multiple media}. Then the first order optimality conditions corresponding to this problem are
\begin{align*}
    \int_0^T\left[\left(\frac{\nu}{dM}I_m^* - \frac{1}{d}\left(\bar{w}_m^*-\mathbf{1}(w_m^* \cdot \bar{w}_m^*)\right)\right)\cdot(I_m - I_m^*)\right]\, \dd t\geq 0,
\end{align*}
for $m=1,..., M$ and all $I_m\in U_{\text{ad}}=L^{\infty}(0,T; [0,1]^d)$. The adjoint variables $\bar{f}$ and $\bar{w}_1, ..., \bar{w}_M$ satisfy the following equations
\begin{subequations}\label{eqn:adjoint f multiple w}
\begin{align}\label{eqn:adjoint f multiple w f}
    &\partial_t \Bar{f} + S_1(f,w)\cdot \nabla_x\Bar{f}-D_f(f)[\nabla\bar{f}]=\frac{\theta}{T}x\cdot(\mathbb{E}[f] - \mathbb{E}_{\text{des}}) + \frac{\psi}{T} (\mV[f] - \mV_{\text{des}})\left\|x-\mE[f]\right\|^2,\\ 
    &\frac{\dd \bar{w}_m}{\dd t}=
    -\int_{\Omega}\chi_m(x)\int_{\Omega}(1-\beta)\left(|x-\hat{x}|\right) \left(\left(\phi'(p(x,\hat{x},w) \odot (\hat{x}- x)\right) \cdot \nabla \bar{f}\right) f(\hat{x},t) \, \dd \hat{x} f(x,t) \, \dd x +\frac{1}{d}\sum_{a=1}^d I_{m,a} \bar{w}_m, \label{eqn:adjoint f multiple w w}
\end{align}
\end{subequations}
for $m=1, ..., M$, where 
\begin{align*}
    S_1(f,w)=\int_{\Omega}\left(\phi_{x\hat{x}w(t,x)}\odot (\hat{x}- x)\right)f(\hat{x},t) \, \dd \hat{x},
\end{align*}
and
\begin{align*}
    D_f(f)[\nabla\bar{f}] = \int_{\Omega}\phi_{x\hat{x}w(t,x)}\odot(\hat{x}-x)\cdot\nabla_x\bar{f}(\hat{x},t)f(\hat{x},t)\, d\hat{x}.
\end{align*}
The adjoint equations \eqref{eqn:adjoint f multiple w f} and \eqref{eqn:adjoint f multiple w w} are supplemented with the final time conditions $\bar{f}(T)=0$ and $\bar{w}_m(T)=0$ for $m=1, ..., M$.

Furthermore, denoting the control-to-state operator by $\mathcal{G}$, we define the reduced cost functional 
\begin{align*}
    \hat{J}(I):= J(\mathcal{G}(I),I),
\end{align*}
which has gradient 
\begin{align*}
    \nabla_{I_m} \hat{J}(I) = \left( - \frac{1}{d}\left(\bar{w}_m - \mathbf{1}(w_m \cdot \bar{w}_m)\right)+ \frac{\nu}{dM}I_m\right),
\end{align*}
for $m=1, ..., M$.}\label{thm: optimality system multiple media}\normalfont

The proof and derivation of the optimality system is similar to the proof of Theorem \ref{thm: optimality conditions, controlling variance} and can be found in full in Appendix \ref{sec:deriv_opt_syst_multmed}.

\begin{rem}\label{rem:existchismooth}
    Notice that for $\chi_m \in \mathcal{C}^1(\Omega)$ for all $m\in\{1,\dots,M\}$ and Lipschitz continuous $\phi$, analogously to Section \ref{sec:existence} and Theorem 3.3 in \cite{bartel2026multi}, we obtain existence and uniqueness of a solution to the system of \eqref{eq: pde forward problem partitions}. By Theorem \ref{thm:existenceadjoint}, we obtain existence and uniqueness of a solution to \eqref{eqn:adjoint f multiple w}.
\end{rem}

\begin{rem}\label{rem:feasiblechi}
    Consider the partition of $\Omega$ given in Figure \ref{fig:splitedregion}. To smooth our partition, we take a padding zone of $\varepsilon\in(0,1)$ on either side of each boundary between $\Omega_m$ and $\Omega_n$ for $m\neq n$. Inside $\Omega_m$ and sufficiently far away from the boundary, we will have $\chi_m(x)=1$. Similarly, inside $\Omega_n$ and for $x$ sufficiently far away from the boundary, we will have $\chi_m(x)=0$. Then, in the regions within $\varepsilon$ of the region boundaries, we can introduce a smooth interpolating function such that $\sum_{m}\chi_m=1$.
\end{rem}

\subsection{Computational experiments for mean and variance control}

Again, we consider only simulations in two-dimensional opinion space. The numerical schemes for solving the forward and adjoint problems are adapted from the schemes detailed in Appendices \ref{app: forward scheme} and \ref{sec: backward-numerics}. The control algorithm is identical to Algorithm \ref{alg:gradient descent}. 

\subsubsection{Controlling to a desired mean opinion}\label{sec: controlling mean opinion}

Since the opinion weights are not necessarily equal for all members of our population, we can now begin to investigate the optimal control to cause a desired change in mean opinion.

\begin{figure}[htb!]
    \centering
    \begin{subfigure}[b]{0.45\textwidth}
        \centering
        \includegraphics[width=\textwidth]{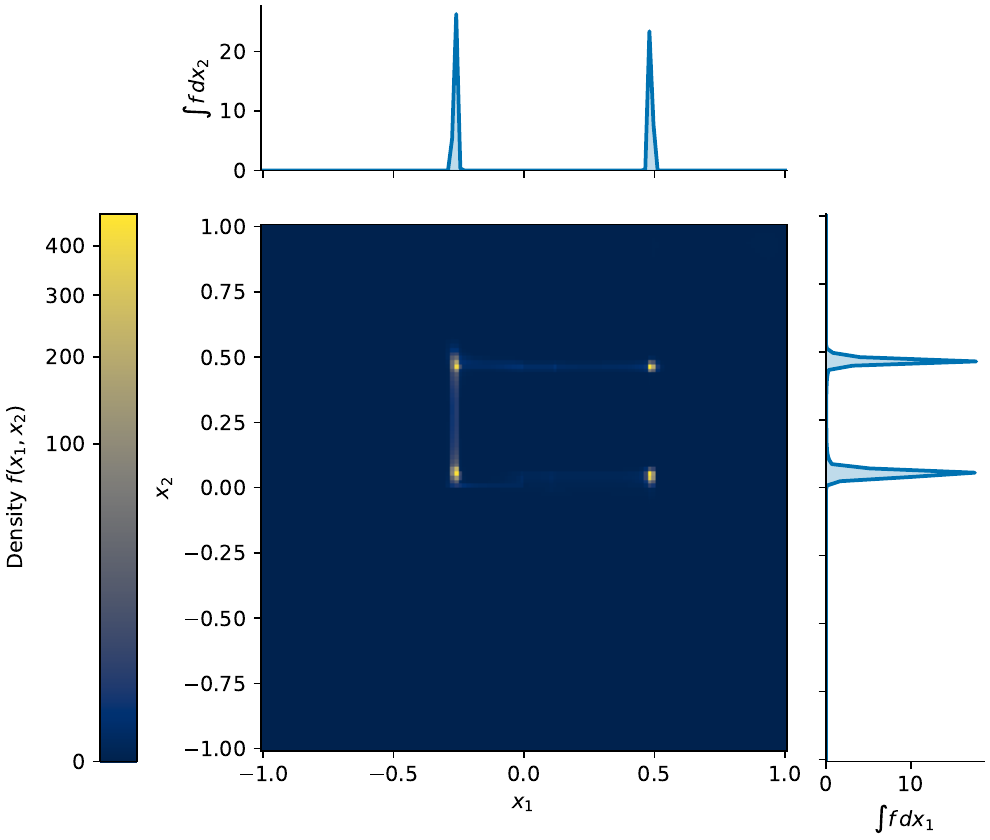}
        \caption{$t=135$}
        \label{subfig: multiple media E025 rectangle}
    \end{subfigure}
    \begin{subfigure}[b]{0.45\textwidth}
        \centering
        \includegraphics[width=\textwidth]{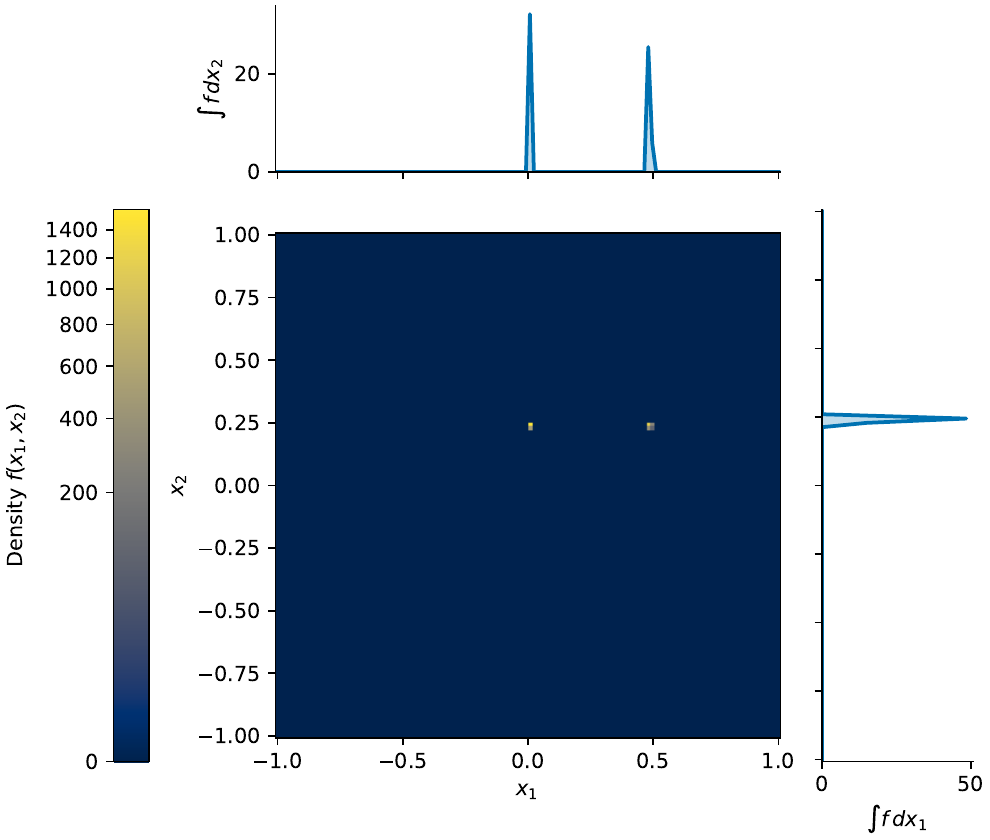}
        \caption{$t=300$}
        \label{subplot: multiple media E025 steady state}
    \end{subfigure}
    \caption{Densities and marginal densities of $f(x,t)$ at two time-points of the simulation, $t=130$ (left) and the steady state $t=300$ (right). Here, we take $\mathbb{E}_{\text{des}}=(0.25, 0.25)^T$, $\theta=1$, $\psi=0$ and $\nu =0$ in \eqref{eq: cost functional multiple media}. The initial conditions are uniform in $f$ on $\Omega$ and $w_m(0)=(0.5,0.5)^T$ for $m=1, ..., 4$.}
    \label{fig: multiple media densities E025 V0 reg0}
\end{figure}

\begin{figure}[htb!]
    \centering
    \begin{subfigure}[b]{0.30\textwidth}
        \centering
        \includegraphics[width=\textwidth]{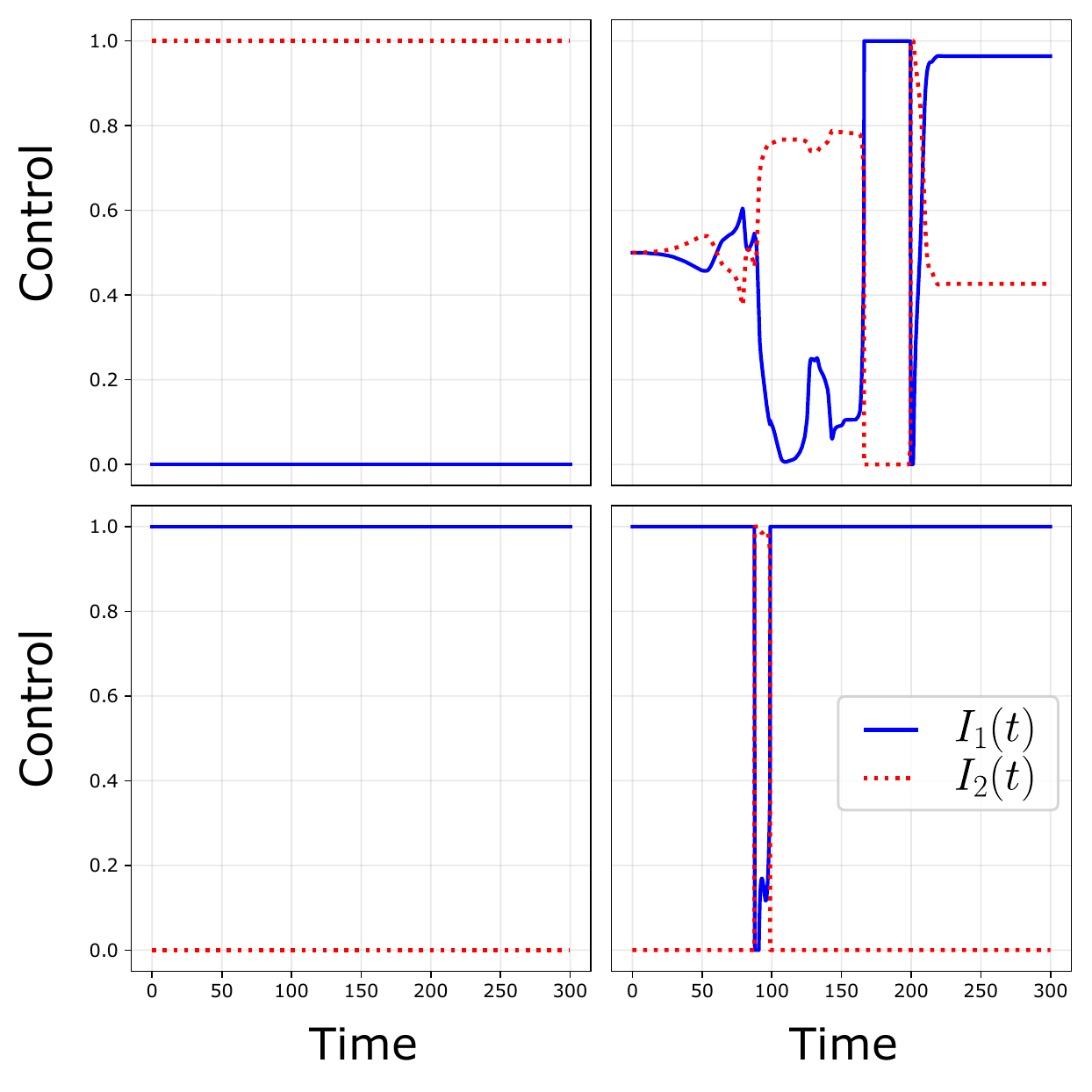}
        \caption{Controls}
        \label{subfig: controls multiplemedia E025}
    \end{subfigure}
    \begin{subfigure}[b]{0.30\textwidth}
        \centering
        \includegraphics[width=\textwidth]{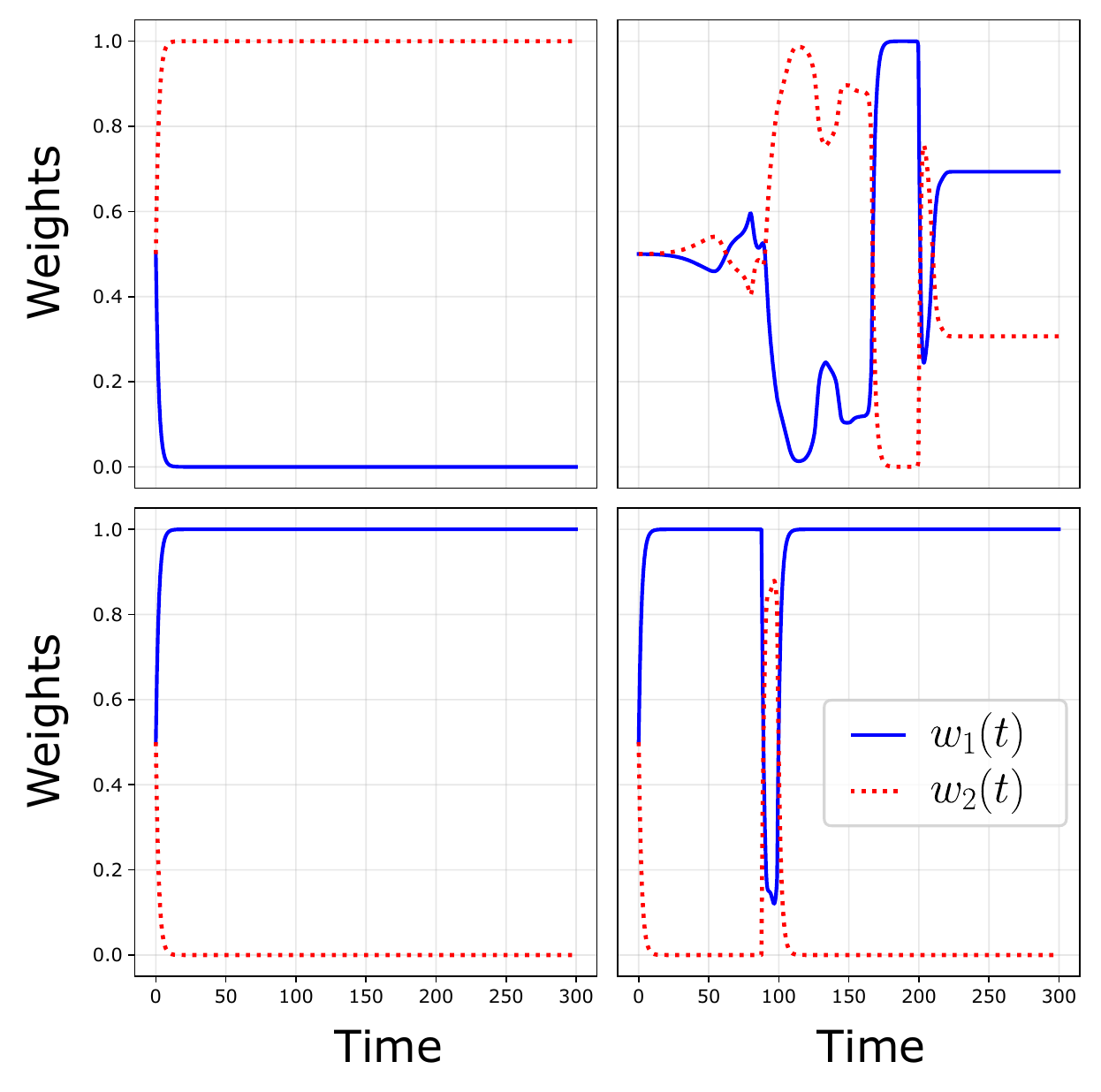}
        \caption{Weights}
        \label{subfig: weights multiplemedia E025}
    \end{subfigure}
    \begin{subfigure}[b]{0.30\textwidth}
        \centering
        \includegraphics[width=\textwidth]{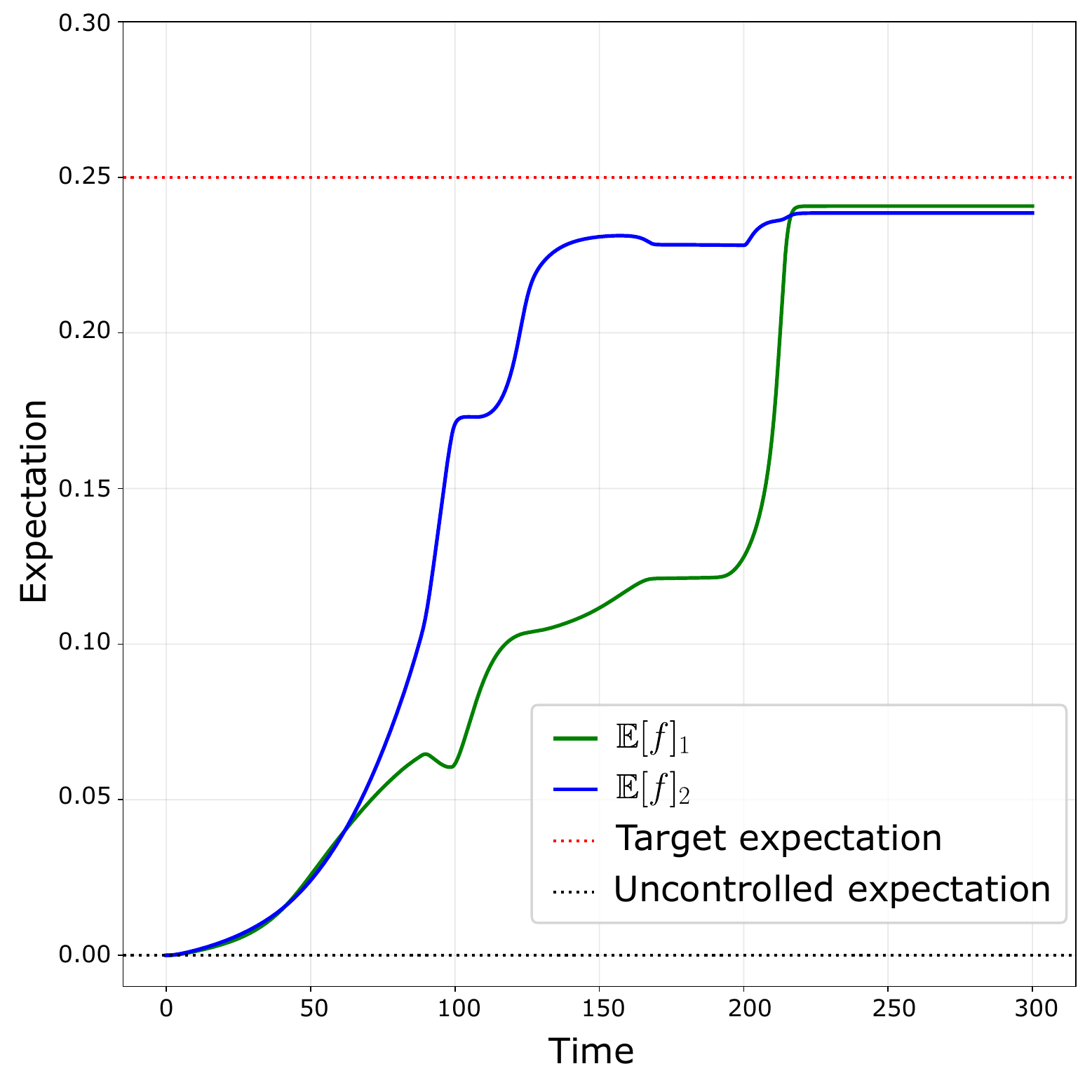}
        \caption{Expectation}
        \label{subfig: variance and expectation multiplemedia E025}
    \end{subfigure}
    \caption{Controls (left), weights (centre) and expectation (right) of the simulation with control calculated according to a predictive horizon strategy with $K=20$. Subfigures in panels \ref{subfig: controls multiplemedia E025} and \ref{subfig: weights multiplemedia E025} are ordered according to the position on the domain $\Omega$ on which the control/weight acts, i.e., the control in the top left corner corresponds to the control acting on the partition $\Omega_1$ and similarly for the other panels (see Figure \ref{fig:splitedregion} for details of the partition).}
    \label{fig: controls, weights multiple meadia Edes025 V0 reg0}
\end{figure}

We consider the control problem with $\theta=1$, $\psi = 0$ and $\nu=0$ in order to focus our control on shifting the mean opinion over clustering or controlling the cost. The partitions $\Omega_1, \Omega_2, \Omega_3$ and $\Omega_4$ are defined according to the schematic in Figure \ref{fig:splitedregion}. We choose $\chi_m$ as the indicator function of $\Omega_m$ for each $m\in\{1,2,3,4\}$. Figures \ref{fig: multiple media densities E025 V0 reg0} and \ref{fig: controls, weights multiple meadia Edes025 V0 reg0} show the results of the model predictive control algorithm where our target opinion value is $\mathbb{E}_{\text{des}}=(0.25, 0.25)^T$. In Figure \ref{fig: multiple media densities E025 V0 reg0}, we see that the control strategy first brings individuals with negative opinions on topic 2 towards the $x_2=0$ axis while ensuring a drift towards the desired mean opinion. With clusters close to the lines $x_2=0$ and $x_2=0.5$, as seen in Figure \ref{subfig: multiple media E025 rectangle}, the control then acts to combine the two clusters in $\Omega_1$ and $\Omega_2$ respectively such that we have a mean opinion in topic 2 that is very close to the target value. We can then cause the desired change in opinion in topic 1 by having the cluster in $\Omega_1$ interact with the cluster in $\Omega_2$ but not vice-versa, meaning that the cluster in $\Omega_1$ moves to the line $x_1=0$ while the cluster in $\Omega_2$ remains at roughly $x_1=0.5$. Hence, the mean opinion in topic 1 is close to the desired mean opinion, as shown in Figure \ref{subfig: variance and expectation multiplemedia E025}. This configuration is displayed in Figure \ref{subplot: multiple media E025 steady state}.

Figure \ref{fig: controls, weights multiple meadia Edes025 V0 reg0} shows the controls and weights in each quadrant of the domain along with the trajectory of the mean opinion vector of the system. Controls are calculated according to Algorithm \ref{alg:gradient descent} with prediction horizon $K=20$. We see bang-bang type controls in the three quadrants that do not contain the target mean, $\Omega_1$, $\Omega_3$ and $\Omega_4$. The controls in $\Omega_1$ and $\Omega_4$ ensure that the individuals with opinions in these regions are influenced as much as possible by the individuals in $\Omega_2$, containing the target opinion, bringing them closer to the desired expectation. The controls applied to the population with opinion in $\Omega_2$ are quite erratic, jumping between extreme values of $I$ and non-extreme values that seek to minimise interactions outside of $\Omega_2$. Choosing a regularisation parameter $\nu>0$ did not help to smooth these dynamics and worsened the ability of the control to achieve the desired mean opinion. Figure \ref{subfig: variance and expectation multiplemedia E025} shows the change of mean in both components towards the target mean. We see that neither component of the mean achieves the target value but both come substantially closer than the uncontrolled system. 

The uniqueness of controls in this case is somewhat more complex than in Section \ref{sec: results one influencer}, where we had persistent non-uniqueness of solutions at $t=0$ due to the symmetry of the problem. The strategies of controllers in partitions directly adjacent to the partition containing the desired opinion, $\Omega_1$ and $\Omega_4$ in the example above, have unique optimal controls at $t=0$, $I=(0,1)^T$ and $I=(1,0)^T$ respectively. This is so that they communicate as much as possible with the individuals with opinion inside $\Omega_2$ and cause maximal drift toward this quadrant. Optimal controls at $t=0$ for the target partition, $\Omega_2$, are non-unique, with the control taken to minimise the amount of interactions with individuals outside of $\Omega_2$, in this case by choosing a control such that $w=(0.5,0.5)^T$, which produces the interaction diamond with minimal area. Given the properties of the weight ODE \eqref{eq:ODE-for-w}, discussed in Remark \ref{rem: special cases of weight dynamics}, we see that any control on the line $I_1=I_2$ will result in the same weight dynamics and hence the control is non-unique. Furthermore, there are two optimal controls at $t=0$ for the controller acting on $\Omega_3$, $I=(1,0)^T$ and $I=(0,1)^T$. The first case is displayed in Figures \ref{fig: multiple media densities E025 V0 reg0} and \ref{fig: controls, weights multiple meadia Edes025 V0 reg0}. In this example, individuals with opinion in the domain $\Omega_3$ believe topic 1 to be extremely important compared to topic 2 so interact overwhelmingly with individuals with a more similar opinion to them on topic 1, lying in domain $\Omega_1$. This causes them to cluster with those individuals, forming the left-most cluster in Figure \ref{subplot: multiple media E025 steady state}. We could also initialise the controls such that individuals with opinion in $\Omega_3$ interact most closely with individuals inside $\Omega_4$. This would lead to flipping the components of the final time expectation and the density would be rotated $90$ degrees counter-clockwise around the desired expectation point $\mathbb{E}_{\text{des}} = (0.25,0.25)^T$, i.e., the cluster on the $x_1=0$ axis in Figure \ref{subplot: multiple media E025 steady state} would be on the $x_2=0$ axis and the cluster close to $(0.5,0.25)^T$ would appear close to $(0.25,0.5)^T$.

We may interpret our control in the following way. Let us first denote an individual with positive opinion on topic $1$ and a negative opinion on topic $2$ as $(+,-)$ and similarly for other possible opinion combinations. In two-dimensions, if we would like someone to change an individual's opinion from $(+,-)$ to $(+,+)$, we should make the topic of which our focal individual already has a positive opinion very important. This will ensure that our individual compromises on the topic they have negative views on in order to communicate more with those with which they have a viewpoint in common. This is effective in changing one opinion if an individual already has an opinion in common with the target. In the worst case scenario, we would like to change an individual's opinion from $(-,-)$ to $(+,+)$. In this case, it is best to utilise interactions these people may have with those who are characterised as $(+,-)$ or $(-,+)$ and make the topic that these groups agree on very important. Through compromise with those individuals, we can target interactions such that the desired opinion is reached.

\subsubsection{Maximising clustering}\label{sec: maximise variance}

In this subsection we wish to maximise the variance in the cost functional \eqref{eq: cost functional multiple media} and seek scenarios where we can observe a higher degree of clustering with control than when no control is present. Furthermore, it is shown in \cite{bartel2026multi} that when opinion weights are not equal among a population, the variance of the system can increase. We wish to exploit this feature of the model. 

We have verified computationally that in the case of a uniform initial condition on the opinion density, the unregularised solution (taking $I=(0,0)^T$ constant in time with $w(0)=(0.5, 0.5)^T$) maximises the variance. This includes the case where we allow media influence to depend on opinion. Therefore, in this section we will consider non-uniform initial conditions.

\begin{figure}[htb!]
    \centering
    \begin{subfigure}[b]{0.45\textwidth}
        \centering
        \includegraphics[width=\textwidth]{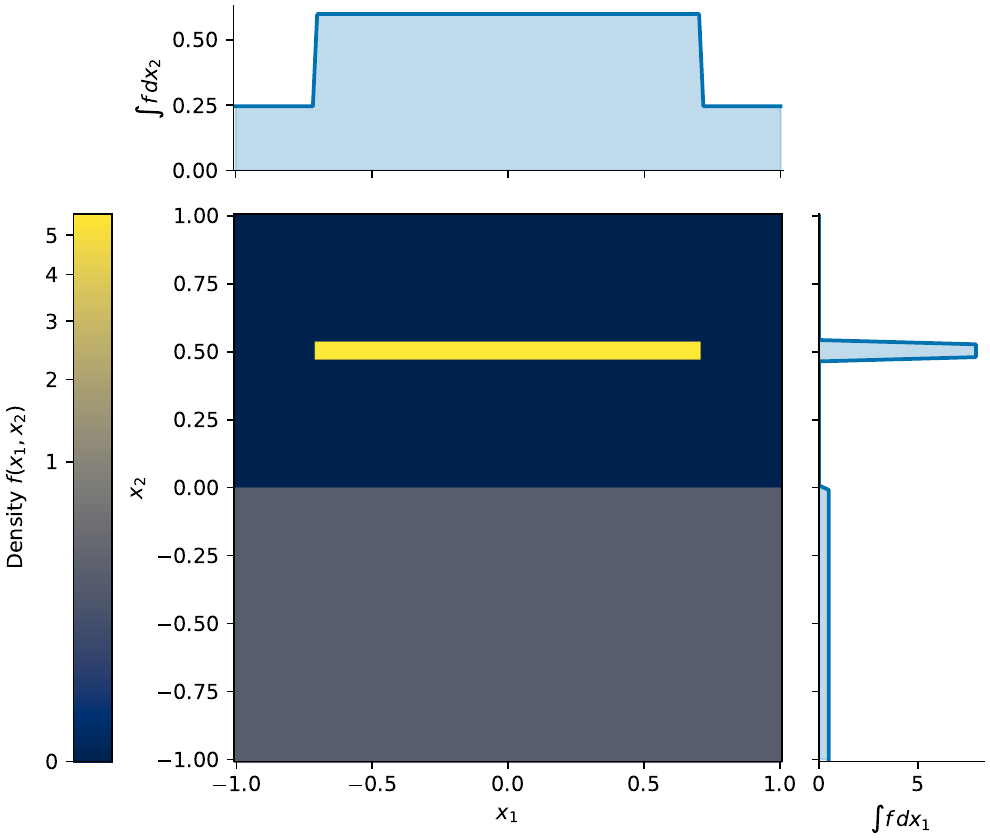}
        \caption{Initial condition}
        \label{subfig: maximise variance initial condition}
    \end{subfigure}
    \begin{subfigure}[b]{0.45\textwidth}
        \centering
        \includegraphics[width=\textwidth]{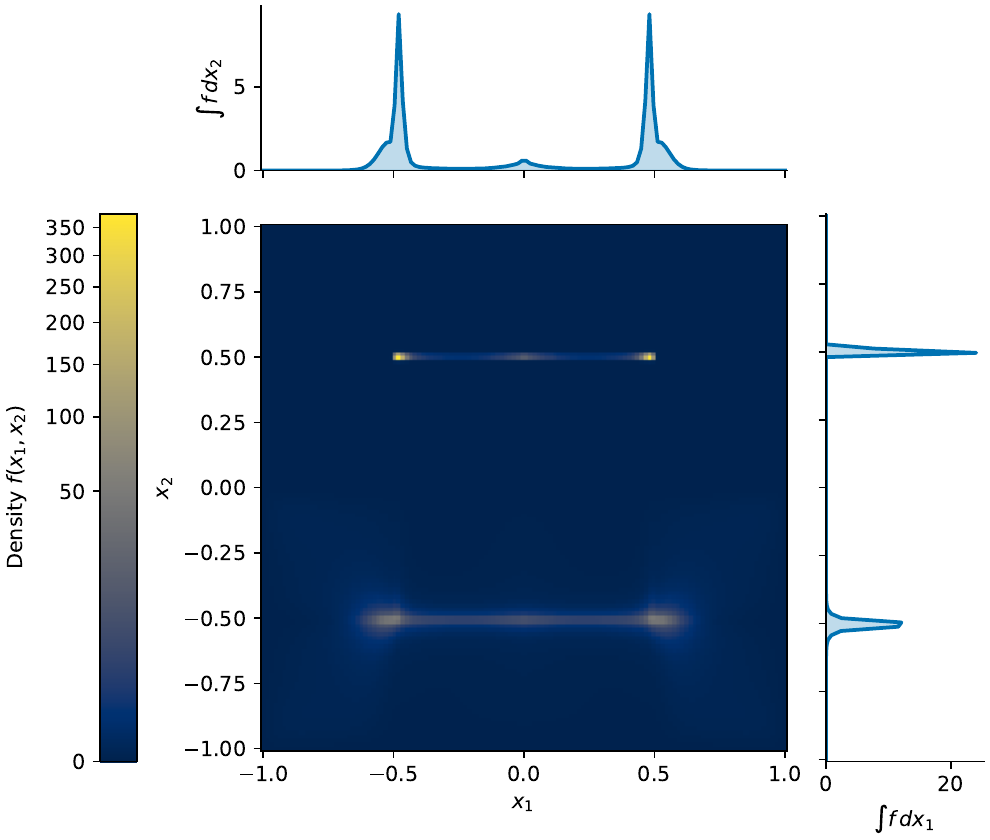}
        \caption{$t=60$}
        \label{subfig: maximise variance snapshot1}
    \end{subfigure}
    \begin{subfigure}[b]{0.45\textwidth}
        \centering
        \includegraphics[width=\textwidth]{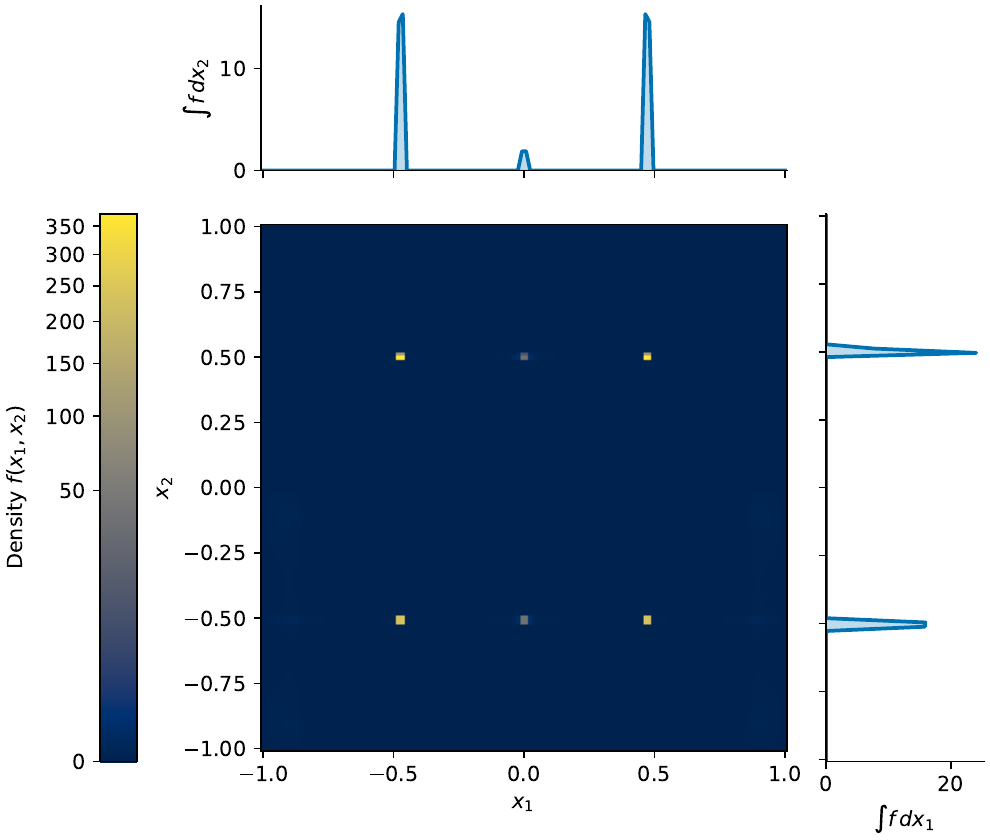}
        \caption{$t=250$}
        \label{subfig: maximise variance steady state}
    \end{subfigure}
    \begin{subfigure}[b]{0.45\textwidth}
        \centering
        \includegraphics[width=\textwidth]{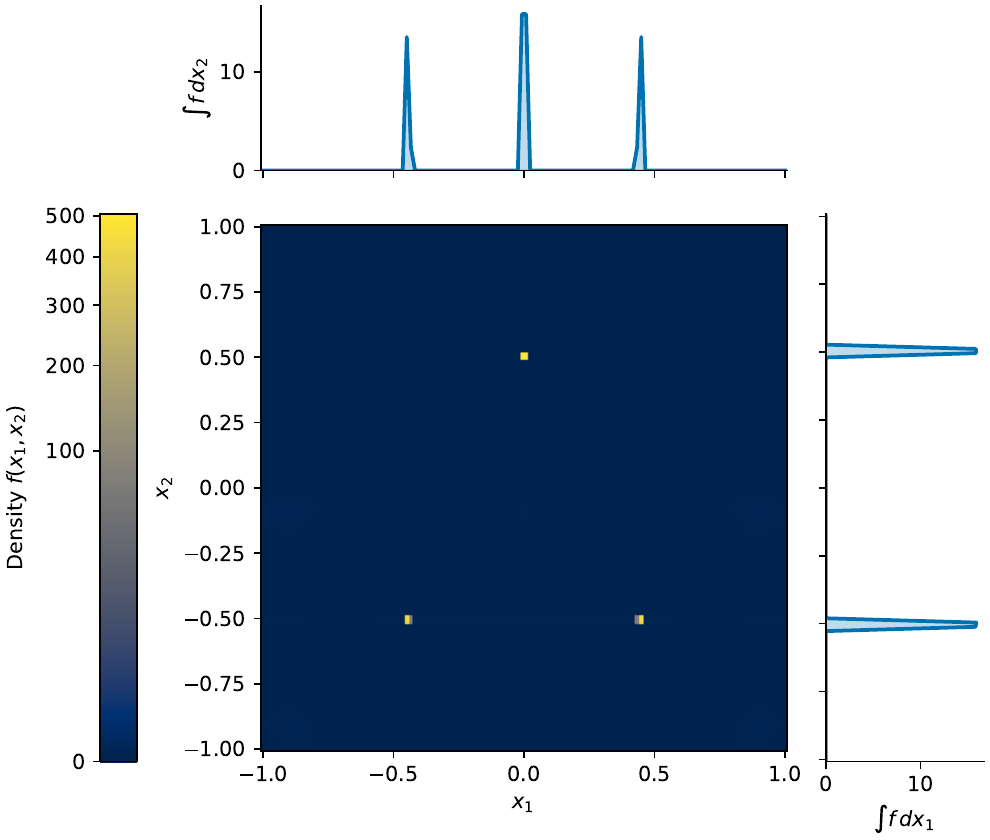}
        \caption{Uncontrolled steady state}
        \label{subfig: maximise variance uncontrolled}
    \end{subfigure}
    \caption{Evolution of the controlled solution, seeking to maximise variance. We take $\theta=0$, $\psi=-1$, $\nu=0$ and $\mathbb{V}_{\text{des}}=0$ in cost functional \eqref{eq: cost functional multiple media}. Panel \ref{subfig: maximise variance initial condition} shows the initial condition we use for the controlled and uncontrolled solutions. Weights are allowed to vary among the partitions displayed in Figure \ref{fig:splitedregion} with initial condition $w_m=(0.5,0.5)^T$ for each partition $m=1, ..., 4$. Note that the steady state of the controlled system, shown in Figure \ref{subfig: maximise variance steady state}, has 6 clusters whereas the steady state of the uncontrolled system, shown in Figure \ref{subfig: maximise variance steady state} has 3 clusters.}
    \label{fig: densities maximise variance}
\end{figure}

We choose an initial condition that is uniform in the region $\{x: x_2<0\}$ and also uniform in the region $\{x: (x_2-0.5)^2<0.001, x_1^2<0.5\}$ with equal mass allocated to both regions, as shown in Figure \ref{subfig: maximise variance initial condition}. Hence, for half our population, opinions are diffuse and uniform in $x_2<0$ however for the other half there is strong agreement in topic 2 around $x_2=0.5$ but a range of opinions in topic 1. The partition of the opinion domain into 4 quadrants is the same as in Section \ref{sec: controlling mean opinion} and shown in Figure \ref{fig:splitedregion}. The uncontrolled steady state for this system (taking $I_m(t)=(0,0)^T$ for all $t\geq0$ and $w_m(0)=(0.5,0.5)^T$ for $m=1, ..., 4$) has three clusters, shown in Figure \ref{subfig: maximise variance uncontrolled}. Figures \ref{subfig: maximise variance snapshot1} and \ref{subfig: maximise variance steady state} show two snapshots of the controlled solution where we take $\theta=0$, $\psi=-1$ and $\nu=0$ with $\mathbb{V}_{\text{des}}=0$. This acts to maximise the variance of the system, resulting in a steady state with 6 clusters as opposed to 3 in the uncontrolled case.

\begin{figure}[htb!]
    \centering
    \begin{subfigure}[b]{0.30\textwidth}
        \centering
        \includegraphics[width=\textwidth]{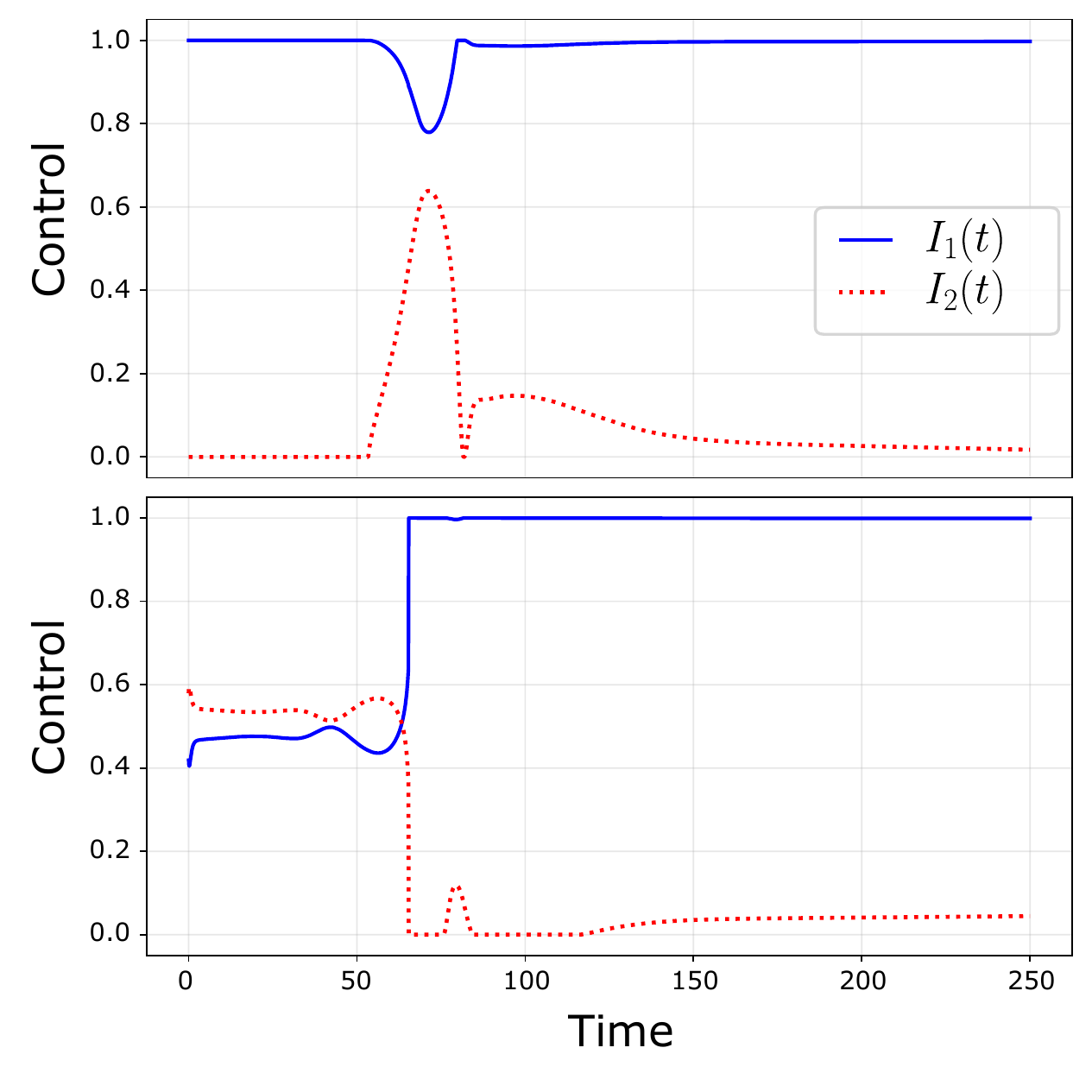}
        \caption{Controls}
        \label{subfig: controls maximise variance}
    \end{subfigure}
    \begin{subfigure}[b]{0.30\textwidth}
        \centering
        \includegraphics[width=\textwidth]{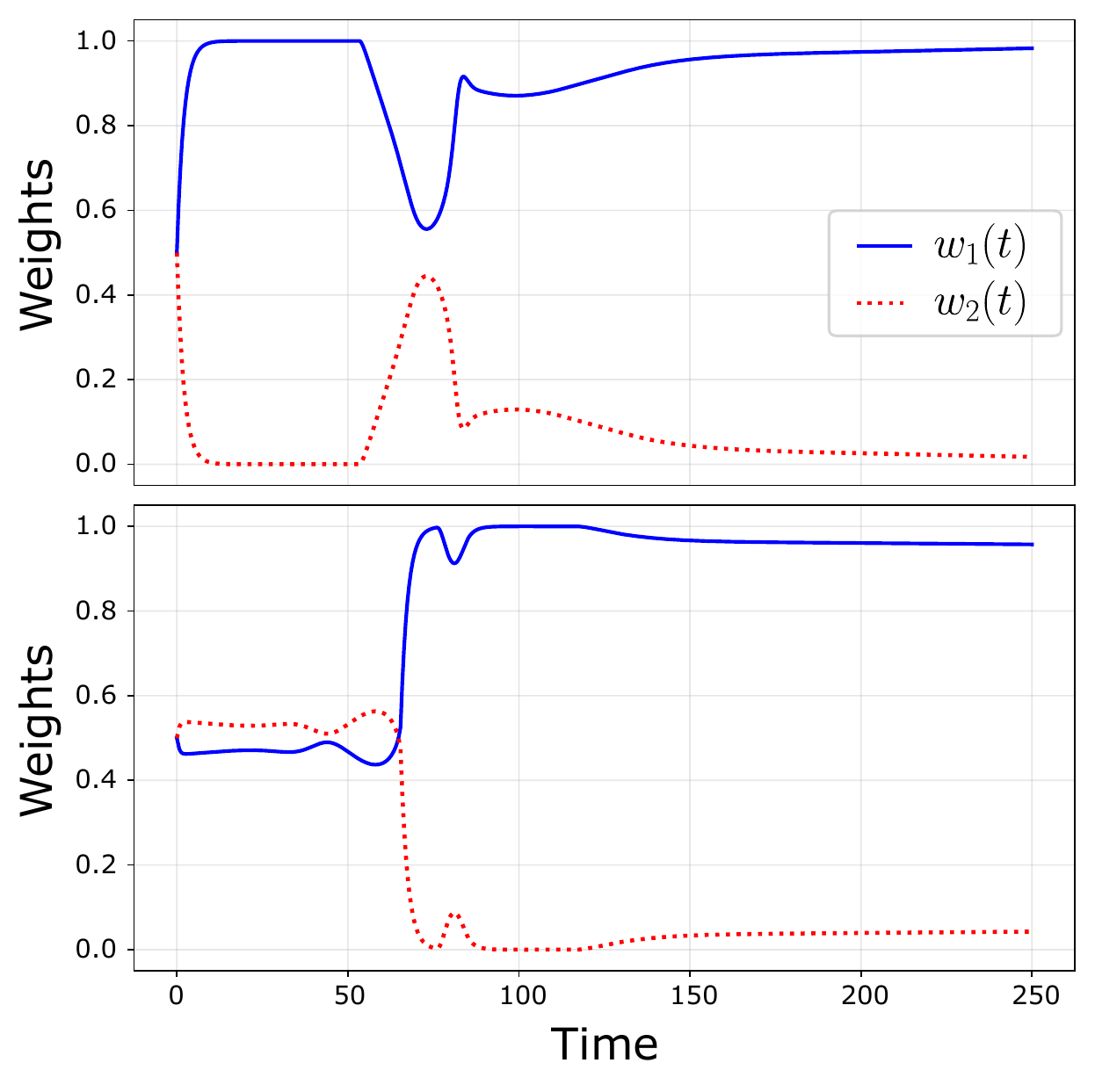}
        \caption{Weights}
        \label{subgif: weights maximise variance}
    \end{subfigure}
    \begin{subfigure}[b]{0.30\textwidth}
        \centering
        \includegraphics[width=\textwidth]{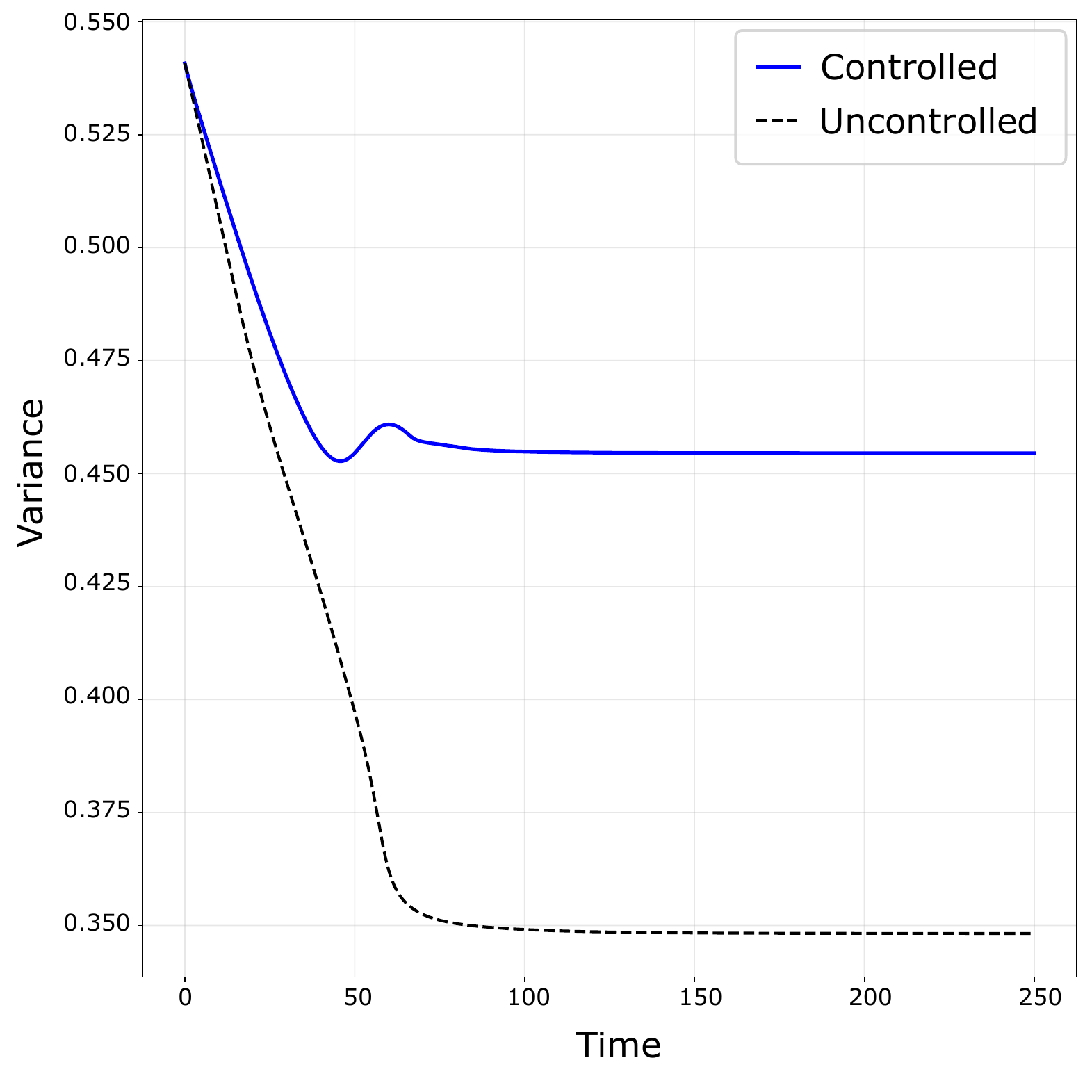}
        \caption{Variance}
        \label{subfig: maximise variance variance}
    \end{subfigure}
    \caption{Controls (left), weights (centre) and variance (right) of the simulation with control calculated according to a predictive horizon strategy with $K=20$. Controls/weights applied to $\Omega_1$ and $\Omega_2$ are shown in the upper panels of Figures \ref{subfig: controls maximise variance} and \ref{subgif: weights maximise variance}, the lower panels show controls/weights applied to $\Omega_3$ and $\Omega_4$.}
    \label{fig: controls, weights multiple meadia maximise variance}
\end{figure}

Figure \ref{fig: controls, weights multiple meadia maximise variance} shows the controls, weights and variance of the controlled solution. Due to the symmetry of the problem, the controls and weights are equal in $\Omega_1$ and $\Omega_2$ and similarly in $\Omega_3$ and $\Omega_4$. Initially, the weights work to minimise the interactions that occur in and between each region. In the case of control applied to $\Omega_1$ and $\Omega_2$, this means taking $I=(1,0)^T$. There is already broad agreement of the population's opinion on topic 2, so the only strategy to maximise variance is to encourage disagreement in topic 1. Different controls are used in $\Omega_3$ and $\Omega_4$, where opinions are more diffuse so minimising the size of interaction diamonds by choosing a control such that weights are close to $(0.5,0.5)^T$ is optimal. Around $t=60$, the strategies of the controls change and we observe an increase in variance in Figure \ref{subfig: maximise variance variance}. We see that weights of the population with opinion inside $\Omega_3, \Omega_4$ switch to $(1,0)^T$ meaning that some who started with a less extreme opinion on topic 2 can influence and be influenced by individuals opinions in $\Omega_1,\Omega_2$ and a similar opinion on topic 1. This leads to a greater mass of individuals with positive opinions on topic 2 in the steady state and enhances clustering in topic 1. Finally, we note that the variance of the controlled density is substantially greater than that of the uncontrolled solution.

The strategy of the control is essentially the opposite to that which we discussed in Section \ref{sec: results var0reg0}. In order to enhance clustering, we make a topic with which there is some disagreement in a group incredibly important to encourage clustering on this topic. This can be seen clearly in the density and weight dynamics in $\Omega_1$ and $\Omega_2$ of the controlled solution.

\section{Conclusion}\label{sec: conclusions}
In this work, we investigated how we can influence opinions within a population by solely controlling how individuals weigh the importance of different topics. We first derived an optimality system for the case in which all individuals have the same opinion weights, and proposed optimisation algorithms and a numerical scheme to simulate the control in the cases of running and terminal costs. The respective outcomes show that we can control the variance of the distribution of people's opinions. Furthermore we illustrate the behaviour of controls for a variety of parameter regimes. In the second part of the paper, we considered a population in which individuals in different opinion regions consume different media and thus have different topic weights. This formulation allows us to not only control the variance but also the mean of the opinion distribution. We again derived an optimality system and used computational experiments to show that we can indeed control the mean opinion. In this setting, we also studied how we can use control to maximise clustering of the opinion distribution, including giving an example with non-monotonic variance.

Our results demonstrate a novel form of consensus control for multidimensional opinion formation models, in which the control is applied indirectly to the opinion dynamics. Multidimensional models are more realistic and complex than their one-dimensional counterparts, whose control has been extensively studied in the literature. Our control mechanisms do not only uncover new and interesting dynamics, but are also designed to be interpretable as forcing from media sources that portray certain topics as relatively more or less important. This allows us to provide possible interpretations of our results within the context of social and political science.

Several directions for future work arise naturally. In Section \ref{sec:multiplemedinfl}, we assumed that the controls applied to each partition of the domain are aiming to minimise the same cost functional. It would be an interesting avenue of future work to investigate how controls differ when they are competing to minimise different cost functionals. Furthermore, to make the case of multiple media influencers more realistic, it would be worthwhile to consider overlapping domains on which media acts, i.e., that an individual in a particular region could have their importance weights influenced by multiple controls. Exploring how different partitioning choices make controls more or less effective could uncover more interesting opinion configurations. In addition, one could investigate the case of multiple media influencers with a cost functional based on the terminal cost as in \eqref{eq:cost_at_end}. Finally adding noise or diffusion to the model could yield further interesting insights. 

\section{Acknowledgements}

We would like to thank Claudia Totzeck for discussions on the numerical adjoint scheme. We would additionally like to thank Eric Hester and Ben Goddard for discussions on the numerical schemes and Andrew Nugent for his comments on a draft version of this paper.

SG is supported by the Warwick Mathematics Institute Centre for Doctoral Training, and gratefully acknowledges funding from the University of Warwick and the UK Engineering and Physical Sciences Research Council (Grant number: EP/W524645/1). HB acknowledges the support by the Deutsche Forschungsgemeinschaft (DFG, German Research Foundation) within the Research Training Group GRK 2583 ``Modeling, Simulation and Optimisation of Fluid Dynamic Applications''. MB acknowledges support from DESY (Hamburg, Germany), a member of the Helmholtz Association HGF.

\paragraph{Declaration of generative AI and AI-assisted technologies in the manuscript preparation process}

During the preparation of this work the authors used ChatGPT 5.6 to generate code corresponding to the numerical schemes detailed in Appendix \ref{sec: backward-numerics}. After using this tool, the authors reviewed and edited the content as needed and take full responsibility for the content of the published article. The generated code can be found at the GitHub repository \cite{Glendinning_Controlling_Multidimensional_Opinion}.

\newpage
\appendix

\section{Appendix}
\subsection{Derivation of optimality system}\label{sec:deriv_opt_syst}
The derivation of the adjoint system follows a similar approach as presented in \cite{burger_instantaneous_2020}. We define the state variable $\zeta:=(f,w)$ and write equations \eqref{eq:pde} and \eqref{eq:ODE-for-w} as
\begin{align*}
    \frac{\dd \zeta(x,t)}{\dd t} =&\left(-\nabla_x\cdot \left(S_1(f,w) f(x,t)\right), \,S_2(w,I)\right).
\end{align*}
where
\begin{subequations}
\begin{align}\label{eq: S1}
    S_1(f,w)&=\int_{\Omega}\left(\phi_{x\hat{x}w(t)}\odot (\hat{x}- x)\right)f(\hat{x},t) \, \dd \hat{x},\\
    S_2(w,I)&=\frac{1}{d}\sum_{a=1}^d I_a(t) (e_a- w(t)).
\end{align}
\end{subequations}
For the adjoint problem, we consider the state mapping $e_\infty$ which is given in weak form by,
\begin{align*}
    \left<e_\infty(\zeta,I),(\bar{\zeta},\eta)\right>=&-\intt \int_{\Omega} (\partial_t \Bar{f} + S_1(f,w)\cdot \nabla_x\Bar{f})f \, \dd x \, \dd t\\
    & + \intt  \left(\frac{\dd w}{\dd t} - S_2(w,I)\right)\cdot \Bar{w} \, \dd t\\
    & + \int_{\Omega} \Bar{f}(x,T)f(x,T)-\Bar{f}(x,0)f(x,0) \, \dd x \\
    & -  \int_{\Omega} (f(x,0)-f_0(x))\eta_f \, \dd x \\
    & + (w(0)- w_{0})\cdot \eta_w,
\end{align*}
where $\bar{\zeta}=(\bar{f},\bar{w})$ and $\eta=(\eta_f,\eta_w)$ are adjoint variables. The, the Lagrangian $\mathcal{L}$ for the optimal control problem \eqref{eq: cost functional control variance} is given by 
\begin{align}\label{eq: lagrangian simple}
    \mathcal{L}=J(f,I)+\left<e_\infty((\zeta,I),(\bar{\zeta},\eta)\right>.
\end{align}
We first compute the G\^ateaux derivatives of the cost functional $J$, the first term in $\mathcal{L}$, with respect to the state variables $\zeta=(f,w)$ in directions $h=(h^f,h^w)$ and the control $I$ in direction $h^I$:
\begin{align*}
    \dd_f J(f,I) h^f&=\frac{1}{T}\intt\int_{\Omega} (\mV[f] - \mV_{\text{des}})(x-\mE[f])^2 h^{f}(x) \, \dd x \, \dd t\\
    \dd_I J(f,I) h^I(t)&=\frac{\nu}{d}\intt I\cdot h^I(t) \, \dd t.
\end{align*}
Next we compute the G\^ateaux derivative of the state operator with respect to $f$ in the direction $h^f$,
\begin{align}\label{eq: gateaux in f}
\begin{split}
    \left<\dd_fe_\infty(\zeta,I)[h^f],(\bar{\zeta},\eta)\right> =& -\intt \int_{\Omega} (\partial_t \Bar{f} + S_1(f,w)\cdot \nabla_x\Bar{f})h^f \, \dd x\, \dd t\\
    &-\intt \int_{\Omega} (S_1(h^f)\cdot \nabla_x\Bar{f} )f \, \dd x\, \dd t\\
    &+ \int_{\Omega} \Bar{f}(x,T)h^f(x,T)-\Bar{f}(x,0)h^f(x,0) \, \dd x \\&-  \int_{\Omega} h^f(x,0)\eta_f \, \dd x.
\end{split}
\end{align}
Isolating the third term above we have
\begin{align*}
    -\int_{\Omega} (S_1(h^f)\cdot \nabla_x\bar{f})f\, \dd x &= -\int_{\Omega}\left(\int_{\Omega}\phi_{x\hat{x}w}\odot(\hat{x}-x)h^f(\hat{x},t)\, \dd \hat{x}\right)\cdot\nabla_x\bar{f}f\, \dd x\\
    &= \int_{\Omega}\left(\int_{\Omega}\phi_{\hat{x}xw}\odot(x-\hat{x})\cdot\nabla_x\bar{f}f\, \dd x\right)h^f(\hat{x},t)\, \dd \hat{x}\\
    &=: \int_{\Omega} D_f(f_t)[\nabla\bar{f}](x) h^f(x,t)\, \dd x.
\end{align*}
We now compute the G\^ateaux derivative of the state operator with respect to $w$ in direction $h^w$,
\begin{align*}
    &\left<\dd_w e_\infty(\zeta,I)[h^w],(\bar{\zeta},\eta)\right> \\&= -\intt \int_{\Omega} (\dd_w S_1(f,w)[h^w]\cdot \nabla_x\Bar{f})f \, \dd x \, \dd t + \intt  \left(\frac{\dd h^w}{\dd t} +\frac{1}{d}\sum_{a=1}^d I_a(t)\right)\cdot \Bar{w} \, \dd t + h^w(0)\cdot \eta_w
\end{align*}
We will compute the first term step by step starting with
\begin{align*}
    \dd_w S_1(f,w)[h^w]\cdot \nabla_x \bar{f} =& \sum\sd{a} \left[\dd_w S_1(f,w)[h^w]\right]_a \left[\nabla_x \bar{f}\right]_a\\
    =& \sum\sd{b} h_b^w \sum\sd a \frac{\dd_w S_{1_a}(f,w)}{\dd w_b} \left[\nabla_x \bar{f}\right]_a\\
    =& h^w \cdot \dd_w S_1(f,w)^T \nabla_x \bar{f}.
\end{align*}
Notice further that
\begin{align*}
    \frac{\dd_w S_{1_a}(f,w)}{\dd w_b} =& \frac{\dd}{\dd w_b} \int_{\Omega}\phi(p_a(x,\hat{x},w(t)) (\hat{x}_a- x_a)f(\hat{x},t) \, \dd \hat{x}\\
    =&  \int_{\Omega}(1-\beta)|\hat{x}_b-x_b|\phi'(p_a(x,\hat{x},w(t)) (\hat{x}_a- x_a)f(\hat{x},t) \, \dd \hat{x}.
\end{align*}
Thus,
\begin{align*}
    \dd_w S_1(f,w)^T \nabla_x \bar{f} =& \left(\sum\sd a \frac{\dd_w S_{1_a}(f,w)}{\dd w_b} \left[\nabla \bar{f}\right]_a\right)\sd b\\
    =&\left( \int_{\Omega}(1-\beta)|\hat{x}_b-x_b|\sum\sd a \phi'(p_a(x,\hat{x},w(t)) (\hat{x}_a- x_a)\left[\nabla \bar{f}\right]_a f(\hat{x},t) \, \dd \hat{x} \right)\sd b\\
    =&\int_{\Omega}(1-\beta)\left(|\hat{x}-x|\right)  \left(\left(\phi'(p(x,\hat{x},w(t)) \odot (\hat{x}- x)\right) \cdot \nabla \bar{f}\right) f(\hat{x},t) \, \dd \hat{x}.
\end{align*}
Hence,
\begin{align*}
     &\left<\dd_we_\infty(\zeta,I)h^w,(\bar{\zeta},\eta)\right>  \\ =& -\intt \left(\int_{\Omega} \int_{\Omega}(1-\beta)\left(|\hat{x}-x|\right)\left(\phi'(p(x,\hat{x},w(t))\odot(\hat{x}- x) \cdot \nabla \bar{f}\right) f(\hat{x},t) \, \dd \hat{x} f(x,t) \, \dd x\right) \cdot h^w(t) \, \dd t \\&+ \intt  \left(\frac{\dd h^w}{\dd t} +\frac{1}{d}\sum_{a=1}^d I_a(t)\right)\cdot \Bar{w} \, \dd t + h^w(0)\cdot \eta_w.
\end{align*}
We then obtain the ODE for $\bar{w}$ by integrating the second term by parts and applying the variational lemma to test function $h^w$, see \cite{troltzsch2010optimal}. Differentiating the state operator with respect to the control variable $I$ in direction $h^I$ gives,
\begin{align*}
    \left<\dd_Ie_\infty(\zeta,I)[h^I],(\bar{\zeta},\eta)\right> =& -\intt  \left(\frac{1}{d}\sum_{a=1}^d h^{I}_a(t) (e_a- w(t))\right)\cdot \Bar{w} \, \dd t.
\end{align*} 
For the further G\^ateaux derivatives, differentiating with respect to $\bar{\eta}=(\bar{f},\bar{w})$ in directions $h^{\bar{f}}$ and $h^{\bar{w}}$ we get
\begin{subequations}
\begin{align}
\begin{split}
\left<\dd_{\bar{f}}e_\infty(\zeta,I)[h^{\bar{f}}],(\bar{\zeta},\eta)\right> =& -\intt \int_{\Omega} (\partial_t h^{\Bar{f}} + S_1(f,w)\cdot \nabla_x h^{\Bar{f}})f \, \dd x \, \dd t \\&+ \int_{\Omega} h^{\Bar{f}}(x,T)f(x,T)-h^{\Bar{f}}(x,0)f(x,0) \, \dd x
\end{split}\label{eq: derivative wrt fbar}\\
\left<\dd_{\bar{w}}e_\infty(\zeta,I)[h^{\bar{f}}],(\bar{\zeta},\eta)\right>  =& \intt  \left(\frac{\dd w}{\dd t} - S_2(w,I)\right)\cdot h^{\Bar{w}} \, \dd t,
\end{align}
\end{subequations}
which returns the weak forms of the state equations. Finally, we differentiate the state operator with respect to the adjoint variables $\eta=(\eta_f,\eta_w)$,
\begin{align*}
    \left<\dd_{\eta_f}e_\infty(\zeta,I)[h^{\eta_f}],(\bar{\zeta},\eta)\right> &=\int_{\Omega} (f(x,0)-f_0(x))h^{\eta_f} \, \dd x\\
    \left<\dd_{\eta_w}e_\infty(\zeta,I)[h^{\eta_w}],(\bar{\zeta},\eta)\right> &=(w(0)- w_{0})\cdot h^{\eta_w},
\end{align*}
retrieving the initial conditions of the state equations.

The corresponding conditions for optimality of a control $I$ are
$$ d_f\mathcal{L} = 0, \quad d_{\bar{f}}\mathcal{L} = 0, \quad d_w\mathcal{L} = 0, \quad d_{\bar{w}}\mathcal{L} = 0, \quad d_{\eta}\mathcal{L} = 0, $$
and
$$ d_I\mathcal{L}(\hat{I} - I) \geq0\quad \forall \hat{I}\in U_{\text{ad}}, $$
where $\mathcal{L}$ is the Lagrangian given in equation \eqref{eq: lagrangian simple} and $U_{\text{ad}}$ is the admissible set for controls $I$. Substituting the G\^ateaux derivatives derived above, we arrive at the optimality system given in Theorem \ref{thm: optimality conditions, controlling variance}.

To complete the proof, we compute the gradient of the reduced cost functional . Let $\mathcal{G}$ denote the control-to-state operator (see \cite{burger_instantaneous_2020} page 5), which exists since for every $I$ we have a solution $(f,w)$ to the state equation (see Section \ref{sec:existence}). With this, we define the reduced cost functional 
\begin{align*}
    \hat{J}(I):= J(\mathcal{G}(I),I).
\end{align*}
It follows by the chain rule that
\begin{align*}
    0 = \dd_I e_\infty(\mathcal{G}(I),I) = \dd_\zeta e_\infty(\mathcal{G}(I),I)\dd_I \mathcal{G}(I) + \dd_I e_\infty(\zeta,I)|_{\zeta = \mathcal{G}(I)},
\end{align*}
and thus,
\begin{align*}
    - \dd_\zeta e_\infty(\mathcal{G}(I),I)\dd_I \mathcal{G}(I) = \dd_I e_\infty(\zeta,I)|_{\zeta = \mathcal{G}(I)}.
\end{align*}
The adjoint equation $0 = \dd_\zeta \mathcal{L} = \dd_\zeta J(f,I) + \dd_\zeta \left<e_\infty(\zeta,I),(\bar{\zeta},\eta)\right>$ implies
\begin{align*}
    \dd_\zeta J(f,I) = -\dd_\zeta \left<e_\infty(\zeta,I),(\bar{\zeta},\eta)\right>.
\end{align*}
By using these two identities, we obtain
\begin{align*}
    \dd_I \hat{J}(I)h =& \dd_\zeta J(\mathcal{G}(I),I)\dd_I \mathcal{G}(I) h + \dd_I J(\zeta,I)|_{\zeta = \mathcal{G}(I)} h\\
    =&  \left<-\dd_\zeta e_\infty(\mathcal{G}(I),I)\dd_I \mathcal{G}(I),(\bar{\zeta},\eta)\right>h + \dd_I J(\zeta,I)|_{\zeta = \mathcal{G}(I)} h\\
    =& \left<\dd_I e_\infty(\zeta,I)|_{\zeta = \mathcal{G}(I)},(\bar{\zeta},\eta)\right> h + \dd_I J(\zeta,I)|_{\zeta = \mathcal{G}(I)} h\\
    =& \left(-\intt  \left(\frac{1}{d}\sum_{a=1}^d h^{I}_a(t) (e_a- w(t))\right)\cdot \Bar{w} \dd t  + \frac{\nu}{d}\intt I\cdot h^I(t) \dd t \right)\\
    =& \left<- \frac{1}{d} \left(\bar{w} - \mathbf{1}(w(t)\cdot\bar{w})\right)  + \frac{\nu}{d} I ,h \right>.
\end{align*}
Thus,
\begin{align*}
    \nabla_I \hat{J}(I) = \left( - \frac{1}{d} \left(\bar{w}- \mathbf{1}(w(t)\cdot\bar{w})\right)  + \frac{\nu}{d} I\right)\,
\end{align*}
as stated in Theorem \ref{thm: optimality conditions, controlling variance}.

\subsection{Derivation of adjoint equation for cost at end}\label{sec:deriv_fbar_costatend}

Notice that all the G\^ateaux derivatives of the Lagrangian are the same as in Section \ref{sec:deriv_opt_syst} apart from the G\^ateaux derivative of the cost functional $J$, the first term in $\mathcal{L}$, with respect to state variable $f$ in direction $h^f$, which is
\begin{align*}
    \dd_f J(f,I) h^f= \int_{\Omega}(\mV[f(:,T)] - \mV_{\text{des}})(x-\mE[f(:,T)])^2 h^{f(:,T)}(x)\, \dd x.
    \end{align*}
This, combined with the computations done in Appendix \ref{sec:deriv_opt_syst}, implies Theorem \ref{thm: optimality conditions, controlling variance cost at end}.

\subsection{Derivation of optimality system for multiple media influences}\label{sec:deriv_opt_syst_multmed}
Recall $S_1(f)$ defined in equation \eqref{eq: S1} and define
$$S_{m,2} (w,I) = \frac{1}{d}\sum_{a=1}^d I_{m,a}(t)(e_a - w_m)$$
for $m=1, ..., M$. As in the proof to Theorem \ref{thm: optimality conditions, controlling variance}, we define state variable $\zeta := (f,w_1, ..., w_m)$ and consider the state operator $e_{\infty}$ which is given by
\begin{align*}
    \left<e_{\infty}(\zeta,I), (\bar{\zeta},\eta)\right> &=-\int_0^T\int_{\Omega}\left(\partial_t\bar{f} + S_1(f,w)\cdot\nabla_x\bar{f}\right)f\, \dd x\, \dd t\\
    &+ \int_0^T\sum_{m=1}^M\left(\left(\frac{\dd w_m}{\dd t} - S_{m,2}(w_m, I_m)\right)\cdot\bar{w}_m\right)\, \dd t\\
    &+\int_{\Omega}\bar{f}(x,T)f(x,T)-\bar{f}(x,0)f(x,0)\, \dd x \\
    &- \int_{\Omega}(f(x,0) - f_0(x))\, \eta_f\, \dd x\\
    &+ \sum_{m=1}^M(w_m(0)-w_0)\cdot \eta_{w_m},
\end{align*}
where $\bar{\zeta}=(\bar{f},\bar{w}_1, ..., \bar{w}_m)$ are our adjoint state variables and $\eta=(\eta_f, \eta_{w_1}, ..., \eta_{w_m})$ are further adjoint variables.
The Lagrangian $\mathcal{L}$ is given by equation \eqref{eq: lagrangian simple} with the appropriate cost functional \eqref{eq: cost functional multiple media} and definition of $e_{\infty}$ given above.
We first calculate the G\^ateaux derivatives of $J$ with respect to $f$ and controls $I_m$ for $m=1, ..., M$ in directions $h^f, h^{I_1}, ..., h^{I_M}$,
\begin{align*}
    d_f J(f,I) h^f&= \frac{\theta}{T}\int_0^T\int_{\Omega}x(\mathbb{E}[f]-\mathbb{E}_{\text{des}})h^{f}\, \dd x\, \dd t + \frac{\psi}{T}\intt\int_\Omega (\mV[f] - \mV_{\text{des}})(x-\mE[f])^2 h^{f}(x) \, \dd x \, \dd t,\\
    d_{I_m} J(f,I) h^{I_m} &= \frac{\nu}{dM}\int_0^TI_m\cdot h^{I_m}\, \dd t
\end{align*}
for $m=1, ..., M$.

Now we compute derivatives of the state operator $e_{\infty}$ with respect to state and adjoint variables. The G\^ateaux derivative of the state operator with respect to $f$ is identical to in the previous section, shown in equation \eqref{eq: gateaux in f}. We now consider derivatives with respect to $w_m$ in direction $h^{w_m}$ for $m=1, ..., M$.
By using that $\partial_{w_m} w = \chi_m(x)$, we get
\begin{align*}
    \left<\dd_{w_m}e_{\infty}(\zeta,I)[h^{w_m}],(\bar{\zeta},\eta)\right> &= - \int_0^T\int_{\Omega}\left(\chi_m(x)\dd_{w}S_1(f,w)\cdot\nabla_x\bar{f}\right)f\, \dd x\, \dd t\\
    &+\int_0^T\left(\frac{\dd h^{w_m}}{\dd t}+\frac{1}{d}\sum_{a=1}^d I_{m,a}(t)h^{w_m}\right)\cdot\bar{w}_m\, \dd t + h^{w_m}(0)\cdot\eta_{w_m},
\end{align*}
for $m=1, ..., M$. Calculating $\dd_{w}S_1(f,w)$ similarly to in Appendix \ref{sec:deriv_opt_syst}, we have
\begin{align*}
    &\left<\dd_{w_m}e_{\infty}(\zeta,I)[h^{w_m}],(\bar{\zeta},\eta)\right> =\\ &- \int_0^T\left(\int_{\Omega}\chi_m(x)\left(\int_{\Omega}(1-\beta)(|\hat{x}-x|)(\phi'(p(x,\hat{x},w_m))\odot(\hat{x} - x))\cdot\nabla_x\bar{f}f(\hat{x},t)\, \dd \hat{x}\right)f\, \dd x\, \cdot h^{w_m}\right)\, \dd t \\
    &+\int_0^T\left(\frac{\dd h^{w_m}}{\dd t}+\frac{1}{d}\sum_{a=1}^d I_{m,a}(t)h^{w_m}\right)\cdot\bar{w}_m\, \dd t + h^{w_m}(0)\cdot\eta_{w_m}.
\end{align*}
for $m=1, ..., M$. Differentiating $e_{\infty}$ with respect to the control variable $I_m$, in direction $h^{I_m}$, we have
\begin{equation*}
    \left<\dd_{I_m}e_{\infty}(\zeta,I)[h^{I_m}],(\bar{\zeta},\eta)\right> = -\int_0^T\left(\frac{1}{d}\sum_{a=1}^dh_a^{I_m}(t)(e_a - w_m(t))\right)\cdot\bar{w}_m\, \dd t
\end{equation*}
for $m=1, ..., M$. Finally, differentiating with respect to adjoint variables, differentiating with respect to $\bar{f}$ we have equation \eqref{eq: derivative wrt fbar} and differentiating with respect to $\bar{w}_m$ we have
\begin{equation*}
    \left<\dd_{\bar{w}_m}e_{\infty}(\zeta,I)[h^{\bar{w}_m}],(\bar{\zeta},\eta)\right> = \int_0^T\left(\frac{\dd \bar{w}_m}{\dd t}-S_{m,2}(w_m,t)\right)\cdot h^{\bar{w}_m}\, \dd t,
\end{equation*}
for $m=1, ..., M$ which again are the weak forms of the state equations. Furthermore, differentiating with respect to $\eta_f$, $\eta_1, ..., \eta_M$, we have
\begin{align*}
    \left<\dd_{\eta_f}e_{\infty}(\zeta,I)[h^{\eta_f}],(\bar{\zeta},\eta)\right> &= \int_{\Omega}(f(x,0)-f_0(x)) h^{\eta_f}\, \dd x,\\
    \left<\dd_{\eta_{w_m}}e_{\infty}(\zeta,I)[h^{\eta_{w_m}}],(\bar{\zeta},\eta)\right> &= (w_m(0) - w_m^0)\cdot h^{\eta_{w_m}},
\end{align*}
for $m=1, ..., M$ which gives us the initial conditions of the state equations.
The conditions of optimality for a control $I$ are
$$d_f\mathcal{L} = 0, \quad d_{\bar{f}}\mathcal{L}=0, \quad d_{w_m}\mathcal{L}=0, \quad d_{\bar{w}_m} \mathcal{L}=0, \quad d_{\eta}\mathcal{L} =0$$
for $m=1, ..., M$ and
$$d_I\mathcal{L}(\hat{I} - I)\geq 0 \quad \forall \hat{I}\in U_{\text{ad}}$$
where $U_{\text{ad}}$ is the set of admissible controls. Combining the G\^ateaux derivatives above, we arrive at the optimality system given in Theorem \ref{thm: optimality system multiple media}.

To complete the theorem, we compute the gradient of the reduced cost functional . Let $\mathcal{G}$ denote the control-to-state operator. With that we define the reduced cost functional as
\begin{align*}
    \hat{J}(I):= J(\mathcal{G}(I),I).
\end{align*}
We compute the derivative with respect to $I_m$ identically to in the previous Appendix \ref{sec:deriv_opt_syst}, arriving at the expressions
\begin{align*}
    \nabla_{I_m} \hat{J}(I) = \left( - \frac{1}{d}\left(\bar{w}_m - \mathbf{1}(w_m \cdot \bar{w}_m)\right)+ \frac{\nu}{dM}I_m\right)
\end{align*}
for $m=1, ..., M$.

\subsection{Numerical scheme for forward problem}\label{app: forward scheme}
The scheme we use is based on \cite{bailo_fully_2020, bailo_convergence_2020}. Define a spacial discretisation of $N^2$ points, with $N$ points in the $x_1$ direction and $N$ points in the $x_2$ direction. Let us denote a point on the grid be denoted by $x_{ij}$, for $i,j\in\{1,..., N\}$ representing the point with position $i$ in the $x_1$ direction and $j$ in the $x_2$ direction. Since we have a square domain with the same number of points in both dimensions, the grid spacing in $x_1$ is the same as the grid spacing in $x_2$, denoted $\Delta x>0$. Suppose we consider the problem over a total of $K$ equally spaced time-steps with spacing $\Delta t>0$. In the $2$-dimensional case, we first do a step in $x_1$ direction and then in $x_2$ direction and after that we solve the ODE for $w$ with implicit Euler.
The spacial scheme in the $x_1$ direction for the density in spacial block $(i,j)$ and time-step $n$, denoted $f_{ij}^n$, is
\begin{align*}
\begin{split}
        & \frac{f^{n+1/2}_{ij} - f^n_{ij}}{\Delta t} + \frac{F^{n+1/2}_{i+\frac{1}{2}j} - F^{n+1/2}_{i-\frac{1}{2}j}}{\Delta x} = 0, \\
    & F^{n+1/2}_{i+\frac{1}{2}j} = f^{n+1/2}_{ij} \left(u^{n}_{i+\frac{1}{2}j}\right)^+ + f^{n}_{i+1j} \left(u^{n}_{i+\frac{1}{2}j}\right)^-, \\
    & \left(u^{n}_{i+\frac{1}{2}j}\right)^+ = \max\left(u^{n}_{i+\frac{1}{2}j}, 0\right), \quad \left(u^{n}_{i+\frac{1}{2}j}\right)^- = \min\left(u^{n}_{i+\frac{1}{2}j}, 0\right), \\
    & u^{n}_{i+\frac{1}{2}j} = \sum_k\sum_l  \left[\phi_{{x_{{i+\frac{1}{2}j}}}x_{kl}w^n}\right]_1([x_{kl}]_1-[x_{i+\frac{1}{2}j}]_1) f^{n}_{kl}.
\end{split}
\end{align*}
and similarly in the $x_2$ direction
\begin{align*}
\begin{split}
        & \frac{f^{n+1}_{ij} - f^{n+1/2}_{ij}}{\Delta t} + \frac{F^{n+1}_{ij+\frac{1}{2}} - F^{n+1}_{ij-\frac{1}{2}}}{\Delta x} = 0, \\
    & F^{n+1}_{ij+\frac{1}{2}} = f^{n+1}_{ij} \left(u^{n}_{ij+\frac{1}{2}}\right)^+ + f^{n+1/2}_{i+1j} \left(u^{n+\frac{1}{2}}_{ij+\frac{1}{2}}\right)^-, \\
    & \left(u^{n+\frac{1}{2}}_{ij+\frac{1}{2}}\right)^+ = \max\left(u^{n+\frac{1}{2}}_{ij+\frac{1}{2}}, 0\right), \quad \left(u^{n+\frac{1}{2}}_{ij+\frac{1}{2}}\right)^- = \min\left(u^{n+\frac{1}{2}}_{ij+\frac{1}{2}}, 0\right), \\
    & u^{n+\frac{1}{2}}_{ij+\frac{1}{2}} = \sum_k\sum_l  \left[\phi_{{x_{ij+\frac{1}{2}}}x_{kl}w^n}\right]_2([x_{kl}]_2-[x_{ij+\frac{1}{2}}]_2) f^{n+\frac{1}{2}}_{kl}.
\end{split}
\end{align*}
We can reformulate the scheme to obtain
\begin{align*}
\begin{split}
        f^n_{ij}=&f^{n+1/2}_{ij}+\frac{\Delta t}{\Delta x}(F^{n+1/2}_{i+1/2j} - F^{n+1/2}_{i-1/2j})\\
        =&f^{n+1/2}_{ij}+\frac{\Delta t}{\Delta x}\left(f^{n+1/2}_{ij}  (u^{n}_{i+1/2j})^+  + f^{n+1/2}_{i+1j}  (u^{n}_{i+1/2j})^-  \right. \\  &- \left. f^{n+1/2}_{i-1j} (u^{n}_{i-1/2j})^+  - f^{n+1/2}_{i-1j}  (u^{n}_{i-1/2j})^- \right)\\
        =& f^{n+1/2}_{ij}+\frac{\Delta t}{\Delta x}\left(f^{n+1/2}_{ij}\left( (u^{n}_{i+1/2j})^+  -  (u^{n}_{i-1/2j})^- \right)+ f^{n+1/2}_{i+1j}  (u^{n}_{i+1/2j})^-  \right. \\  &- \left. f^{n+1/2}_{i-1j} (u^{n}_{i-1/2j})^+  \right).
\end{split}
\end{align*}
We can write this as
\begin{align*}
     f^n=A_1(f^n)f^{n+1/2}.
\end{align*}
for some matrix $A_1(f^n)$ that depends on $f^n$.
And similarly
\begin{align*}
\begin{split}
        f^{n+1/2}_{ij}=&f^{n+1}_{ij}+\frac{\Delta t}{\Delta x}(F^{n+1}_{ij+1/2} - F^{n+1}_{ij-1/2})\\
        =&f^{n+1}_{ij}+\frac{\Delta t}{\Delta x}\left(f^{n+1}_{ij}  (u^{n+1/2}_{ij+1/2})^+  + f^{n+1}_{ij+1}  (u^{n+1/2}_{ij+1/2})^-  \right. \\  &- \left. f^{n+1}_{ij-1} (u^{n+1/2}_{ij-1/2})^+  - f^{n+1}_{ij-1}  (u^{n+1/2}_{ij-1/2})^- \right)\\
        =& f^{n+1}_{ij}+\frac{\Delta t}{\Delta x}\left(f^{n+1}_{ij}\left( (u^{n+1/2}_{ij+1/2})^+  -  (u^{n+1/2}_{ij-1/2})^- \right)+ f^{n+1}_{ij+1}  (u^{n+1/2}_{ij+1/2})^-  \right. \\  &- \left. f^{n+1}_{ij-1} (u^{n+1/2}_{ij-1/2})^+  \right).
\end{split}
\end{align*}
We can write this as
\begin{align*}
     f^{n+1/2}=A_2(f^{n+1/2})f^{n+1},
\end{align*}
for some matrix $A_2(f^{n+1/2})$ that depends on $f^{n+1/2}$.

\subsection{Derivation and backward scheme}\label{sec: backward-numerics}

The full discrete Lagrangian of cost functional \eqref{eq: cost functional control variance} with dynamics \eqref{eq:pde} and \eqref{eq:ODE-for-w} is given by
\begin{align*}
    \mathcal{L} =& \frac{1}{{4}T}\Delta t \sumk \left({\Delta x^2}\sumi\sumj \left((x_i - \mathbb{E}[f^k]_0)^2 + (x_j - \mathbb{E}[f^k]_1)^2\right) f_{ij}^k-\mathbb{V}_{\text{des}}\right)^2  + \frac{v}{2d}\Delta t \sumk \left\|I\right\|^2\\
    &+ \Delta t \sumk (\Delta x)^2 \left(\sumi \sumj  \frac{f^{k+1/2}_{ij} - f^{k}_{ij}}{\Delta t} + \frac{F^{k}_{i+\frac{1}{2} j } - F^{k}_{i-\frac{1}{2} j}}{\Delta x} \right)\Bar{f}_{ij}^{{k}}\\
    &+ \Delta t \sumk (\Delta x)^2 \left(\sumi \sumj   \frac{f^{k+1}_{ij} - f^{k+1/2}_{ij}}{\Delta t} + \frac{F^{k+1/2}_{i j+\frac{1}{2} } - F^{k+1/2}_{i j-\frac{1}{2}}}{\Delta x} \right)\Bar{f}_{ij}^{{k+1/2}}\\
    &+ \Delta t \sumk \sum_{b=1}^d \left(\frac{w^{k}_b-w^{k+1}_b}{\Delta t} +\frac{1}{d}\sum_{a=1}^d I_{a,b}^{k+1}(e_{a,b} - w^{k+1}_b)\right)\bar{w}^{k}_b.
\end{align*}

We will differentiate this Lagrangian in order to find numerical schemes for adjoint variables $\bar{f}^k_{ij}$ and $\bar{f}_{ij}^{k+1/2}$, see \cite{giles2000introduction,hinze2008optimization}. For the ease of notation we define 
\begin{align*}
    h_{\pm ij}^{(\cdot)} (f,u) = 
    \begin{cases}
        f_{ij}^{(\cdot)+1/2} &\text{ if } \pm u^{(\cdot)}_{i\pm\frac{1}{2} j} > 0 \\
        f_{i\pm1j}^{(\cdot)+1/2} &\text{ if } \pm u^{(\cdot)}_{i\pm\frac{1}{2}j} < 0
    \end{cases}
    \quad \text{ and } 
    \quad 
     h_{ij\pm}^{(\cdot)} (f,u) = 
    \begin{cases}
        f_{ij}^{(\cdot)+1/2} &\text{ if } \pm u^{(\cdot)}_{ij\pm\frac{1}{2} j} > 0 \\
        f_{ij\pm 1}^{(\cdot)+1/2} &\text{ if } \pm u^{(\cdot)}_{ij\pm\frac{1}{2}} < 0.
    \end{cases}
\end{align*}
Differentiating with respect to $f_{ij}^k$, we have
\begin{align*}
    \bar{f}_{ij}^{k+1} & -\Delta t\Delta x\left(\sum_{\istar=1}^{N}\sumjs \Bar{f}_{\istar\jstar}^{k+1}[\phi_{x_{\istar+\frac{1}{2}\jstar} x_{ij} w^{k+1}}]_1([x_{ij}]_1-[x_{\istar+\frac{1}{2}\jstar}]_1)h_{+\istar\jstar}^{k+1}(f,u)\right.\\
 &\phantom{\Delta t \Delta x} \quad - \left.\sum_{\istar=1}^N\sumjs\Bar{f}_{\istar\jstar}^{k+1} [\phi_{x_{\istar-\frac{1}{2}\jstar} x_{ij} w^{k+1}}]_1([x_{ij}]_1-[x_{\istar-\frac{1}{2}\jstar}]_1)h_{-\istar\jstar}^{k+1}(f,u) \right)\\
& \quad -\frac{\Delta t}{{2}T}{\left(\mathbb{V}[f^{k+1}] - \mathbb{V}_{\text{des}}\right)\left((x_{i}-\mathbb{E}[f^{k+1}]_1)^2 + (x_{j}-\mathbb{E}[f^{k+1}]_2)^2\right)}\\
&= \bar{f}_{ij}^{k+1/2} + \frac{\Delta t}{\Delta x}\left(\Bar{f}_{ij}^{k+1/2}\left( (u^{k+\frac{1}{2}}_{i j +\frac{1}{2}})^+ - (u^{k+\frac{1}{2}}_{i j -\frac{1}{2}})^-\right)  +\Bar{f}_{ij-1}^{k+1/2}(u^{k+\frac{1}{2}}_{i j -\frac{1}{2}})^- - \Bar{f}_{ij+1}^{k+1/2}(u^{k+\frac{1}{2}}_{i j +\frac{1}{2}})^+\right).
\end{align*}
The above allows us to go from $\bar{f}^{k+1}$ to $\bar{f}^{k+1/2}$. Differentiating $\mathcal{L}$ with respect to $\bar{f}^{k+1/2}$ we have
\begin{align*}
    \bar{f}_{ij}^{k+1/2} &{-\Delta t\Delta x}\left(
    \sumis\sum_{\jstar=1}^{N}\Bar{f}_{\istar\jstar}^{k+1/2} [\phi_{x_{\istar\jstar+\frac{1}{2}} x_{ij} w^k}]_2([x_{ij}]_2-[x_{\istar\jstar+\frac{1}{2}}]_2)h_{\istar\jstar+}^{k+1/2}(f,u)\right.\\
    & \phantom{\Delta t \Delta x} \quad \left.-\sumis\sum_{\jstar=1}^{N}\Bar{f}_{\istar\jstar}^{k+1/2}  [\phi_{x_{\istar\jstar-\frac{1}{2}} x_{ij} w^k}]_2([x_{ij}]_2-[x_{\istar\jstar-\frac{1}{2}}]_2)h_{\istar\jstar -}^{k+1/2}(f,u) \right)\\
&= \bar{f}^{k}_{ij} + \frac{\Delta t}{\Delta x}\left(\Bar{f}_{ij}^{k}\left( (u^{k}_{i+\frac{1}{2} j })^+ - (u^{k}_{i-\frac{1}{2} j })^-\right)  +\Bar{f}_{i-1j}^{k}(u^{k}_{i-\frac{1}{2} j })^- - \Bar{f}_{i+1j}^{k}(u^{k}_{i+\frac{1}{2} j })^+\right).
\end{align*}
The above allows us to solve for $\bar{f}^k_{ij}$ given $\bar{f}^{k+1/2}$. And by deriving the discrete Lagrangian w.r.t. $w_1^k$ we get the scheme for $\bar{w}_1$,
\begin{align*}
    &\bar{w}_1^{k} +\frac{1}{d}\Delta t \bar{w}_1^{k} \sum_{a=1}^dI_a^{k}=\bar{w}_1^{k+1} + \Delta t \Delta x\Bigg(\\
    &\sumis\sumjs\bar{f}^{{k+1}}_{\istar\jstar}(1-\beta)\sumi\sumj [\phi'_{x_{ij}x_{\istar+\frac{1}{2}\jstar}w^{{k+1}}}]_1\left([x_{ij}]_1-[x_{{\istar+\frac{1}{2}\jstar}}]_1\right)|[x_{ij}]_1-[x_{{\istar+\frac{1}{2}\jstar}}]_1|f^{{k+1}}_{ij}h_{+\istar\jstar}^{k+1}(f,u)\\
&- \sumis\sumjs\bar{f}^{{k+1}}_{\istar\jstar}(1-\beta)\sumi\sumj [\phi'_{x_{ij}x_{\istar-\frac{1}{2}\jstar}w^{{k+1}}}]_1\left([x_{ij}]_1-[x_{{\istar-\frac{1}{2}\jstar}}]_1\right)|[x_{ij}]_1-[x_{{\istar-\frac{1}{2}\jstar}}]_1|f^{{k+1}}_{ij}h_{-\istar\jstar}^{k+1}(f,u)\\
&+  \sumis\sumjs\bar{f}^{{k+1+1/2}}_{\istar\jstar}(1-\beta)\sumi\sumj [\phi'_{x_{ij}x_{\istar\jstar+\frac{1}{2}}w^{{k+1}}}]_2\left([x_{ij}]_2-[x_{{\istar\jstar+\frac{1}{2}}}]_2\right)|[x_{ij}]_1-[x_{{\istar\jstar+\frac{1}{2}}}]_1|f^{{k+1+1/2}}_{ij}h_{\istar\jstar +}^{k+1+1/2}(f,u)\\
&- \left.\sumis\sumjs\bar{f}^{{k+1+1/2}}_{\istar\jstar}(1-\beta)\sumi\sumj [\phi'_{x_{ij}x_{\istar\jstar-1/2}w^{{k+1}}}]_2\left([x_{ij}]_2-[x_{{\istar\jstar-\frac{1}{2}}}]_2\right)|[x_{ij}]_1-[x_{{\istar\jstar-\frac{1}{2}}}]_1|f^{{k+1+1/2}}_{ij}h_{\istar\jstar-}^{k+1+1/2}(f,u)\right).
\end{align*}
The scheme for $\bar{w}_2$ is obtained by differentiating with respect to $w_2^k$ and is identical other than terms $|[x_{i+1/2, j}]_1-[x_{ij}]_1|$ and similar being replaced with $|[x_{i+1/2, j}]_2-[x_{ij}]_2|$.

\printbibliography

\end{document}